\documentclass[11pt]{article}

\usepackage{pgfplots}
\pgfplotsset{compat=1.18}
\usepackage[margin=1.08in]{geometry}
\usepackage{amsmath,amssymb,mathtools,amsthm,bm}
\usepackage{booktabs,array}
\usepackage{graphicx}
\usepackage{placeins}
\usepackage{enumitem}
\usepackage[round,authoryear]{natbib}
\usepackage{xcolor}
\usepackage{microtype}
\usepackage[colorlinks=true,linkcolor=blue!55!black,citecolor=blue!55!black,
            urlcolor=blue!55!black]{hyperref}
\usepackage[nameinlink,noabbrev]{cleveref}
\graphicspath{{figures/}}

\allowdisplaybreaks
\setlist{itemsep=0.2em,topsep=0.35em}

\theoremstyle{plain}
\newtheorem{theorem}{Theorem}[section]
\newtheorem{proposition}{Proposition}[section]
\newtheorem{lemma}{Lemma}[section]
\newtheorem{corollary}{Corollary}[section]

\theoremstyle{definition}

\newtheorem{example}{Example}[section]

\theoremstyle{remark}
\newtheorem{remark}{Remark}[section]

\crefname{problem}{problem}{problems}

\newcommand{\R}{\mathbb{R}}
\newcommand{\E}{\mathbb{E}}
\newcommand{\Pp}{\mathbb{P}}

\newcommand{\1}{\mathbf{1}}
\newcommand{\cD}{\mathcal{D}}
\newcommand{\cI}{\mathcal{I}}
\newcommand{\cQ}{\mathcal{Q}}
\newcommand{\cU}{\mathcal{U}}
\newcommand{\cV}{\mathcal{V}}

\newcommand{\dd}{\,\mathrm{d}}

\DeclareMathOperator{\Var}{Var}
\DeclareMathOperator{\Cov}{Cov}

\DeclareMathOperator{\esssup}{ess\,sup}

\numberwithin{equation}{section}
\title{{Optimal Insurance with Background Risk under Monotone
Mean--Variance Preferences}}
\author{
Xia Han\thanks{School of Mathematical Sciences, Nankai University,
Tianjin, China. Email: xiahan@nankai.edu.cn}
\and
Jianxuan Li\thanks{School of Mathematical Sciences, Nankai University,
Tianjin, China. Email: jianxuanli@mail.nankai.edu.cn}
}
\date{\today}

\begin{document}
\maketitle

\begin{abstract}
This paper studies optimal insurance design under monotone
mean--variance (MMV) preferences with  background
risk. For general distortion premiums, we establish strong
duality and characterize optimal incentive-compatible indemnities.
In the absence of background risk, a stop-loss contract is
optimal under convex distortions. For concave distortions,
we develop a constructive method that recovers an optimal
indemnity directly from the slope of a greatest convex minorant.
Moreover, every optimal indemnity under classical mean--variance
(MV) preferences can be paired with an MMV-optimal indemnity
that pays no more at any loss level.
In the presence of background risk, we derive an explicit
representation of an optimal indemnity in terms of the unique
dual minimizer for arbitrary dependence structures and develop
a convergent algorithm for computing both. More explicit
characterizations are obtained under comonotonicity and
countermonotonicity for the expected-value premium principle.
Interestingly, an independent background loss, which leaves
insurance demand unchanged under classical MV preferences,
can increase the optimal deductible under MMV preferences,
whereas a comonotone background loss can reduce it.
Finally, a numerical study compares optimal indemnities and
MMV values across dependence structures and examines the
effects of premium loading and risk aversion on optimal coverage.
\end{abstract}



\section{Introduction}\label{sec:introduction}

  Mean--variance (MV) analysis has been central to portfolio choice
since \citet{Markowitz1952}. Its appeal lies in the simple trade-off
between expected return and variance. A fundamental limitation,
however, is that MV preferences can violate monotonicity. An
increase in wealth in an already favorable state can raise the
variance penalty by more than the gain in expected wealth. An
investor may therefore prefer a payoff that is smaller in some
states and no larger in any other state. This violation has
important implications for asset pricing, including the possibility
of negative prices for nonnegative payoffs
\citep{DybvigIngersoll1982,JarrowMadan1997}.

A natural way to address this limitation is to restore
monotonicity while preserving the classical MV criterion on
its domain of monotonicity. \citet{MaccheroniEtAl2006} introduce monotone mean– variance (MMV) preferences using a variational representation with a quadratic penalty. For square-integrable payoffs,
\citet{MaccheroniEtAl2009} show that restricting the dual representation of MV to probability densities yields the smallest monotone majorant of MV.   MMV can also be represented
as an optimized certainty equivalent with a truncated quadratic
utility function
\citep{BenTalTeboulle2007,CernyEtAl2012,Cerny2020}.
More generally, the issue of monotonicity also arises in
mean--deviation preferences. Building on the notion of deviation
introduced by \citet{RockafellarEtAl2006},
\citet{HanWangWu2026} provide an axiomatic characterization of
monotonic mean--deviation risk measures. The classical MV
criterion, however, falls outside this class.

A central issue in the MMV literature is whether imposing
monotonicity changes optimal decisions. In a one-period model
with one risky asset and finitely many states,
\citet{MaccheroniEtAl2009} show that the optimal risky position
is at least as large in absolute value under MMV as under MV.
In continuous time, a common approach is to formulate the MMV
problem as a zero-sum stochastic differential game in which
the investor chooses a trading strategy and an adversary chooses
a probability measure. The density process of this measure serves
as an additional state variable. Using this approach,
\citet{TrybulaZawisza2019} show that MV and MMV yield the same
optimal strategies in a stochastic factor model.
\citet{StrubLi2020} and \citet{DuStrub2024} establish equivalence
under more general conditions for continuous asset prices.
\citet{LiLiangPang2025} characterize equivalence in a
jump-diffusion model with a stochastic factor, while
\citet{LiLiangPang2025General} relate it to the set of attainable
terminal payoffs. For models with independent returns,
\citet{CernyRufSchweizer2026} identify when MV-efficient
portfolios remain MMV-efficient.

In insurance, \citet{LiGuo2021} adopt the same stochastic differential
game approach to study an insurer's joint choice of investment
and proportional reinsurance. \citet{ShiXu2024} use backward
stochastic differential equations with jumps to establish the
equivalence of MV and MMV strategies in a constrained
Cram\'er--Lundberg model. Under model ambiguity,
\citet{KroellJaimungalPesenti2025} reformulate a dynamic
risk-sharing problem as an MMV problem under a composite
probability measure.

In single-period insurance design, several studies examine
the policyholder's choice of an indemnity under  MV
preferences. See, for example, \citet{LiYoung2021} and
\citet{JiangLiangYoung2025} for Bowley solutions of insurance
games, \citet{ChenJiangZhang2023} for heterogeneous beliefs,
\citet{LiangJiangZhang2023} for narrow framing, and
\citet{LiMengZhou2025} for a Value-at-Risk constraint on
terminal wealth. Other studies consider insurer default
\citep{BoonenJiang2022}, background risk \citep{ChiTan2021},
or both \citep{Chen2024}. Under mean--deviation preferences,
\citet{BoonenHan2024} derive deductible and layered contracts
under several premium principles. However, optimal insurance design under
MMV preferences has not been explicitly studied in a
single-period setting with general distortion premiums.

In practice, policyholders may face additional losses that
are not covered by their insurance contracts. For example,
a firm may insure its equipment against physical damage while
bearing the loss of income during a shutdown. The presence
of background risk complicates optimal insurance design,
particularly when the insurable and background losses are
dependent. In this case, a larger insurable loss need not
imply a larger total loss. Moreover, insurance payments can
depend only on the insurable loss, whereas the benefit of
coverage also depends on the background loss. These features
make it difficult to characterize optimal indemnities and
even more challenging to obtain explicit solutions under
general dependence structures.

Under expected utility, an independent background risk can
preserve the optimality of a deductible contract
\citep{Gollier1996} while affecting the optimal deductible.
\citet{EeckhoudtKimball1992} show that decreasing absolute
risk aversion and decreasing absolute prudence can lead to
a lower deductible. More generally, \citet{GollierPratt1996}
introduce the notion of risk vulnerability to study when
an independent unfavorable risk increases aversion to other
risks. The effect of dependent background risk on insurance
demand has also been studied in binary loss models
\citep{FeiSchlesinger2008} and in the context of coinsurance
\citep{HinckSteinorth2023}.

For general indemnity schedules, \citet{DanaScarsini2007}
investigate the role of stochastic increasingness in efficient
risk sharing. \citet{LuEtAl2018} use the conditional survival
function of the background loss to identify the insured loss
intervals. \citet{ChiWei2020} characterize optimal
incentive-compatible insurance contracts under expected
utility for general dependence structures. Under classical
MV preferences, \citet{ChiTan2021} derive optimal
incentive-compatible indemnities when the premium depends
only on the expected indemnity. \citet{Chen2024} further
considers the joint effects of background risk and insurer
default on optimal insurance design.

Motivated by the limitations of classical MV preferences and
developments in the MMV literature, we study optimal insurance
design under MMV preferences in a single-period setting.
We allow for general distortion premiums and require contracts
to be incentive compatible. Distortion risk measures have been
widely used in the insurance literature both as premium principles
and as decision criteria
\citep[see, e.g.,][]{Wang1996,Assa2015}.
We first study insurance demand without background risk and
then allow for arbitrary dependence between the insurable
and background losses. The  paper is organized as follows.

In Section~\ref{sec:mmv}, we formulate the optimal insurance
problem for a policyholder facing an insurable loss and a
background loss with arbitrary dependence. Under general
distortion premiums, the policyholder chooses an incentive-compatible
indemnity to maximize the MMV utility of terminal wealth.
We establish strong duality and show that all optimal contracts
induce the same MMV density, which uniquely solves the dual
problem (see \Cref{thm:strong-duality}).
Comparing the marginal value of coverage with its price at each loss level gives a necessary and sufficient condition for optimality (see \Cref{thm:layer-rule}).

In Section~\ref{sec:no-background}, we characterize optimal
indemnities in the absence of background risk. Under convex
distortions, a stop-loss contract is optimal, and an optimal
deductible can be determined through a one-dimensional search
(see \Cref{thm:convex-no-background} and
\Cref{prop:convex-calibration-v2}).
The case of concave distortions is more challenging. Both the
marginal value and the price of coverage per unit of expected
indemnity increase with the loss level, making it difficult
to determine the insured layers. Moreover, optimal coverage
may be partial even above the deductible. To address this
difficulty, we develop a novel approach that recovers an
optimal indemnity directly from the slope of a greatest
convex minorant (see \Cref{thm:concave-indemnity-envelope}).

Building on these results, in Section~\ref{sec:special-premiums},
we characterize optimal indemnities under mean--VaR and
mean--ES premiums and power distortions. Under mean--VaR and
mean--ES pricing, we identify the conditions under which
stop-loss and two-layer contracts are optimal
(see \Cref{prop:special-mean-var,prop:special-mean-cvar}).
For exponential losses, we show that a concave power
distortion can lead to partial coverage with an upper limit
on the indemnity.

Of particular interest is how restoring monotonicity affects
optimal insurance decisions. In
Section~\ref{sec:mv-mmv-comparison}, we therefore compare
optimal values and indemnities under classical MV and MMV
preferences in the absence of background risk. We establish
a necessary and sufficient condition for the two optimal
values to coincide, in which case every MV-optimal indemnity
is also MMV-optimal (see \Cref{prop:mv-mmv-optimal-values}).
More generally, we show that for every MV-optimal indemnity,
there exists an MMV-optimal indemnity that pays no more at
any loss level (see \Cref{prop:mv-mmv-indemnity-order}).
However, we show later, this pointwise
ordering need not hold in the presence of background risk.

In Section~\ref{sec:background}, we extend our analysis to
incorporate background risk.   Without background risk, the MMV density is increasing in the insurable loss. With background risk, even its conditional expectation given the insurable loss need not be increasing. This limits the use of the preceding methods for general dependence structures. To address this difficulty, we exploit the dual representation
established in Section~\ref{sec:mmv} and derive an explicit
formula for recovering an optimal indemnity from the dual
solution under arbitrary dependence between the two losses
(see \Cref{thm:bg-indemnity-recovery}). Since the optimal
dual density is generally difficult to obtain explicitly,
we further develop a convergent iterative algorithm for
computing both the optimal dual density and an optimal
indemnity (see \Cref{prop:bg-density-iteration}). Our analysis also highlights an important distinction between
MV and MMV preferences. In the classical MV model of
\citet{ChiTan2021}, the effect of dependence is fully captured
by the conditional mean of the background loss given the
insurable loss when the marginal distributions are fixed.
Under MMV preferences, however, this conditional mean is
generally insufficient to determine the marginal value of
coverage.

 Section~\ref{sec:bg-dependence}  examines the effect of dependence under expected-value pricing. A particularly interesting finding is
that an independent background loss, which leaves insurance
demand unchanged under classical MV preferences, can increase
the optimal deductible under MMV preferences. In contrast,
a comonotone background loss can reduce the optimal deductible.
A stop-loss contract remains optimal in both cases
(see \Cref{prop:bg-stop-loss} and \Cref{prop:bg-independent}).
Under countermonotonicity, the structure of optimal indemnities
is more involved, as an increase in the insurable loss may be
partially or fully offset by a decrease in the background loss.
We characterize an optimal indemnity directly from the joint
distribution of the two losses and show that it pays no more
at any loss level than the optimal stop-loss contract without
background risk (see \Cref{prop:bg-counter-order}).
Our numerical analysis further reveals several interesting
features of optimal insurance demand under different
dependence structures.
Finally, Section~\ref{sec:conclusion} summarizes our main
findings and concludes the paper.
\section{Model and optimality conditions}\label{sec:mmv}
\subsection{Admissible indemnities and distortion premiums}

A policyholder faces an insurable loss $X$ and a background loss
$B$ that the contract does not cover. Both losses are nonnegative
and belong to $L^2(\Omega,\mathcal F,\Pp)$. We allow arbitrary
dependence between $X$ and $B$.   An indemnity contract $I$ pays $I(x)$ when the insurable
loss is $x$, leaving the policyholder with a total retained loss of
$B+R_I(X)$, where $R_I(x)=x-I(x)$. Let $\Pi$ be a premium functional,
with $\Pi(I)$ denoting the premium paid for contract $I$. Since the preferences considered below are cash additive, we normalize initial wealth to zero. Terminal wealth is then
\begin{equation}\label{eq:base-wealth}
 W_I=-B-R_I(X)-\Pi(I).
\end{equation}

We impose the usual incentive-compatibility restriction that both the
indemnity $I(x)$ and the retention $R_I(x)$ are increasing in the
insurable loss $x$. The admissible class is
\[
 \cI=\bigl\{I:\R_+\to\R_+ : I(0)=0,\ 
 0\le I(y)-I(x)\le y-x \text{ for } 0\le x\le y\bigr\}.
\]
Every $I\in\cI$ is absolutely continuous and can be written as
$I_q(x)=\int_0^x q(t)\dd t$, where $q=I'$ almost everywhere.
Conversely, every
$
 q\in\cQ=\{q\in L^\infty(\R_+):0\le q\le1\text{ a.e.}\}
$
defines an admissible contract $I_q$. The marginal indemnification
rate $q(t)$ is the fraction of the loss layer at $t$ covered by the
insurer.  Throughout the paper, increasing and decreasing are understood
in the weak sense.

 We price the indemnity $I(X)$ using a distortion
premium principle. Let $h:[0,1]\to[0,1]$ be increasing with
$h(0)=0$ and $h(1)=1$. For a nonnegative random variable $Y$, define
\[
 \rho_h(Y)=\int_0^\infty h(\Pp(Y>y))\dd y.
\]
Given a safety loading $\eta\ge0$, the premium for $I$ is
\begin{equation}\label{eq:distortion-premium}
\Pi(I)=(1+\eta)\rho_h(I(X)).
\end{equation}
The expected-value premium principle corresponds to $h(p)=p$,
in which case
$\Pi(I)=(1+\eta)\E[I(X)]$.

We assume throughout that $\rho_h(X)<\infty$ and write
$S(t)=\Pp(X>t)$. Since $I_q$ is increasing and absolutely
continuous, the change of variables $y=I_q(t)$ gives
\begin{equation}\label{eq:distortion-layer-representation}
\begin{aligned}
\Pi(I_q)
 &=(1+\eta)\int_0^\infty
   h\bigl(\Pp(I_q(X)>y)\bigr)\dd y\\
 &=(1+\eta)\int_0^\infty
   h\bigl(\Pp(I_q(X)>I_q(t))\bigr)q(t)\dd t\\
 &=(1+\eta)\int_0^\infty h(S(t))q(t)\dd t.
\end{aligned}
\end{equation}
For almost every $t$ with $q(t)>0$, we have $I_q'(t)=q(t)>0$ and
hence $\{I_q(X)>I_q(t)\}=\{X>t\}$. Therefore,
$h(\Pp(I_q(X)>I_q(t)))q(t)=h(S(t))q(t)$ for almost every $t\ge0$.
This is the layer representation of the distortion premium
\citep{Wang1996}. In particular, $\Pi$ is affine on $\cI$.

\subsection{Monotone mean--variance preferences}

For terminal wealth $Y\in L^2$ and risk aversion $\theta>0$, the
classical mean--variance (MV) functional is
\begin{equation}\label{eq:mv-definition}
 \cU_\theta(Y)=\E[Y]-\frac{\theta}{2}\Var(Y).
\end{equation}
It is well known that the MV functional may fail to be monotone.
To see this, for $Z\in L^2$ with $\E[Z]=1$, define
$\Phi(Y,Z)=\E[ZY]+\frac{1}{2\theta}\E[(Z-1)^2]$. Since
$\E[Z-1]=0$, completing the square gives
\begin{align*}
 \Phi(Y,Z)
 &=\E[Y]+\E[(Z-1)(Y-\E[Y])]
   +\frac{1}{2\theta}\E[(Z-1)^2]\\
 &=\E[Y]-\frac{\theta}{2}\Var(Y)
   +\frac{1}{2\theta}
    \E\bigl[(Z-1+\theta(Y-\E[Y]))^2\bigr].
\end{align*}
Writing $\widetilde Z_Y=1-\theta(Y-\E[Y])$, we therefore have
\begin{equation}\label{eq:mv-square-identity}
 \Phi(Y,Z)=\cU_\theta(Y)
 +\frac{1}{2\theta}\E[(Z-\widetilde Z_Y)^2].
\end{equation}
Since $\E[\widetilde Z_Y]=1$, the MV functional admits the dual
representation
\[
 \cU_\theta(Y)=\min_{Z\in L^2,\,\E[Z]=1}\Phi(Y,Z),
\]
with unique minimizer $\widetilde Z_Y$.

The minimizer $\widetilde Z_Y$ can be negative. If
$A=\{\widetilde Z_Y<0\}$ has positive probability, then
\begin{align*}
 \cU_\theta(Y+\1_A)
 &\le\Phi(Y+\1_A,\widetilde Z_Y)\\
 &=\Phi(Y,\widetilde Z_Y)+\E[\widetilde Z_Y\1_A]\\
 &=\cU_\theta(Y)+\E[\widetilde Z_Y\1_A]
 <\cU_\theta(Y).
\end{align*}
Thus increasing wealth on $A$ lowers the MV evaluation, which
violates monotonicity.

To obtain a monotone criterion, \citet{MaccheroniEtAl2009} impose
the additional constraint $Z\ge0$ in the dual representation of
$\cU_\theta$ and define the monotone mean--variance (MMV)
functional by 
\begin{equation}\label{eq:mmv-definition}
 \cV_\theta(Y)=\min_{Z\in\cD_2}\Phi(Y,Z),
 \qquad
 \cD_2=\{Z\in L^2:Z\ge0,\ \E[Z]=1\}.
\end{equation}
We refer to each $Z\in\cD_2$ in the dual representation of
$\cV_\theta$ as a \emph{dual density}. Since $Z\ge0$ and
$\E[Z]=1$, it defines a probability measure $\mathbb Q$ via
$\dd\mathbb Q/\dd\Pp=Z$, so that $\E[ZY]=\E_{\mathbb Q}[Y]$.
Thus the MMV criterion evaluates expected wealth under each
such measure $\mathbb Q$, adds a quadratic penalty
$\E[(Z-1)^2]/(2\theta)$ for its departure from $\Pp$, and
takes the minimum over these measures.

For each feasible $Z$, $\Phi(Y,Z)$ is increasing in $Y$ because
$Z\ge0$. Taking the minimum preserves this monotonicity.
The functional $\cV_\theta$ is also concave and cash additive.
The following lemma identifies the unique minimizing density for
each $Y\in L^2$.

\begin{lemma}\label{prop:projection}
For every $Y\in L^2$, the unique minimizing density in
\eqref{eq:mmv-definition} is
\begin{equation}\label{eq:shadow-density-general}
 Z_Y=\theta(\kappa_Y-Y)_+,
\end{equation}
where $\kappa_Y$ is the unique solution of
$\E[(\kappa_Y-Y)_+]=1/\theta$.
For every $Y'\in L^2$,
\begin{equation}\label{eq:supergradient}
 \cV_\theta(Y')\le\cV_\theta(Y)+\E[Z_Y(Y'-Y)],
\end{equation}
with equality if and only if $Z_{Y'}=Z_Y$ almost surely.
\end{lemma}

\begin{proof}
The density formula and uniqueness follow from
\citet[Appendix~B, Theorem~B.1 and Remark~B.1]{MaccheroniEtAl2009}.
Evaluating the objective for $Y'$ at $Z_Y$ gives
\[
 \cV_\theta(Y')\le\Phi(Y',Z_Y)
 =\Phi(Y,Z_Y)+\E[Z_Y(Y'-Y)]
 =\cV_\theta(Y)+\E[Z_Y(Y'-Y)].
\]
Equality holds if and only if $Z_Y$ also minimizes $\Phi(Y',\cdot)$,
or equivalently, $Z_Y=Z_{Y'}$ almost surely.
\end{proof}
\begin{remark}
By \eqref{eq:mv-square-identity} and \eqref{eq:mmv-definition},
\begin{equation}\label{eq:mmv-mv-gap}
 \cV_\theta(Y)-\cU_\theta(Y)
 =\frac{1}{2\theta}\E[(Z_Y-\widetilde Z_Y)^2]\ge0.
\end{equation}
The two evaluations coincide precisely when the MV minimizer
$\widetilde Z_Y$ is nonnegative, or equivalently, when $Y$ belongs to
\begin{equation}\label{eq:mmv-equals-mv}
 \mathcal G_\theta
 =\{Y\in L^2:Y-\E[Y]\le1/\theta\ \Pp\text{-a.s.}\},
\end{equation}
the domain of monotonicity of the MV functional. Moreover,
\citet[Theorem~2.1]{MaccheroniEtAl2009} show that
\[
 \cV_\theta(Y)
 =\sup\{\cU_\theta(U):U\in\mathcal G_\theta,\ U\le Y\}.
\]
For any monotone extension $\cV$ of $\cU_\theta$ from
$\mathcal G_\theta$ to $L^2$, we have
$\cV(Y)\ge\cV(U)=\cU_\theta(U)$ whenever
$U\in\mathcal G_\theta$ and $U\le Y$. Thus
$\cV(Y)\ge\cV_\theta(Y)$, and $\cV_\theta$ is the smallest monotone
extension.
\end{remark}

\subsection{Strong duality and optimal coverage}
\label{sec:duality}

The policyholder chooses an admissible indemnity to maximize the MMV
evaluation of terminal wealth. The optimization problem is
\begin{equation}\label{eq:primal-general}
 \begin{aligned}
 v_{\eta,h}
 &:=\sup_{I\in\cI}\cV_\theta(W_I)\\
 &=\sup_{I\in\cI}
   \cV_\theta\bigl(-B-X+I(X)-(1+\eta)\rho_h(I(X))\bigr).
 \end{aligned}
\end{equation}
We first establish the existence of an optimal indemnity.

\begin{lemma}\label{lem:contract-compactness}
There exists $I^*\in\cI$ that attains the supremum in
\eqref{eq:primal-general}.
\end{lemma}

\begin{proof}
Since $Z=1$ is feasible in the dual representation of MMV,
$\cV_\theta(W_I)\le\E[W_I]\le-\E[B]$ for every $I\in\cI$. The zero
indemnity is also admissible, so
\[
 -\infty<\cU_\theta(-B-X)\le\cV_\theta(-B-X)
 \le v_{\eta,h}\le-\E[B]<\infty.
\]
Hence $v_{\eta,h}$ is finite, and we may choose
$\{I_n\}\subseteq\cI$ such that
$\cV_\theta(W_{I_n})\to v_{\eta,h}$.

Every $I_n$ satisfies $I_n(0)=0$ and
$0\le I_n(y)-I_n(x)\le y-x$ for $0\le x\le y$. Thus $\{I_n\}$ is
uniformly bounded and equicontinuous on every bounded interval. By
the Arzel\`a--Ascoli theorem and a diagonal argument, a subsequence,
still denoted by $\{I_n\}$, converges uniformly on every bounded interval
to some $I^*\in\cI$.

Fix $T>0$. Monotonicity and cash additivity of $\rho_h$ give
\[
 \bigl|\rho_h(I_n(X\wedge T))-\rho_h(I^*(X\wedge T))\bigr|
 \le\sup_{0\le x\le T}|I_n(x)-I^*(x)|.
\]
Moreover, the layer representation
\eqref{eq:distortion-layer-representation} gives, for every $I\in\cI$,
\[
 \rho_h(I(X))-\rho_h(I(X\wedge T))
 =\int_T^\infty h(S(t))I'(t)\dd t.
\]
Since $0\le I_n',{I^*}'\le1$ almost everywhere, we obtain
\[
 \frac{|\Pi(I_n)-\Pi(I^*)|}{1+\eta}
 \le\sup_{0\le x\le T}|I_n(x)-I^*(x)|
    +\int_T^\infty h(S(t))\dd t.
\]
The first term tends to zero as $n\to\infty$, and the second tends
to zero as $T\to\infty$ because $\rho_h(X)<\infty$. Hence
$\Pi(I_n)\to\Pi(I^*)$.

Furthermore, $I_n(X)\to I^*(X)$ almost surely and
$|I_n(X)-I^*(X)|\le X\in L^2$. Dominated convergence therefore gives
$I_n(X)\to I^*(X)$ in $L^2$. Together with premium convergence,
this yields $W_{I_n}\to W_{I^*}$ in $L^2$. For any $Z\in\cD_2$,
Cauchy--Schwarz then gives
\[
 \bigl|\Phi(W_{I_n},Z)-\Phi(W_{I^*},Z)\bigr|
 \le\|Z\|_2\,\|W_{I_n}-W_{I^*}\|_2\to0.
\]
Consequently,
\[
 v_{\eta,h}
 =\lim_{n\to\infty}\cV_\theta(W_{I_n})
 \le\lim_{n\to\infty}\Phi(W_{I_n},Z)
 =\Phi(W_{I^*},Z),\qquad Z\in\cD_2.
\]
Taking the infimum over $Z\in\cD_2$ gives
$v_{\eta,h}\le\cV_\theta(W_{I^*})$. The reverse inequality follows
from $I^*\in\cI$, so $I^*$ is optimal.
\end{proof}

We next establish strong duality. The key property for recovering
an optimal indemnity is that all optimal contracts induce the same
MMV density, even when their payments differ.

\begin{theorem}\label{thm:strong-duality}
The optimal value in \eqref{eq:primal-general} satisfies
\begin{equation}\label{eq:dual-general}
\begin{aligned}
 v_{\eta,h}
 =\min_{Z\in\cD_2}\bigg\{
 &-\E[Z(B+X)]+\frac{1}{2\theta}\E[(Z-1)^2]+\int_0^\infty
 \bigl(\E[Z\1_{\{X>t\}}]-(1+\eta)h(S(t))\bigr)_+\dd t
 \bigg\}.
\end{aligned}
\end{equation}
The dual minimizer $Z^*$ is unique. For every optimal indemnity $I^*$,
\[
 Z^*=Z_{W_{I^*}}=\theta(\kappa_{W_{I^*}}-W_{I^*})_+,
\]
where $\kappa_{W_{I^*}}$ is defined in 
\Cref{prop:projection}.
\end{theorem}

\begin{proof}
For $I\in\cI$ and $Z\in\cD_2$, write
$\mathcal L(I,Z)=\Phi(W_I,Z)
=\E[ZW_I]+\frac{1}{2\theta}\E[(Z-1)^2]$.

Both $\cI$ and $\cD_2$ are convex. As shown in the proof of
\Cref{lem:contract-compactness}, $\cI$ is compact under uniform
convergence on bounded intervals, and $I_n\to I$ in this sense
implies $\|W_{I_n}-W_I\|_2\to0$.
For fixed $Z\in\cD_2$, $\mathcal L(\cdot,Z)$ is therefore continuous
by Cauchy--Schwarz and affine by
\eqref{eq:distortion-layer-representation}.
For fixed $I\in\cI$, $\mathcal L(I,\cdot)$ is convex and continuous
in the $L^2$ norm. The dual representation of MMV and Sion's
minimax theorem \citep{Sion1958} thus give
\begin{equation}\label{eq:Sion}
 v_{\eta,h}
 =\sup_{I\in\cI}\inf_{Z\in\cD_2}\mathcal L(I,Z)
 =\inf_{Z\in\cD_2}\sup_{I\in\cI}\mathcal L(I,Z).
\end{equation}

Fix $Z\in\cD_2$. Every $I\in\cI$ can be written as
$I_q(x)=\int_0^x q(t)\dd t$ for some $q\in\cQ$.
By Tonelli's theorem,
\[
 \E[ZI_q(X)]
 =\int_0^\infty q(t)\E[Z\1_{\{X>t\}}]\dd t.
\]
Since $\E[Z]=1$, \eqref{eq:distortion-layer-representation} gives
\[
\begin{aligned}
 \mathcal L(I_q,Z)
 ={}&-\E[Z(B+X)]+\frac{1}{2\theta}\E[(Z-1)^2]+\int_0^\infty q(t)
   \bigl(\E[Z\1_{\{X>t\}}]-(1+\eta)h(S(t))\bigr)\dd t.
\end{aligned}
\]
Since $0\le q\le1$, the integral is maximized by taking
$q(t)=1$ when $\E[Z\1_{\{X>t\}}]>(1+\eta)h(S(t))$
and $q(t)=0$ otherwise. Hence
\[
\begin{aligned}
 D_{\eta,h}(Z)
 &:=\sup_{I\in\cI}\mathcal L(I,Z)\\
 &=-\E[Z(B+X)]+\frac{1}{2\theta}\E[(Z-1)^2]+\int_0^\infty
   \bigl(\E[Z\1_{\{X>t\}}]-(1+\eta)h(S(t))\bigr)_+\dd t.
\end{aligned}
\]
By \eqref{eq:Sion}, $v_{\eta,h}=\inf_{Z\in\cD_2}D_{\eta,h}(Z)$.

It remains to show that this infimum is attained and to identify
its unique minimizer. Let $I^*$ be any optimal indemnity, whose existence follows from
\Cref{lem:contract-compactness}, and set $Z^*=Z_{W_{I^*}}$.
By \Cref{prop:projection}, $Z^*$ minimizes $\mathcal L(I^*,\cdot)$
over $\cD_2$, so $\mathcal L(I^*,Z^*)=\cV_\theta(W_{I^*})=v_{\eta,h}$.
We show that $Z^*$ also minimizes $D_{\eta,h}$.

Fix $Z\in\cD_2$. Writing $Z-1=(Z^*-1)+(Z-Z^*)$ and expanding
the square gives
\[
\begin{aligned}
 \mathcal L(I^*,Z)-\mathcal L(I^*,Z^*)
 &=\E[(Z-Z^*)W_{I^*}]
   +\frac{1}{2\theta}\E[(Z-1)^2-(Z^*-1)^2]\\
 &=\frac{1}{2\theta}\|Z-Z^*\|_2^2
   +\E\!\left[(Z-Z^*)
       \left(W_{I^*}+\frac{Z^*-1}{\theta}\right)\right].
\end{aligned}
\]
Write $\kappa=\kappa_{W_{I^*}}$. By \eqref{eq:shadow-density-general},
$Z^*=\theta(\kappa-W_{I^*})_+$, and hence
\[
 W_{I^*}+\frac{Z^*-1}{\theta}
 =W_{I^*}+(\kappa-W_{I^*})_+-\frac1\theta
 =\kappa-\frac1\theta+(W_{I^*}-\kappa)_+.
\]
Since $\E[Z-Z^*]=0$ and $Z^*(W_{I^*}-\kappa)_+=0$, we obtain
\[
\begin{aligned}
 \E\!\left[(Z-Z^*)\left(W_{I^*}+\frac{Z^*-1}{\theta}\right)\right]
 &=\E[(Z-Z^*)(W_{I^*}-\kappa)_+]\\
 &=\E[Z(W_{I^*}-\kappa)_+]\ge0.
\end{aligned}
\]
Using $D_{\eta,h}(Z)\ge\mathcal L(I^*,Z)$ and
$\mathcal L(I^*,Z^*)=v_{\eta,h}$, we conclude that
\begin{equation}\label{eq:dual-gap-bound}
 D_{\eta,h}(Z)-v_{\eta,h}
 \ge \mathcal L(I^*,Z)-\mathcal L(I^*,Z^*)
 \ge \frac{1}{2\theta}\|Z-Z^*\|_2^2,
 \qquad Z\in\cD_2.
\end{equation}

By \eqref{eq:Sion}, $v_{\eta,h}=\inf_{Z\in\cD_2}D_{\eta,h}(Z)$.
Thus, for each $n\ge1$, we can choose $Z_n\in\cD_2$ such that
$D_{\eta,h}(Z_n)\le v_{\eta,h}+1/n$. Applying
\eqref{eq:dual-gap-bound} to $Z_n$ gives
$\|Z_n-Z^*\|_2^2\le2\theta/n$, so $Z_n\to Z^*$ in $L^2$.
For every $I\in\cI$, continuity of $\mathcal L(I,\cdot)$ gives
\[
 \mathcal L(I,Z^*)
 =\lim_{n\to\infty}\mathcal L(I,Z_n)
 \le\lim_{n\to\infty}D_{\eta,h}(Z_n)
 =v_{\eta,h}.
\]
Equality holds at $I=I^*$. Taking the supremum over $I\in\cI$
therefore gives $D_{\eta,h}(Z^*)=v_{\eta,h}$, so $Z^*$ attains
the dual minimum. If $Z$ is any dual minimizer, \eqref{eq:dual-gap-bound} gives
$0\le\|Z-Z^*\|_2^2\le2\theta(D_{\eta,h}(Z)-v_{\eta,h})=0$.
Hence $Z=Z^*$ almost surely. Since $I^*$ was arbitrary, the
unique dual minimizer equals $Z_{W_{I^*}}$ for every optimal
indemnity $I^*$.
\end{proof}

The dual representation in \Cref{thm:strong-duality} also gives
a condition on the form of an optimal indemnity. For $I\in\cI$, define
\begin{equation}\label{eq:GammaI}
 \Gamma_I(t)
 =\E[Z_{W_I}\1_{\{X>t\}}]-(1+\eta)h(S(t)),
 \qquad t\ge0.
\end{equation}
As shown in the proof of \Cref{thm:strong-duality}, if $I^*$ is
optimal, then its marginal indemnification rate $(I^*)'$ maximizes
$\int_0^\infty q(t)\Gamma_{I^*}(t)\dd t$ over $q\in\cQ$.
The sign of $\Gamma_{I^*}(t)$ therefore determines where full or
zero marginal coverage is required. The following proposition shows
that this condition is also sufficient for optimality.

\begin{proposition}\label{thm:layer-rule}
An indemnity $I\in\cI$ is optimal if and only if its marginal
indemnification rate $q=I'$ satisfies
\begin{equation}\label{eq:layer-KKT}
 q(t)=
 \begin{cases}
  1,      & \Gamma_I(t)>0,\\
  \mu(t), & \Gamma_I(t)=0,\\
  0,      & \Gamma_I(t)<0,
 \end{cases}
 \qquad\text{for a.e. }t\ge0,
\end{equation}
for some measurable function $\mu:[0,\infty)\to[0,1]$.
\end{proposition} 

\begin{proof}
Necessity follows from the maximization over $q$ in the proof of
\Cref{thm:strong-duality}.

Conversely, suppose \eqref{eq:layer-KKT} holds. For any $J\in\cI$,
the bound $0\le J'\le1$ gives $(J'-q)\Gamma_I\le0$ almost everywhere.
By \eqref{eq:supergradient} and
\eqref{eq:distortion-layer-representation},
\begin{equation}\label{eq:layer-variational}
 \cV_\theta(W_J)-\cV_\theta(W_I)
 \le \int_0^\infty (J'(t)-q(t))\Gamma_I(t)\dd t
 \le0.
\end{equation}
Hence $I$ is optimal.
\end{proof}

\begin{remark}\label{rem:layer-rule}
The condition \eqref{eq:layer-KKT} is implicit because $\Gamma_I$
depends on $I$ through its MMV density $Z_{W_I}$. On layers where
$\Gamma_I(t)=0$, the sign condition gives only $0\le I'(t)\le1$.
Changing $I'$ on these layers may change the density, so the resulting
contract must satisfy \eqref{eq:layer-KKT} with its own density.

By \Cref{thm:strong-duality}, all optimal indemnities share the same
MMV density $Z^*$ and hence the same function $\Gamma_{I^*}$.
If $\Gamma_{I^*}(t)\ne0$ for Lebesgue-almost every $t$ with $S(t)>0$,
then its sign uniquely determines $(I^*)'(t)$ almost everywhere on
these layers. Since $I^*(X)=\int_0^X (I^*)'(t)\dd t$, the optimal
indemnity $I^*(X)$ is unique up to $\Pp$-almost sure equality.
\end{remark}


\section{Optimal contract structure without background risk}
\label{sec:no-background}

Throughout this section, we assume that there is no background risk
($B=0$). For a general distortion $h$, \Cref{thm:layer-rule}
characterizes the optimal indemnity implicitly, so its form can be
difficult to determine. We therefore study convex and concave
distortions in turn. Together, these two classes cover several
commonly used premiums, including the expected-value premium, the
expected shortfall premium, and premiums based on power distortions.

With $B=0$, terminal wealth in \eqref{eq:base-wealth} reduces to
$W_I=-R_I(X)-\Pi(I)$. Writing
$a_I=\kappa_{W_I}+\Pi(I)$, we obtain from
\eqref{eq:shadow-density-general} that
\begin{equation}\label{eq:mmv-density-no-background}
 Z_{W_I}=\theta(a_I+R_I(X))_+,
\end{equation}
where $a_I$ is uniquely determined by
$\theta\E[(a_I+R_I(X))_+]=1$.

As shown in \Cref{thm:layer-rule}, the form of an optimal
indemnity depends on the sign of $\Gamma_I(t)$.
For $S(t)>0$, we write \eqref{eq:GammaI} as
$
 \Gamma_I(t)=S(t)\bigl(A_I(t)-C_h(t)\bigr),
$
where we define
\[
 C_h(t)=(1+\eta)\frac{h(S(t))}{S(t)},
 \qquad
 A_I(t)=\E[Z_{W_I}\mid X>t].
\]
These quantities represent the premium and the marginal value
of coverage per unit of expected indemnity, respectively.
Since $R_I$ is increasing, $Z_{W_I}$ is an increasing function
of $X$, and hence $A_I(t)$ is increasing in $t$.

\subsection{Optimal deductibles under convex distortions}

If $h$ is convex, then  $h(p)/p$ is increasing on $(0,1]$, so
 $C_h$ is decreasing. The following theorem applies whenever $C_h$ is decreasing.

\begin{theorem}\label{thm:convex-no-background}
Suppose that $C_h$ is decreasing.
Then the MMV problem admits an optimal stop-loss indemnity
$I_d(x)=(x-d)_+$ for some finite deductible $d\ge0$.
In particular, this holds for every convex distortion $h$.
\end{theorem}

\begin{proof}
Let $I$ be an optimal indemnity, which exists by
\Cref{lem:contract-compactness}, and write $q=I'$.
Suppose that $\E[I(X)]>0$.
Since $0<\E[I(X)]\le\E[X]$ and the stop-loss transform
$d\mapsto\E[(X-d)_+]$ decreases continuously from $\E[X]$
to zero, there exists a finite $d\ge0$ such that
$\E[I_d(X)]=\E[I(X)]$.
In particular,  equality of the expected indemnities gives
\[
 \int_d^\infty S(t)(1-q(t))\dd t
 =\int_0^d S(t)q(t)\dd t.
\]
Since $C_h$ is decreasing,
\begin{align*}
\Pi(I_d)-\Pi(I)
 &=\int_d^\infty S(t)C_h(t)(1-q(t))\dd t
   -\int_0^d S(t)C_h(t)q(t)\dd t\\
 &\le C_h(d)\left[
       \int_d^\infty S(t)(1-q(t))\dd t
       -\int_0^d S(t)q(t)\dd t
     \right]=0.
\end{align*}
Equality of the expected indemnities also gives
$\E[X\wedge d-R_I(X)]=0$.
Moreover,
\[
 Z_{W_{I_d}}
 =\theta(a_{I_d}+X\wedge d)_+
 \le A_{I_d}(d)=\theta(a_{I_d}+d)_+,
\]
with equality on $\{X\ge d\}$.
Since $X\wedge d-R_I(X)=I(X)$ on $\{X<d\}$,
\begin{align*}
 \E[Z_{W_{I_d}}(X\wedge d-R_I(X))]
 &=\E[(Z_{W_{I_d}}-A_{I_d}(d))(X\wedge d-R_I(X))]\\
 &=\E[(Z_{W_{I_d}}-A_{I_d}(d))
       I(X)\1_{\{X<d\}}]\le0.
\end{align*}
By \eqref{eq:supergradient} and $\E[Z_{W_{I_d}}]=1$,
\begin{align*}
 \cV_\theta(W_I)-\cV_\theta(W_{I_d})
 \le\E[Z_{W_{I_d}}(W_I-W_{I_d})]=\E[Z_{W_{I_d}}(X\wedge d-R_I(X))]
   +\Pi(I_d)-\Pi(I)
 \le0.
\end{align*}
Thus $I_d$ is also optimal.

If $\E[I(X)]=0$, then $I(X)=0$ almost surely and
$\Pi(I)=0$, so zero indemnity is optimal.
If $X$ is bounded, choose a finite $d$ with $S(d)=0$.
Then $I_d(X)=0$ almost surely, and $I_d$ is optimal.
If $X$ has unbounded support, then $S(t)>0$ for every finite
$t\ge0$. Since $C_h$ is decreasing and $h$ takes values in $[0,1]$,
\[
 C_h(t)\le C_h(0)
 =\frac{(1+\eta)h(S(0))}{S(0)}
 \le\frac{1+\eta}{S(0)}<\infty.
\]
Under the zero indemnity, the MMV density is
$Z_{-X}=\theta(\kappa_{-X}+X)_+$. On $\{X>t\}$, this density is at
least $\theta(\kappa_{-X}+t)_+$, so
$ \E[Z_{-X}\mid X>t]\ge\theta(\kappa_{-X}+t)_+.$
Since $\kappa_{-X}$ is a fixed real number and $\theta>0$, this
lower bound tends to infinity as $t\to\infty$. It therefore exceeds
$C_h(0)$, and hence $C_h(t)$, for all sufficiently large $t$.
By \Cref{thm:layer-rule}, optimality would require $I'(t)=1$
almost everywhere on these layers. The zero indemnity has $I'(t)=0$,
so it cannot be optimal when $X$ has unbounded support.
\end{proof}

 The following result gives a formula for an optimal deductible.

\begin{proposition}\label{prop:convex-calibration-v2}
Suppose that $C_h$ is decreasing. Then $I_{d^*}(x)=(x-d^*)_+$ is optimal, where
\begin{equation}\label{eq:convex-first-cross-v2}
 d^*=\inf\Bigl\{t\ge0:
 \E\bigl[(C_h(t)-\theta(t-X)_+)_+\bigr]\le1\Bigr\}<\infty.
\end{equation}
\end{proposition}

\begin{proof}
Write $v(t)=\cV_\theta(W_{I_t})$ and, for fixed $t$, let $Z=Z_{W_{I_t}}=\theta(a_{I_t}+X\wedge t)_+$. By \eqref{eq:mmv-definition},
$v(t)=\Phi(W_{I_t},Z)$. Using $\E[Z]=1$,
$Z(a_{I_t}+X\wedge t)_+=Z^2\theta$ and
$\Pi(I_t)=(1+\eta)\int_t^\infty h(S(r))\dd r$, we obtain
\begin{align*}
 v(t)
 &=-\E[Z(X\wedge t)]-\Pi(I_t)
   +\frac{\E[Z^2]-1}{2\theta}\\
 &=a_{I_t}-\frac{\E[Z^2]+1}{2\theta}-\Pi(I_t)\\
 &=a_{I_t}-\frac{\theta}{2}\E[(a_{I_t}+X\wedge t)_+^2]
   -\frac{1}{2\theta}-(1+\eta)\int_t^\infty h(S(r))\dd r.
\end{align*}

To differentiate $v(t)$, we first show that $t\mapsto a_{I_t}$ is
Lipschitz. For $0\le s<t$, both $X\wedge s\le X\wedge t$ and
$X\wedge t-(t-s)\le X\wedge s$. Hence
$$
 \theta\E[(a_{I_s}-(t-s)+X\wedge t)_+]
 \le \theta\E[(a_{I_s}+X\wedge s)_+]
 =1
 \le \theta\E[(a_{I_s}+X\wedge t)_+].
$$
Since $a\mapsto\theta\E[(a+X\wedge t)_+]$ is increasing and
equals one at the unique point $a=a_{I_t}$, it follows that
$a_{I_s}-(t-s)\le a_{I_t}\le a_{I_s}$. Thus $t\mapsto a_{I_t}$
is $1$-Lipschitz and hence differentiable almost everywhere. On each bounded interval of $t$, the quantity $a_{I_t}+X\wedge t$
is uniformly bounded and Lipschitz in $t$, with bounds independent
of $X$. It follows that $t\mapsto\E[(a_{I_t}+X\wedge t)_+^2]$
is locally Lipschitz. The premium term is also Lipschitz because
$0\le h\le1$. The expression for $v(t)$ therefore shows that $v$
is locally absolutely continuous.

Differentiating the expression for $v$, we obtain, for almost every $t$ with $S(t)>0$,
\begin{align*}
 v'(t)
 &=(1+\eta)h(S(t))
   +\frac{\dd a_{I_t}}{\dd t}
      \bigl(1-\theta\E[(a_{I_t}+X\wedge t)_+]\bigr)-\theta\E[(a_{I_t}+X\wedge t)_+\1_{\{X>t\}}]\\
 &=S(t)\bigl(C_h(t)-\theta(a_{I_t}+t)\bigr).
\end{align*}

For each $t$ with $S(t)>0$, define $F_t(c):=\E \left[(c-\theta(t-X)_+)_+\right]$.
Since $X\wedge t=t-(t-X)_+$ and $\E[Z_{W_{I_t}}]=1$, $F_t\bigl(\theta(a_{I_t}+t)\bigr)=1$. Moreover, the function $F_t$ is strictly increasing
on $[0,\infty)$. Indeed, for $c_2>c_1\ge0$, the difference
$(c_2-\theta(t-X)_+)_+-(c_1-\theta(t-X)_+)_+$ is nonnegative
for every $X$ and equals $c_2-c_1$ on $\{X>t\}$. Hence
$F_t(c_2)-F_t(c_1)\ge(c_2-c_1)S(t)>0$.

The expectation in \eqref{eq:convex-first-cross-v2} is decreasing in $t$, because $C_h(t)$ is decreasing and $(t-X)_+$ is increasing. Moreover, $0\le(C_h(t)-\theta(t-X)_+)_+\le C_h(0)$ and $(C_h(t)-\theta(t-X)_+)_+\to0$ almost surely as $t\to\infty$. Dominated convergence shows that the expectation in \eqref{eq:convex-first-cross-v2} tends to zero, so $d^*<\infty$.

For $S(t)>0$, the definition of $d^*$ and monotonicity give $F_t\left(C_h(t)\right)>1$ for $t<d^*$ and $F_t\left(C_h(t)\right) \leq 1$ for $t>d^*$. Since $F_t$ is strictly increasing and $F_t\left(\theta\left(a_{I_t}+t\right)\right)=1$, the derivative formula gives $v^{\prime}(t) \geq 0$ below $d^*$ and $v^{\prime}(t) \leq 0$ above $d^*$, almost everywhere on $\{S>0\}$. If $S(t)=0$, then $I_t(X)=0$ almost surely and $v(t)=\mathcal{V}_\theta(-X)$. By local absolute continuity, $v$ attains its maximum at $d^*$.
\end{proof}

\subsection{Optimal indemnities under concave distortions}

In this subsection, we consider concave distortions. In this case,
both $A_I$ and $C_h$ are increasing on $\{S>0\}$, so their
difference need not be monotone, and the optimal indemnity may
provide partial coverage. We begin with a lemma that follows from
\Cref{thm:layer-rule} and applies to any distortion $h$.

\begin{lemma}\label{prop:steep-distortion}
Every optimal indemnity $I^*$ satisfies $I^{*\prime}(t)=0$ for almost every $t$ such that $(1+\eta)h(S(t))>1$. If $X$ has unbounded support and
$\lim_{p\downarrow0}h(p)/p=\infty$, then $\lim_{t\to\infty}R_{I^*}(t)=\infty$.
\end{lemma}

\begin{proof}
Since $\E[Z_{W_{I^*}}\1_{\{X>t\}}]\le\E[Z_{W_{I^*}}]=1$, \eqref{eq:GammaI} gives $\Gamma_{I^*}(t)\le1-(1+\eta)h(S(t))<0$
whenever $(1+\eta)h(S(t))>1$. The first assertion follows from \Cref{thm:layer-rule}.

Suppose that $R_{I^*}$ is bounded. Then $Z_{W_{I^*}}=\theta(a_{I^*}+R_{I^*}(X))_+$ is also bounded.
Since $S(t)\to0$ as $t\to\infty$ and $h(p)/p\to\infty$ as $p\downarrow0$, we have $C_h(t)\to\infty$.
Thus there exists a finite $T$ such that $A_{I^*}(t) < C_h(t)$ for every $t \ge T$. By \Cref{thm:layer-rule}, $I^{*\prime}(t)=0$ almost everywhere on $(T,\infty)$, so for $t\ge T$, 
$
R_{I^*}(t)-R_{I^*}(T)
=\int_T^t \bigl(1-I^{*\prime}(s)\bigr)\dd s = t-T.
$
Letting $t \to \infty$ gives $R_{I^*}(t)\to\infty$, contradicting the assumed boundedness of $R_{I^*}$.
Since $R_{I^*}$ is increasing and unbounded, $R_{I^*}(t)\to\infty$ as $t\to\infty$.
\end{proof}

To characterize an optimal indemnity under a concave distortion $h$,
let $S^{-}(p)=\inf\{x\ge0:S(x)\le p\}$ denote the generalized inverse
of the survival function for $0<p\le1$. For $p\in[0,1]$, define
$L(p)=\int_0^p S^{-}(u)\dd u$ and $M(p)=\min\{1,(1+\eta)h(p)\}$.
For a bounded function $v$ on $[0,1]$, we write $\operatorname{co}v$
for its greatest convex minorant, the greatest convex  function $g$ satisfying $g\le v$ on $[0,1]$.

\begin{theorem}\label{thm:concave-indemnity-envelope}
Suppose that $h$ is concave and $S$ is strictly decreasing on $[0,\infty)$. Let $t_0=\inf\{t\ge0:(1+\eta)h(S(t))<1\}$. Then
the function \begin{equation}\label{eq:mmv-concave-envelope}
 H=\theta L+\operatorname{co}(M-\theta L)
\end{equation}
is continuously differentiable on $(0,1)$, and an optimal indemnity is
\begin{equation}\label{eq:mmv-concave-indemnity}
 I^*(x)=
 \begin{cases}
  0, & 0\le x\le t_0,\\[2pt]
  x-t_0-\dfrac{H'(S(x))-H'(S(t_0))}{\theta}, & x>t_0.
 \end{cases}
\end{equation}
Here $H'(1)$ denotes the left derivative.
\end{theorem}

\begin{proof}
The proof proceeds in four steps. We first select an optimal indemnity
$I$ that is zero on $[0,t_0]$. We then express the tail expectations
of its MMV density through a function $H_I$ and show that $H_I\le M$.
In the third step, we identify $H_I-\theta L$ as the greatest convex
minorant of $M-\theta L$, which gives $H_I=H$. Finally, we use
$H'(S(x))$ to recover $I(x)$ for $x>t_0$.

\textit{Step 1. Select an optimal indemnity that is zero on $[0,t_0]$.}
Since $S$ is strictly decreasing, $S(t)>0$ for every finite $t$.
Thus $T h(0+)\le\int_0^T h(S(t))\dd t\le\rho_h(X)<\infty$
for every $T>0$. Letting $T\to\infty$ gives $h(0+)=0$.
Concavity gives continuity of $h$ on $(0,1)$, and the bounds
$p\le h(p)\le1$ give continuity at $1$. In particular,
$(1+\eta)h(S(t))$ decreases to zero as $t\to\infty$. Hence
$t_0<\infty$, with $(1+\eta)h(S(t))\ge1$ for $t<t_0$ and
$(1+\eta)h(S(t))<1$ for $t>t_0$.

Let $I_0$ be an optimal indemnity, which exists by
\Cref{lem:contract-compactness}, and set
$I(x)=(I_0(x)-I_0(t_0))_+$. Then $I\in\cI$, $I(x)=0$ for
$x\le t_0$, and $I(x)=I_0(x)-I_0(t_0)$ for $x\ge t_0$.
Consequently,
\[
\Pi(I_0)-\Pi(I)
 =(1+\eta)\int_0^{t_0}h(S(t))I_0'(t)\dd t
 \ge \int_0^{t_0}I_0'(t)\dd t
 = I_0(t_0).
\]
Thus
$W_I-W_{I_0}\ge
I_0(t_0)-\min\{I_0(X),I_0(t_0)\}\ge0$.
By monotonicity of $\cV_\theta$ and optimality of $I_0$, $I$ is also optimal.

\textit{Step 2. Construct $H_I$ and show that $H_I\le M$.}
For the indemnity selected in Step 1, define
\[
 H_I(p)=\theta\int_0^p
 \bigl(a_I+R_I(S^{-}(u))\bigr)_+\dd u,
 \qquad 0\le p\le1.
\]
If $U$ is uniform on $(0,1)$, then $S^{-}(U)$ has the same
distribution as $X$, and $S^{-}(U)>t$ precisely when $U<S(t)$.
Thus \eqref{eq:mmv-density-no-background} gives
$$
 H_I(S(t))=\E[Z_{W_I}\1_{\{X>t\}}]=S(t)A_I(t).
$$
Moreover, $H_I(0)=0$ and $H_I(1)=\E[Z_{W_I}]=1$, so
$0\le H_I\le1$. 
Since $S$ is strictly decreasing, $S^{-}$ is
continuous on $(0,1)$ and $S^{-}(S(x))=x$ for every $x\ge0$.
Consequently,
\begin{equation}\label{HI'}
 H_I'(p)=\theta\bigl(a_I+R_I(S^{-}(p))\bigr)_+,
 \qquad 0<p<1.
\end{equation}
This derivative is continuous on $(0,1)$. Since $S^{-}(p)\to0$
as $p\uparrow1$, the left derivative at $1$ is $\theta(a_I)_+$.

By \eqref{eq:GammaI}, $\Gamma_I(t)=H_I(S(t))-(1+\eta)h(S(t))$.
We show that $H_I(p)\leq(1+\eta)h(p)$ on $p\in[0,1]$.
On the contrary, suppose that $H_I(p_0)>(1+\eta)h(p_0)$ for some $p_0 \in [0,1]$. Since $H_I(0)=h(0)=0$ and $H_I(1)=1\le (1+\eta)h(1)$, we have $p_0 \in (0,1)$. By continuity, the strict inequality also holds in a neighbourhood of $p_0$. 
Let $(a,b)$ be the maximal open interval containing $p_0$ on which $H_I>(1+\eta)h$. Then $H_I(a)\le (1+\eta)h(a)$, and $H_I(b)\le (1+\eta)h(b)$. 
If $a=0$ or $b=1$, the corresponding inequality follows  from $H_I(0)=h(0)=0$ and $H_I(1)=1\le(1+\eta)h(1)$.

Fix $a<p<q<b$. If $S^{-}(q)<x<S^{-}(p)$, then
$p<S(x)\le q$, so $\Gamma_I(x)>0$. By \Cref{thm:layer-rule},
$I'=1$ almost everywhere on this loss interval. Hence
$$
 R_I(S^{-}(p))-R_I(S^{-}(q))
 =\int_{S^{-}(q)}^{S^{-}(p)}(1-I'(x))\dd x=0.
$$
The equality also holds if $S^{-}(p)=S^{-}(q)$. It follows from
\eqref{HI'} that $H_I'(p)=H_I'(q)$. Thus $H_I$ is affine on
$[a,b]$.  
Since $h$ is concave, $H_I-(1+\eta)h$ is convex on
$[a,b]$ and is nonpositive at both endpoints. It is therefore
nonpositive throughout $[a,b]$, contradicting the choice of
$(a,b)$. Hence $H_I\le(1+\eta)h$. Together with $H_I\le1$,
this gives $H_I\le M$.

\textit{Step 3. Identify the greatest convex minorant.}
We first show that $H_I-\theta L$ is a convex minorant of
$M-\theta L$. For $0<p<q<1$, we have $S^{-}(p)\ge S^{-}(q)$.
Since $R_I$ and the positive-part function are both increasing
and $1$-Lipschitz, \eqref{HI'} gives
$$
 0\le H_I'(p)-H_I'(q)
 \le\theta\bigl(S^{-}(p)-S^{-}(q)\bigr).
$$
Rearranging the upper bound gives
$H_I'(p)-\theta S^{-}(p)\le H_I'(q)-\theta S^{-}(q)$.
Since $L'=S^{-}$, the derivative $(H_I-\theta L)'$ is increasing,
so $H_I-\theta L$ is convex. Step 2 gives
$H_I-\theta L\le M-\theta L$, as required.

To show that this is the greatest convex minorant, we prove that
$H_I-\theta L$ is affine on each maximal open interval $(\ell,r)$
where $H_I<M$. The lower bound above shows that $H_I'$ is
decreasing. Since $H_I(1)=1$, we have
\begin{equation}\label{eq:HI-tail-bound}
 1-H_I(p)=\int_p^1 H_I'(u)\dd u
 \le(1-p)H_I'(p),\qquad 0<p<1.
\end{equation}
In particular, $H_I'(p)>0$ whenever $H_I(p)<1$. On $(\ell,r)$,
we have $H_I<M\le1$, so the positive part in \eqref{HI'} can be
removed. Using $R_I(x)=x-I(x)$ and $L'=S^{-}$, we obtain
$$
 (H_I-\theta L)'(p)=\theta\bigl(a_I-I(S^{-}(p))\bigr),
 \qquad \ell<p<r.
$$

Fix $\ell<p<q<r$. For $S^{-}(q)<x<S^{-}(p)$, we have
$S(x)\in(\ell,r)$ and hence
$H_I(S(x))<M(S(x))\le(1+\eta)h(S(x))$. Thus $\Gamma_I(x)<0$,
and \Cref{thm:layer-rule} gives $I'=0$ almost everywhere on this
loss interval. It follows that $I(S^{-}(p))=I(S^{-}(q))$.
Consequently, $(H_I-\theta L)'$ is constant on $(\ell,r)$, and
$H_I-\theta L$ is affine on $[\ell,r]$.
At both endpoints of this interval, $H_I=M$ by continuity and
maximality, using $H_I(0)=M(0)=0$ and $H_I(1)=M(1)=1$ if an
endpoint is $0$ or $1$.

Now let $g$ be any convex minorant of $M-\theta L$. At every point
where $H_I=M$, we have $g\le M-\theta L=H_I-\theta L$.
In particular, this  holds at $\ell$ and $r$. 
For $\ell<p<r$, convexity of $g$ and the endpoint inequalities give
\begin{align*}
 g(p)
 &\le \frac{r-p}{r-\ell}g(\ell)
     +\frac{p-\ell}{r-\ell}g(r)\\&\le \frac{r-p}{r-\ell}(H_I-\theta L)(\ell)
     +\frac{p-\ell}{r-\ell}(H_I-\theta L)(r)\\&=(H_I-\theta L)(p),
\end{align*}
where the last equality follows from the affinity of $H_I-\theta L$
on $[\ell,r]$. Thus $g\le H_I-\theta L$ both where $H_I=M$ and
on every interval where $H_I<M$. Since $H_I-\theta L$ is itself
a convex minorant of $M-\theta L$, it is the greatest one. Hence
$\operatorname{co}(M-\theta L)=H_I-\theta L$, and
\eqref{eq:mmv-concave-envelope} gives $H=H_I$. In particular,
$H$ is continuously differentiable on $(0,1)$.

\textit{Step 4. Recover the optimal indemnity.}
For $x>t_0$, Steps 1 and 2 give
$H_I(S(x))\le(1+\eta)h(S(x))<1$. Applying
\eqref{eq:HI-tail-bound} at $p=S(x)$ yields $H_I'(S(x))>0$.
Since $H=H_I$ and $S^{-}(S(x))=x$, equation~\eqref{HI'} becomes
$$
 H'(S(x))=\theta(a_I+x-I(x)),\qquad x>t_0.
$$
In particular, $a_I+x-I(x)>0$ for $x>t_0$. Letting $x\downarrow
t_0$ and using continuity of $I$ and $I(t_0)=0$, we obtain
$a_I+t_0\ge0$. Evaluating \eqref{HI'} at $S(t_0)$ therefore gives
$H'(S(t_0))=\theta(a_I+t_0)$, using the left derivative if
$S(t_0)=1$. Subtracting eliminates $a_I$ and gives
$$
 I(x)=x-t_0-\frac{H'(S(x))-H'(S(t_0))}{\theta},
 \qquad x>t_0.
$$
Together with $I(x)=0$ for $0\le x\le t_0$, this proves
\eqref{eq:mmv-concave-indemnity}.
\end{proof}

\begin{remark}
    Under the optimal indemnity specified in \eqref{eq:mmv-concave-indemnity}, the policyholder retains the entire loss up to $t_0$. For any additional loss $x>t_0$, the policyholder's retained amount increases by
    \[
    R_{I^*}(x)-R_{I^*}(t_0) =\frac{H'(S(x))-H'(S(t_0))}{\theta}.
    \]
\end{remark}

The following example illustrates the convex minorant construction and yields an optimal coinsurance stop-loss contract.

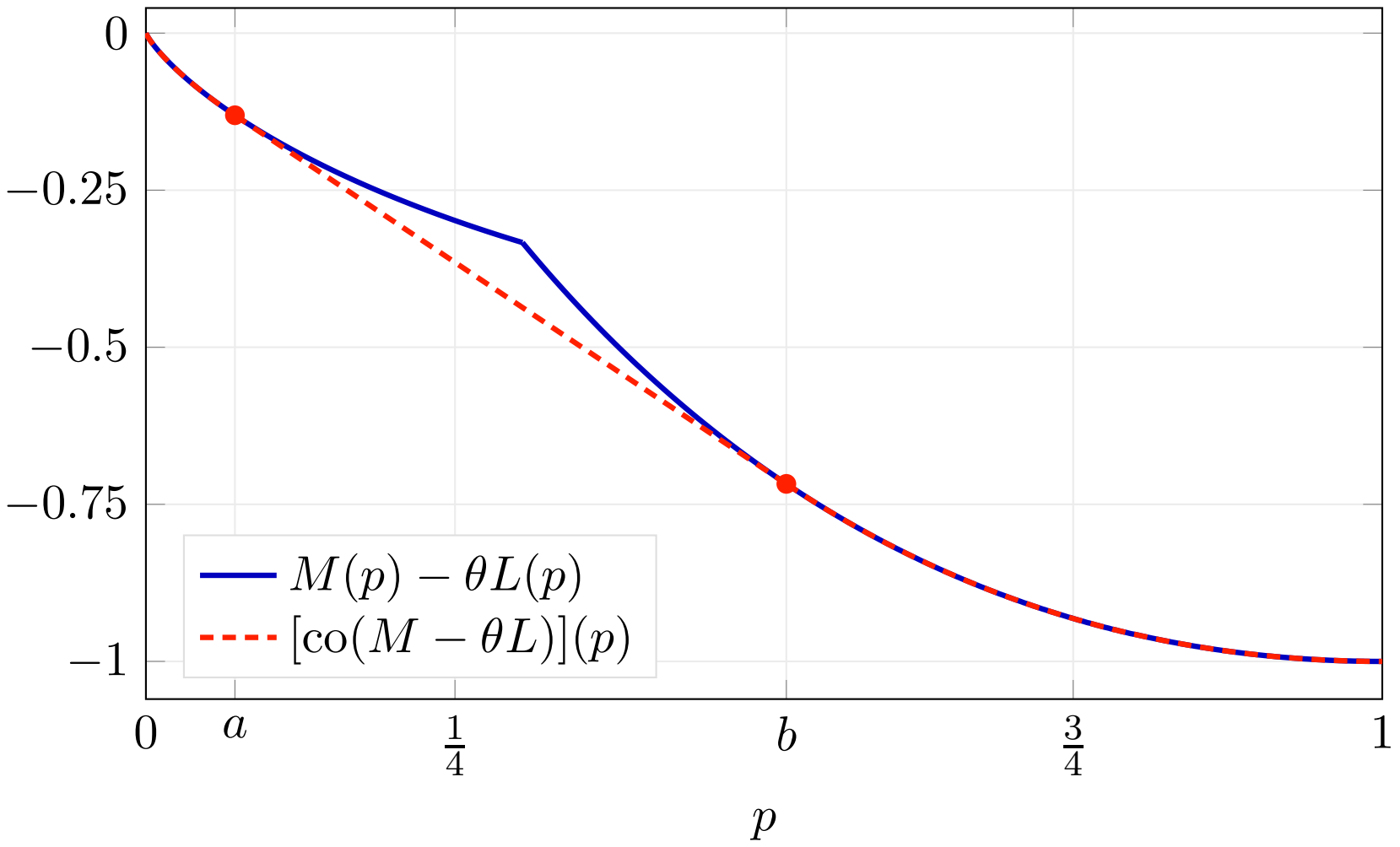
\begin{figure}[htbp]
\centering
\begin{tikzpicture}
\pgfmathdeclarefunction{ell}{1}{%
  \pgfmathparse{#1*(1-ln(max(#1,1e-9)))}%
}
\begin{axis}[
  width=0.7\textwidth,height=7cm,
  xmin=0,xmax=1,ymin=-1.06,ymax=0.04,
  xlabel={$p$},ylabel={},
  xtick={0,0.07199740882444,0.25,0.51799935220611,0.75,1},
  xticklabels={$0$,$a$,$\frac14$,$b$,$\frac34$,$1$},
  ytick={-1,-0.75,-0.5,-0.25,0},
  grid=major,grid style={gray!15},
  legend style={
    at={(0.03,0.03)},anchor=south west,
    draw=gray!25,fill=white,cells={anchor=west}
  }
]
  \addplot[blue!75!black,very thick,
    domain=0:0.30457614244103,samples=401]
    {-0.5*ell(x)};
  \addlegendentry{$M(p)-\theta L(p)$}

  \addplot[blue!75!black,very thick,forget plot,
    domain=0.30457614244103:1,samples=401]
    {1-2*ell(x)};

  \addplot[red!75!orange,very thick,densely dashed,
    domain=0:0.07199740882444,samples=201]
    {-0.5*ell(x)};
  \addlegendentry{$[\operatorname{co}(M-\theta L)](p)$}

  \addplot[red!75!orange,very thick,densely dashed,
    forget plot,
    domain=0.07199740882444:0.51799935220611,samples=2]
    {2*ln(0.51799935220611)*x-0.07199740882444/2};

  \addplot[red!75!orange,very thick,densely dashed,
    forget plot,domain=0.51799935220611:1,samples=301]
    {1-2*ell(x)};

  \addplot[only marks,mark=*,mark size=2pt,
    red!75!orange,forget plot]
    coordinates {
      (0.07199740882444,-0.13071580092850)
      (0.51799935220611,-0.71745926583208)
    };
\end{axis}
\end{tikzpicture}

\caption{The function $M-\theta L$ and its greatest convex
minorant for $X\sim\mathrm{Exp}(1)$,
$h(p)=p(1-\log p)$, $\eta=0.5$, and $\theta=2$.
The minorant is affine between the tangent points
$a\approx0.072$ and $b\approx0.518$,
and coincides with the original function elsewhere.}
\label{fig:concave-example-envelope}
\end{figure}

\begin{example}\label{ex:concave-coinsurance}
Let $X$ be exponentially distributed with mean one. Take
$h(p)=p(1-\log p)$ for $0<p\le1$, with $h(0)=0$, and set
$\eta=0.5$ and $\theta=2$. Then $S(x)=e^{-x}$,
$L(p)=p(1-\log p)$, and $M-\theta L=\min\{-L/2,1-2L\}$.

Figure~\ref{fig:concave-example-envelope} shows how the common
tangent joins the two branches of $M-\theta L$. Let $a<b$ denote
the respective points of tangency. Since $L'(p)=-\log p$, matching
the slopes gives $(\log a)/2=2\log b$, so $a=b^4$. Matching the
intercepts gives $-a/2=1-2b$, hence $4b-b^4=2$. The solution
satisfies $a\approx0.072$ and $b\approx0.518$. On $[a,b]$, every
convex minorant lies below the line joining the two points of
tangency. Thus the greatest convex minorant is
$$
 \operatorname{co}(M-\theta L)(p)=
 \begin{cases}
  -L(p)/2, & 0\le p\le a,\\
  2(\log b)p-a/2, & a<p<b,\\
  1-2L(p), & b\le p\le1.
 \end{cases}
$$
Differentiating $H=2L+\operatorname{co}(M-\theta L)$ gives
$$
 H'(S(x))=
 \begin{cases}
  0, & 0\le x\le-\log b,\\
  2(x+\log b), & -\log b<x\le-\log a,\\
  3x/2, & x>-\log a.
 \end{cases}
$$
The threshold $t_0$ satisfies $L(e^{-t_0})=2/3$. Since
$L(a)<2/3<L(b)$, it lies on the middle branch, where
$H'(S(x))-H'(S(t_0))=2(x-t_0)$. Substitution into
\eqref{eq:mmv-concave-indemnity} gives $I^*(x)=0$ up to
$x=-\log a$ and $I^*(x)=x/4+\log b$ above it. Since $a=b^4$,
the optimal indemnity takes the coinsurance stop-loss form
$
 I^*(x)=(x-d)_+/4$ 
with $ d=-\log a=-4\log b\approx2.63.
$
The insurer covers $25\%$ of the loss above the deductible.
\end{example}

We conclude this section by examining when a standard stop-loss contract
of the form $I_d(x)=(x-d)_+$ is optimal. 

\begin{proposition}\label{prop:concave-no-background}
Suppose that $h$ is concave, and let $\lambda=(1+\eta)h'(0+)$, where $h'(0+)=\lim_{p\downarrow0}h(p)/p$ may be infinite.
If $\lambda<\infty$ and
\begin{equation}\label{eq:concave-linear-tail}
 h(p)=h'(0+)p,\qquad 0\le p\le \frac{1}{\lambda},
\end{equation}
then, for every $\theta>0$, an optimal indemnity is $I_{d_\theta}(x)=(x-d_\theta)_+$, where $d_\theta\ge0$ is a finite solution of
\begin{equation}\label{eq:concave-deductible}
 \E[(\lambda-\theta(d_\theta-X)_+)_+]=1.
\end{equation}
If $X$ has an atomless distribution and $S(x)>0$ for every $x\ge0$, the existence of an optimal stop-loss contract for every $\theta>0$ also requires $\lambda<\infty$ and \eqref{eq:concave-linear-tail}.
\end{proposition}

\begin{proof}
Suppose that $\lambda<\infty$ and \eqref{eq:concave-linear-tail} holds. Since $h$ is concave and $h(0)=0$, $h(p)/p$ is decreasing on $(0,1]$. In particular, $h'(0+) \ge h(1)=1$, so $\lambda\ge1$. For fixed $\theta>0$, the function $d \longmapsto \E[(\lambda-\theta(d-X)_+)_+]$ is decreasing and continuous on $d\in[0,\infty)$. It equals $\lambda$ at $d=0$ and tends to zero as $d\to\infty$. Hence \eqref{eq:concave-deductible} has a finite nonnegative solution.
For any such solution $d_\theta$, applying $(d_\theta-X)_+=d_\theta-X\wedge d_\theta$ to \eqref{eq:concave-deductible} yields
$$
\theta\E[(\lambda/\theta-d_\theta+X\wedge d_\theta)_+]=1.
$$
By \eqref{eq:mmv-density-no-background}, $a_{I_{d_\theta}}$ is
the unique solution of $\theta\E[(a+X\wedge d_\theta)_+]=1$. It then follows that $a_{I_{d_\theta}}=\lambda/\theta-d_\theta$. Substituting into \eqref{eq:mmv-density-no-background} gives
$Z_{W_{I_{d_\theta}}} =(\lambda-\theta(d_\theta-X)_+)_+$. 
In particular,  $0 \le Z_{W_{I_{d_\theta}}} \le \lambda$, with $Z_{W_{I_{d_\theta}}}=\lambda$ on $\{X>d_\theta\}$.

By \eqref{eq:concave-linear-tail}, $(1+\eta)h(p)=\lambda p$ for $p\le1/\lambda$. For $p\ge1/\lambda$, since $h$ is increasing, it follows that $(1+\eta)h(p)\ge(1+\eta)h(1/\lambda)=1$. 
Thus, for every $t\ge0$,
\[
 \E[Z_{W_{I_{d_\theta}}}\1_{\{X>t\}}]
 \le\min\{1,\lambda S(t)\}
 \le(1+\eta)h(S(t)).
\]
where the first inequality uses $\mathbb E[Z_{W_{I_{d_\theta}}}]=1$ and $Z_{W_{I_{d_\theta}}}\le\lambda$. Hence $\Gamma_{I_{d_\theta}}(t) \le 0$.
For $t\ge d_\theta$, we have $\Gamma_{I_{d_\theta}}(t)=0$. Indeed, since $Z_{W_{I_{d_\theta}}}=\lambda$ on $\{X>d_\theta\}$, it follows that $\lambda S(d_\theta) = \E[Z_{W_{I_{d_\theta}}}\1_{\{X>d_\theta\}}] \le 1$.
Thus $S(t) \le S(d_\theta) \le 1/\lambda$ for $t\ge d_\theta$, and \eqref{eq:concave-linear-tail} implies
\[
\E[Z_{W_{I_{d_\theta}}}\1_{\{X>t\}}] = \lambda S(t)=(1+\eta)h(S(t)),
\]
i.e., $\Gamma_{I_{d_\theta}}(t)=0$.
Consequently, $\Gamma_{I_{d_\theta}}\le0$ below $d_\theta$ and $\Gamma_{I_{d_\theta}}=0$ above it.
Thus $I_{d_\theta}(x)=(x-d_\theta)_+$ satisfies \Cref{thm:layer-rule} and is optimal.

Conversely, suppose that $X$ has an atomless distribution, $S(x)>0$ for every $x\ge0$, and an optimal stop-loss contract exists for every $\theta>0$.
By \Cref{prop:steep-distortion}, $\lambda<\infty$.
If $\lambda=1$, then $\eta=0$ and $h'(0+)=1$, which directly yields $1 = h(1) \le h(p)/p \le h'(0+) = 1$, so \eqref{eq:concave-linear-tail} holds.
It remains to consider $\lambda>1$.

For each $\theta$, let $d_\theta$ be an optimal deductible. 
Suppose that $d_\theta=0$. Under full insurance $I_0(x)=x$, we have $Z_{W_{I_0}}=1$ and $A_{I_0}(t)=1$. Since $C_h(t)\to\lambda>1$ as $t\to\infty$, we have $A_{I_0}(t) < C_h(t)$ for all sufficiently large $t$, contrary to \Cref{thm:layer-rule} because $I_0'=1$. 
Hence $d_\theta>0$.

Under $I_{d_\theta}$, $Z_{W_{I_{d_\theta}}} = \theta(a_{I_{d_\theta}}+X\wedge d_\theta)_+$.
Since $1=\E[Z_{W_{I_{d_\theta}}}] \le \theta(a_{I_{d_\theta}}+d_\theta)_+$,
we obtain $\theta(a_{I_{d_\theta}}+d_\theta)\ge1$.
Moreover, on $\{X>t\}$, 
$$
0 \le \theta(a_{I_{d_\theta}}+d_\theta)-Z_{W_{I_{d_\theta}}} \le \theta\bigl(d_\theta-X\wedge d_\theta\bigr)
= \theta(d_\theta-X)_+ \le \theta(d_\theta-t)_+.
$$
Taking conditional expectations given $\{X>t\}$ yields
$0\le\theta(a_{I_{d_\theta}}+d_\theta)
-A_{I_{d_\theta}}(t)\le\theta(d_\theta-t)_+$.
Thus $A_{I_{d_\theta}}(t) \to \theta(a_{I_{d_\theta}}+d_\theta)$ as
$t\uparrow d_\theta$, and $A_{I_{d_\theta}}(t)=\theta(a_{I_{d_\theta}}+d_\theta)$ for every $t\ge d_\theta$.

The layer rule gives $A_{I_{d_\theta}}(t)\le C_h(t)$
for almost every $t<d_\theta$.
Letting $t\uparrow d_\theta$ yields
$\theta(a_{I_{d_\theta}}+d_\theta)
\le\lim_{t\uparrow d_\theta}C_h(t)\le C_h(d_\theta)$.
For almost every $t>d_\theta$, the layer rule instead gives
$C_h(t)\le A_{I_{d_\theta}}(t)
=\theta(a_{I_{d_\theta}}+d_\theta)$.
Letting $t\to\infty$ yields
$\lambda\le\theta(a_{I_{d_\theta}}+d_\theta)$.
Together with $C_h(d_\theta)\le\lambda$, this gives
\[
 \theta(a_{I_{d_\theta}}+d_\theta)
 \le C_h(d_\theta)\le\lambda
 \le\theta(a_{I_{d_\theta}}+d_\theta).
\]
Consequently, $C_h(d_\theta)=\lambda$ and $Z_{W_{I_{d_\theta}}} = (\lambda-\theta(d_\theta-X)_+)_+$.
This density implies $\lambda \1_{\{X>d_\theta\}} \le Z_{W_{I_{d_\theta}}} \le \lambda \1_{\{X>d_\theta-\lambda/\theta\}}$ a.s.
Taking expectations and using $\E[Z_{W_{I_{d_\theta}}}]=1$, we obtain
$\lambda S(d_\theta)\le1
\le\lambda\Pp(X>d_\theta-\lambda/\theta)$.
Uniform continuity of the atomless survival function yields
\[
 0\le\frac1\lambda-S(d_\theta)
 \le\Pp(d_\theta-\lambda/\theta<X\le d_\theta)
 \to0
 \qquad\text{as }\theta\to\infty.
\]
Hence $S(d_\theta)\to1/\lambda$ as $\theta\to\infty$.

For any $0<p<1/\lambda$, we have $p<S(d_\theta)$ for all sufficiently large $\theta$. Since $C_h(d_\theta)=\lambda$ and $h(p)/p$ is decreasing,
\[
 h'(0+)
 \ge\frac{h(p)}p
 \ge\frac{h(S(d_\theta))}{S(d_\theta)}
 =\frac{\lambda}{1+\eta}
 =h'(0+).
\]
Thus $h(p)=h'(0+)p$ for $0<p<1/\lambda$. The equality holds at $0$ by $h(0)=0$ and extends to $1/\lambda$ by continuity of $h$.
This proves \eqref{eq:concave-linear-tail}.
\end{proof}

\begin{remark}
\Cref{prop:concave-no-background} shows that a finite initial slope and linearity of $h$ on $[0,1/\lambda]$ ensure that a stop-loss contract is optimal for every $\theta>0$. These conditions are also necessary when $X$ is atomless and has unbounded support.
Two widely used concave distortion functions are the Expected Shortfall (ES) distortion and the power distortion. 
For a nonnegative integrable loss $Y$ and a confidence level
$\beta\in[0,1)$, Expected Shortfall (ES) is defined by
\begin{equation}\label{eq:ES}
 \mathrm{ES}_\beta(Y)
 =\frac{1}{1-\beta}\int_\beta^1 \mathrm{VaR}_u(Y)\dd u,
\end{equation}
where $\mathrm{VaR}_u(Y)=\inf\{y\ge0:\Pp(Y\le y)\ge u\}$.
The corresponding distortion $h(p)=\min\{p/(1-\beta),1\}$ is
linear on $[0,1-\beta]$. Since
$1/\lambda=(1-\beta)/(1+\eta)\le1-\beta$,
\eqref{eq:concave-linear-tail} holds, and an optimal deductible
is given by \eqref{eq:concave-deductible} for every $\theta>0$.
At $\beta=0$, we have $h(p)=p$ on $[0,1]$, which gives the
expected-value premium $\Pi(I)=(1+\eta)\E[I(X)]$.
For the power distortion $h(p)=p^\alpha$ with $0<\alpha<1$,
we have $h'(0+)=\infty$. If $X$ has unbounded support,
\Cref{prop:steep-distortion} rules out an optimal stop-loss
contract with a finite deductible for any $\theta>0$.
We derive the optimal indemnities for these pricing rules in the next section.
\end{remark}

\section{Special cases of distortion pricing}
\label{sec:special-premiums}

Building on the results of Section~\ref{sec:no-background}, we
characterize optimal indemnities in three special cases of distortion
pricing, including mean--VaR premiums, mean--ES premiums, and
premiums based on power distortions.

\subsection{Mean--VaR premiums}
\label{sec:mean-var-premium}

For a confidence level $\alpha\in(0,1)$ and a weight $\beta>0$,
the mean--VaR premium applies the loading factor $1+\eta$ to a
weighted average of the expected indemnity and its VaR,
\begin{equation}\label{eq:mean-var-premium}
 \Pi(I)=\frac{1+\eta}{1+\beta}
 \bigl(\E[I(X)]+\beta\,\mathrm{VaR}_\alpha(I(X))\bigr).
\end{equation}
The corresponding distortion
$h(p)=(p+\beta\1_{\{p>1-\alpha\}})/(1+\beta)$
has a jump at $p=1-\alpha$ and is therefore neither convex nor concave.

Since every admissible indemnity $I$ is continuous and increasing,
$\mathrm{VaR}_\alpha(I(X))=I(\mathrm{VaR}_\alpha(X))$.
Writing $\gamma=(1+\eta)/(1+\beta)$ and using
$I(x)=\int_0^x I'(t)\dd t$, we obtain
\[
 \Pi(I)
 =\gamma\E[I(X)]+\beta\gamma I(\mathrm{VaR}_\alpha(X))
 =\int_0^\infty
   \bigl(\gamma S(t)+\beta\gamma\1_{\{t<\mathrm{VaR}_\alpha(X)\}}\bigr)
   I'(t)\dd t.
\]
We now characterize an optimal indemnity under mean--VaR pricing.

\begin{proposition}\label{prop:special-mean-var}
Let $I(x)=(x-\mathrm{VaR}_\alpha(X))_+$. Under the mean--VaR
premium \eqref{eq:mean-var-premium}, an optimal indemnity $I^*$
can be chosen as follows.
\begin{enumerate}
\item[(i)] If $\E[(Z_{W_I}-\gamma)_+]\le\beta\gamma$, then
$I^*(x)=(x-d)_+$, where
\begin{equation}\label{eq:mean-var-deductible}
 d=\inf\Bigl\{t\ge\mathrm{VaR}_\alpha(X):
       \E[(\gamma-\theta(t-X)_+)_+]\le1\Bigr\}.
\end{equation}
In particular, $d=\mathrm{VaR}_\alpha(X)$ whenever $\gamma\le1$.

\item[(ii)] If $\E[(Z_{W_I}-\gamma)_+]>\beta\gamma$, then
\begin{equation}\label{eq:mean-var-two-layers}
 I^*(x)=(x-d_1)_+-(x-d_2)_+
        +(x-\mathrm{VaR}_\alpha(X))_+,
\end{equation}
where $0\le d_1<d_2<\mathrm{VaR}_\alpha(X)$ satisfy
\begin{equation}\label{eq:mean-var-thresholds}
 \E[(\gamma-\theta(d_1-X)_+)_+]=1-\beta\gamma,
 \qquad
 \theta\int_{d_2}^{\mathrm{VaR}_\alpha(X)}S(t)\dd t
 =\beta\gamma.
\end{equation}
\end{enumerate}
\end{proposition}

\begin{proof}
For any $J\in\cI$, \eqref{eq:GammaI} becomes
\begin{equation}\label{eq:mean-var-gamma}
 \Gamma_J(t)
 =\E[(Z_{W_J}-\gamma)\1_{\{X>t\}}]
  -\beta\gamma\1_{\{t<\mathrm{VaR}_\alpha(X)\}}.
\end{equation}
Throughout the proof, $I(x)=(x-\mathrm{VaR}_\alpha(X))_+$.

{(i)}
Suppose that $\E[(Z_{W_I}-\gamma)_+]\le\beta\gamma$.
Let $d$ be given by \eqref{eq:mean-var-deductible} and set
$I^*(x)=(x-d)_+$. If
$\E[(\gamma-\theta(\mathrm{VaR}_\alpha(X)-X)_+)_+]\le1$,
then $d=\mathrm{VaR}_\alpha(X)$ by definition. Otherwise, since
$t\mapsto\E[(\gamma-\theta(t-X)_+)_+]$ is continuous and decreases
to zero, $d>\mathrm{VaR}_\alpha(X)$ and
$\E[(\gamma-\theta(d-X)_+)_+]=1$.

Since $X\wedge d=d-(d-X)_+$, \eqref{eq:mmv-density-no-background}
gives
\[
 Z_{W_{I^*}}
 =\bigl(\theta(a_{I^*}+d)-\theta(d-X)_+\bigr)_+.
\]
Here $\theta(a_{I^*}+d)$ is the unique $c$ satisfying
$\E[(c-\theta(d-X)_+)_+]=1$. Comparing this equation with
$\E[(\gamma-\theta(d-X)_+)_+]\le1$ gives
$\theta(a_{I^*}+d)\ge\gamma$, with equality if
$d>\mathrm{VaR}_\alpha(X)$.

For $t\ge d$, we have $Z_{W_{I^*}}=\theta(a_{I^*}+d)$ on $\{X>t\}$, so \eqref{eq:mean-var-gamma} yields $\Gamma_{I^*}(t)=(\theta(a_{I^*}+d)-\gamma)S(t)\ge0$.
For $t<d$, there are two cases. If $d=\mathrm{VaR}_\alpha(X)$, then $I^*=I$. By \eqref{eq:mean-var-gamma} and the assumption in part~\textup{(i)}, it follows that  $\Gamma_{I^*}(t)\le\E[(Z_{W_I}-\gamma)_+]-\beta\gamma\le0$.
If $d>\mathrm{VaR}_\alpha(X)$, then $\theta(a_{I^*}+d)=\gamma$, so $Z_{W_{I^*}}\le\gamma$ and \eqref{eq:mean-var-gamma} again gives $\Gamma_{I^*}(t)\le0$. Thus $I^*$ is optimal by \Cref{thm:layer-rule}. 
Finally, if $\gamma\le1$, then $\mathbb E[(\gamma-\theta(t-X)_+)_+] \le \gamma \le 1$ for every $t\ge0$. Hence \eqref{eq:mean-var-deductible} gives $d=\mathrm{VaR}_\alpha(X)$.

{(ii)}
Suppose that $\E[(Z_{W_I}-\gamma)_+]>\beta\gamma$.
Set $s=\gamma/\theta-a_I$,
so that $\theta a_I=\gamma-\theta s$. 
Substituting into \eqref{eq:mmv-density-no-background} yields
\[
 Z_{W_I}
 =\theta\bigl(a_I+X\wedge\mathrm{VaR}_\alpha(X)\bigr)_+
 =\bigl(\gamma+\theta((X\wedge\mathrm{VaR}_\alpha(X))-s)\bigr)_+.
\]
If $s\ge\mathrm{VaR}_\alpha(X)$,  then $Z_{W_I}\le\gamma$.
If $s\le0$, then $Z_{W_I}\ge\gamma$ and
$\E[(Z_{W_I}-\gamma)_+]=1-\gamma=\beta\gamma-\eta\le\beta\gamma$.
Both cases contradict the assumption. Hence
$0<s<\mathrm{VaR}_\alpha(X)$.

We show that \eqref{eq:mean-var-thresholds} admits solutions with
$d_1<s<d_2$. Since $s<\mathrm{VaR}_\alpha(X)$, we have
$Z_{W_I}=(\gamma-\theta(s-X))_+\le\gamma$ on $\{X\le s\}$ and
$Z_{W_I}=\gamma+\theta((X\wedge\mathrm{VaR}_\alpha(X))-s)>\gamma$
on $\{X>s\}$.
It follows that $\min\{Z_{W_I},\gamma\}=(\gamma-\theta(s-X)_+)_+$.
Since $\E[Z_{W_I}]=1$, the assumption in part~\textup{(ii)} gives
\[
 \E[(\gamma-\theta(s-X)_+)_+]
 =\E[\min\{Z_{W_I},\gamma\}]
 =1-\E[(Z_{W_I}-\gamma)_+]<1-\beta\gamma.
\]
At $d_1=0$, the expectation in the first equation of
\eqref{eq:mean-var-thresholds} equals $\gamma=1-\beta\gamma+\eta\ge1-\beta\gamma$. By continuity in $d_1$,
this equation has a solution in $[0,s)$.

Similarly, $(Z_{W_I}-\gamma)_+$ is zero on $\{X\le s\}$ and equals
$\theta((X\wedge\mathrm{VaR}_\alpha(X))-s)$ on $\{X>s\}$. Hence, by Tonelli's theorem and the assumption in part~\textup{(ii)},
\[
 \E[(Z_{W_I}-\gamma)_+]
 =\theta\E\!\left[\int_s^{\mathrm{VaR}_\alpha(X)}
                    \1_{\{X>t\}}\dd t\right]
 =\theta\int_s^{\mathrm{VaR}_\alpha(X)}S(t)\dd t
 >\beta\gamma.
\]
As the lower limit increases from $s$ to $\mathrm{VaR}_\alpha(X)$,
the integral decreases continuously to zero.
Thus the second equation in \eqref{eq:mean-var-thresholds} admits a
solution $d_2\in(s,\mathrm{VaR}_\alpha(X))$.

For $I^*$ in \eqref{eq:mean-var-two-layers}, the retention is
$R_{I^*}(x)=(x\wedge d_1)+((x\wedge\mathrm{VaR}_\alpha(X))-d_2)_+$.
Taking $a=\gamma/\theta-d_1$ and using $d_1<d_2$, we obtain
\begin{equation}\label{Mean-VaR-Z}
\theta(a+R_{I^*}(X))_+
=(\gamma-\theta(d_1-X)_+)_+
+\theta((X\wedge\mathrm{VaR}_\alpha(X))-d_2)_+. 
\end{equation}
Taking expectations and applying Tonelli's theorem, we deduce from \eqref{eq:mean-var-thresholds} that
\[
\E[\theta(a+R_{I^*}(X))_+] 
=\E[(\gamma-\theta(d_1-X)_+)_+]
+\theta\int_{d_2}^{\operatorname{VaR}_\alpha(X)}S(u)\dd u
=(1-\beta\gamma)+\beta\gamma
=1.
\]
Hence, \eqref{eq:mmv-density-no-background} implies
$a_{I^*}=\gamma/\theta-d_1$ and $Z_{W_{I^*}}$ is given by the right-hand side of \eqref{Mean-VaR-Z}.

To verify optimality, note from \eqref{Mean-VaR-Z} that
$Z_{W_{I^*}}<\gamma$ on $\{X<d_1\}$, $Z_{W_{I^*}}=\gamma$ on $\{d_1\le X\le d_2\}$, and $Z_{W_{I^*}}>\gamma$ on $\{X>d_2\}$.
Since $d_2<\mathrm{VaR}_\alpha(X)$, it follows from \eqref{eq:mean-var-gamma} and \eqref{Mean-VaR-Z} that
\[
\begin{aligned}
\Gamma_{I^*}(d_2)
=\E[(Z_{W_{I^*}}-\gamma) \mathbf1_{\{X>d_2\}}]-\beta\gamma
=\theta\int_{d_2}^{\operatorname{VaR}_\alpha(X)} S(u)\dd u - \beta\gamma
=0.
\end{aligned}
\]
For $t<\mathrm{VaR}_\alpha(X)$, we have
\[
\Gamma_{I^*}(t)-\Gamma_{I^*}(d_2)
=
\begin{cases}
\phantom{-}\mathbb E\!\left[(Z_{W_{I^*}}-\gamma)
  \mathbf 1_{\{t<X\le d_2\}}\right],
  &0\le t\le d_2,\\[4pt]
-\mathbb E\!\left[(Z_{W_{I^*}}-\gamma)
  \mathbf 1_{\{d_2<X\le t\}}\right],
  &d_2<t<\mathrm{VaR}_\alpha(X).
\end{cases}
\]
Both expressions are nonpositive by \eqref{Mean-VaR-Z}.
Moreover, if $d_1 \le t < d_2$, then $Z_{W_{I^*}}=\gamma$ on $\{t<X\le d_2\}$, so the first expression vanishes. 
Consequently, $\Gamma_{I^*}(t)\le 0$ on $\{0 \le t < \mathrm{VaR}_\alpha(X)\}$, with equality on $\{d_1\le t\le d_2\}$.
For $t\ge\mathrm{VaR}_\alpha(X)$, the VaR term in
\eqref{eq:mean-var-gamma} is zero, and
$Z_{W_{I^*}}-\gamma=\theta(\mathrm{VaR}_\alpha(X)-d_2)$ on
$\{X>t\}$. Hence
$\Gamma_{I^*}(t)=\theta(\mathrm{VaR}_\alpha(X)-d_2)S(t)\ge0$.
Since $I^{*\prime}=1$ on $(d_1,d_2)$ and
$(\mathrm{VaR}_\alpha(X),\infty)$, where $\Gamma_{I^*}\ge0$, and $I^{*\prime}=0$ on the remaining open intervals, where $\Gamma_{I^*}\le0$, $I^*$ satisfies the optimality conditions in \Cref{thm:layer-rule} and is therefore optimal.

\end{proof}

\subsection{Mean--ES premiums}
\label{sec:mean-cvar-premium}
We next consider the mean--ES premium of \citet{TanEtAl2020}.
For a confidence level $\alpha\in(0,1)$ and a weight $\beta>0$,
the premium is
\begin{equation}\label{eq:special-mean-cvar-premium}
 \Pi(I)=\frac{1+\eta}{1+\beta}
 \bigl(\E[I(X)]+\beta\,\mathrm{ES}_\alpha(I(X))\bigr),
\end{equation}
where $\mathrm{ES}_\alpha$ is defined in \eqref{eq:ES}.
As in the mean--VaR case, write $\gamma=(1+\eta)/(1+\beta)$.
The corresponding distortion is concave and satisfies
$(1+\eta)h(p)=\gamma\bigl(p+\beta\min\{p/(1-\alpha),1\}\bigr)$.
Thus the parameter $\lambda$ in \Cref{prop:concave-no-background}
is given by
\[
 \lambda=\lim_{p\downarrow0}\frac{(1+\eta)h(p)}{p}
 =(1+\eta)h'(0+)
 =\gamma\left(1+\frac{\beta}{1-\alpha}\right).
\]

Since $h$ is linear on $[0,1-\alpha]$ and has slope
$\gamma/(1+\eta)$ on $(1-\alpha,1)$,
condition~\eqref{eq:concave-linear-tail} holds precisely when
$1/\lambda\le1-\alpha$, or equivalently,
$\eta\ge\alpha/(1-\alpha+\beta)$. Under this condition,
\Cref{prop:concave-no-background} gives an optimal stop-loss
contract $I(x)=(x-d_\theta)_+$ for every $\theta>0$, where
$d_\theta\ge0$ solves
\begin{equation}\label{eq:special-mean-cvar-stop}
 \E[(\lambda-\theta(d_\theta-X)_+)_+]=1.
\end{equation}
 The following proposition determines when it is optimal
and gives a two-layer contract otherwise.

\begin{proposition}\label{prop:special-mean-cvar}
Choose any $d_\theta\ge0$ satisfying
\eqref{eq:special-mean-cvar-stop} and set $I(x)=(x-d_\theta)_+$.
Under the mean--ES premium \eqref{eq:special-mean-cvar-premium},
an optimal indemnity $I^*$ can be chosen as follows.
\begin{enumerate}
\item[(i)] If
\begin{equation}\label{eq:special-mean-cvar-test}
 \E[(Z_{W_I}-\gamma)_+]\le\beta\gamma,
\end{equation}
then $I^*(x)=(x-d_\theta)_+$.

\item[(ii)] If $\E[(Z_{W_I}-\gamma)_+]>\beta\gamma$, then
\begin{equation}\label{eq:special-mean-cvar-layers}
 I^*(x)=(x-d_1)_+-(x-d_2)_++(x-d_3)_+,
\end{equation}
where the thresholds can be chosen to satisfy
$0\le d_1<d_2\le\mathrm{VaR}_\alpha(X)<d_3$ and
\begin{align}
 \E[(\gamma-\theta(d_1-X)_+)_+]
 &=1-\beta\gamma,
 \label{eq:special-mean-cvar-first}\\
 \theta\int_{d_2}^{d_3}S(t)\dd t
 &=\beta\gamma,
 \qquad d_3-d_2=\frac{\lambda-\gamma}{\theta}.
 \label{eq:special-mean-cvar-second}
\end{align}
\end{enumerate}
\end{proposition}

\begin{proof}
For any $J\in\cI$, substituting
$(1+\eta)h(S(t))=\min\{\lambda S(t),\gamma S(t)+\beta\gamma\}$
into \eqref{eq:GammaI} gives
\begin{equation}\label{eq:mean-es-gamma}
 \Gamma_J(t)=\max\Bigl\{
   \E[(Z_{W_J}-\lambda)\1_{\{X>t\}}],
   \E[(Z_{W_J}-\gamma)\1_{\{X>t\}}]-\beta\gamma
 \Bigr\}.
\end{equation}
In particular, if $Z_{W_J}\le\lambda$ and
$\E[(Z_{W_J}-\gamma)_+]\le\beta\gamma$, then $\Gamma_J(t)\le0$
for every $t$, since
$(Z_{W_J}-\gamma)\1_{\{X>t\}}\le(Z_{W_J}-\gamma)_+$.

A finite solution of \eqref{eq:special-mean-cvar-stop} exists
because $d\mapsto\E[(\lambda-\theta(d-X)_+)_+]$ is continuous,
equals $\lambda>1$ at $d=0$, and tends to zero as $d\to\infty$.
For $I(x)=(x-d_\theta)_+$, the retained loss is
$X\wedge d_\theta=d_\theta-(d_\theta-X)_+$. Taking
$a=\lambda/\theta-d_\theta$ therefore gives
$\theta(a+X\wedge d_\theta)_+=(\lambda-\theta(d_\theta-X)_+)_+$.
Its expectation is one by \eqref{eq:special-mean-cvar-stop}, so
\eqref{eq:mmv-density-no-background} gives
$a_I=\lambda/\theta-d_\theta$ and
$Z_{W_I}=(\lambda-\theta(d_\theta-X)_+)_+$.

{(i)}
Suppose that $\E[(Z_{W_I}-\gamma)_+]\le\beta\gamma$.
Since $Z_{W_I}\le\lambda$, \eqref{eq:mean-es-gamma} gives
$\Gamma_I(t)\le0$ for every $t$. For $t\ge d_\theta$, we have
$Z_{W_I}=\lambda$ on $\{X>t\}$, so
$\E[(Z_{W_I}-\lambda)\1_{\{X>t\}}]=0$.
The maximum in \eqref{eq:mean-es-gamma} is therefore zero for
$t\ge d_\theta$. Since $I'=0$ below $d_\theta$ and $I'=1$
above it, \Cref{thm:layer-rule} proves that $I$ is optimal.

{(ii)}
Suppose that $\E[(Z_{W_I}-\gamma)_+]>\beta\gamma$.
As in the mean--VaR case, set $s=\gamma/\theta-a_I$. Here
$s=d_\theta-(\lambda-\gamma)/\theta$, and hence
$Z_{W_I}=(\gamma+\theta((X\wedge d_\theta)-s))_+$.
Since $\lambda>\gamma$, we have $s<d_\theta$. If $s\le0$, then
$Z_{W_I}\ge\gamma$ and
$\E[(Z_{W_I}-\gamma)_+]=1-\gamma=\beta\gamma-\eta\le\beta\gamma$,
contrary to the assumption. Thus $0<s<d_\theta$.

On $\{X\le s\}$, we have $Z_{W_I}=(\gamma-\theta(s-X))_+\le\gamma$.
On $\{X>s\}$, we have $Z_{W_I}=\gamma+\theta((X\wedge d_\theta)-s)
>\gamma$. Consequently, \eqref{eq:mean-es-gamma} gives
\[
 \Gamma_I(s)
 \ge \E[(Z_{W_I}-\gamma)\1_{\{X>s\}}]-\beta\gamma
 =\E[(Z_{W_I}-\gamma)_+]-\beta\gamma>0.
\]
By right continuity, $\Gamma_I(t)>0$ throughout an interval
immediately to the right of $s$ and below $d_\theta$, where $I'=0$.
Thus  $I$ is not optimal by  \Cref{thm:layer-rule}.

We next show that the thresholds in
\eqref{eq:special-mean-cvar-first} and
\eqref{eq:special-mean-cvar-second} exist. The expression for
$Z_{W_I}$ on either side of $s$ gives
$\min\{Z_{W_I},\gamma\}=(\gamma-\theta(s-X)_+)_+$. Hence
\[
 \E[(\gamma-\theta(s-X)_+)_+]
 =1-\E[(Z_{W_I}-\gamma)_+]<1-\beta\gamma.
\]
At $d_1=0$, the expectation in \eqref{eq:special-mean-cvar-first}
equals $\gamma\ge1-\beta\gamma$, since
$(1+\beta)\gamma=1+\eta\ge1$. By continuity in $d_1$,
there is a solution $d_1\in[0,s)$.

Similarly, $(Z_{W_I}-\gamma)_+=\theta((X\wedge d_\theta)-s)_+$,
so $\theta\int_s^{d_\theta}S(t)\dd t
=\E[(Z_{W_I}-\gamma)_+]>\beta\gamma$.
Let $\ell=d_\theta-s=(\lambda-\gamma)/\theta$. By the definition
of $\mathrm{VaR}_\alpha(X)$, we have $S(t)>1-\alpha$ for
$t<\mathrm{VaR}_\alpha(X)$ and $S(t)\le1-\alpha$ for
$t\ge\mathrm{VaR}_\alpha(X)$. Hence
\[
 \theta\int_{\mathrm{VaR}_\alpha(X)}^{\mathrm{VaR}_\alpha(X)+\ell}
 S(t)\dd t
 \le \theta\ell(1-\alpha)
 =(\lambda-\gamma)(1-\alpha)=\beta\gamma.
\]
The function $r\mapsto\theta\int_r^{r+\ell}S(t)\dd t$ is continuous
and decreasing. Its value exceeds $\beta\gamma$ at $r=s$ and
is at most $\beta\gamma$ at $r=\mathrm{VaR}_\alpha(X)$. Thus
$s<\mathrm{VaR}_\alpha(X)$, and we can choose
$d_2\in(s,\mathrm{VaR}_\alpha(X)]$ such that
$\theta\int_{d_2}^{d_2+\ell}S(t)\dd t=\beta\gamma$.

Set $d_3=d_2+\ell$. Then \eqref{eq:special-mean-cvar-second} holds,
and the average of $S$ over $[d_2,d_3]$ is
\[
 \frac{1}{d_3-d_2}\int_{d_2}^{d_3}S(t)\dd t
 =\frac{\beta\gamma}{\lambda-\gamma}=1-\alpha.
\]
If $d_3\le\mathrm{VaR}_\alpha(X)$, then $S(t)>1-\alpha$ for every
$t\in(d_2,d_3)$, so this average would exceed $1-\alpha$.
Hence $d_2\le\mathrm{VaR}_\alpha(X)<d_3$.

With these thresholds, let $I^*$ be the indemnity in
\eqref{eq:special-mean-cvar-layers}. Its retention is
$R_{I^*}(x)=(x\wedge d_1)+((x\wedge d_3)-d_2)_+$.
Taking $a=\gamma/\theta-d_1$ gives
\[
 \theta(a+R_{I^*}(X))_+
 =(\gamma-\theta(d_1-X)_+)_+
  +\theta((X\wedge d_3)-d_2)_+.
\]
By \eqref{eq:special-mean-cvar-first} and
\eqref{eq:special-mean-cvar-second}, the expectation of this
expression is $(1-\beta\gamma)+\beta\gamma=1$. Thus
\eqref{eq:mmv-density-no-background} gives
$a_{I^*}=\gamma/\theta-d_1$ and
$Z_{W_{I^*}}=\theta(a_{I^*}+R_{I^*}(X))_+$.

To verify optimality, observe that $Z_{W_{I^*}}\le\gamma$ on
$\{X\le d_2\}$, with equality on $\{d_1\le X\le d_2\}$.
On $\{X>d_2\}$, we have
$Z_{W_{I^*}}=\gamma+\theta((X\wedge d_3)-d_2)$.
It follows that $Z_{W_{I^*}}\le\gamma+\theta(d_3-d_2)=\lambda$ and
\[
 \E[(Z_{W_{I^*}}-\gamma)_+]
 =\theta\int_{d_2}^{d_3}S(u)\dd u=\beta\gamma.
\]
Hence \eqref{eq:mean-es-gamma} gives $\Gamma_{I^*}(t)\le0$
for every $t$.

It remains to check equality on the two insured intervals.
For $d_1\le t\le d_2$, we have $Z_{W_{I^*}}=\gamma$ on
$\{t<X\le d_2\}$, and $Z_{W_{I^*}}>\gamma$ exactly when $X>d_2$.
Therefore
$\E[(Z_{W_{I^*}}-\gamma)\1_{\{X>t\}}]
=\E[(Z_{W_{I^*}}-\gamma)_+]=\beta\gamma$, giving
$\Gamma_{I^*}(t)=0$ by \eqref{eq:mean-es-gamma}.
For $t\ge d_3$, we have $Z_{W_{I^*}}=\lambda$ on $\{X>t\}$,
so $\E[(Z_{W_{I^*}}-\lambda)\1_{\{X>t\}}]=0$ and again
$\Gamma_{I^*}(t)=0$. Since $I^{*\prime}=1$ on $(d_1,d_2)$ and
$(d_3,\infty)$ and $I^{*\prime}=0$ elsewhere almost everywhere,
\Cref{thm:layer-rule} proves optimality.
\end{proof}
\begin{remark}
Setting $\beta=0$ in \eqref{eq:special-mean-cvar-premium} gives the
expected-value premium $\Pi(I)=(1+\eta)\E[I(X)]$. Its distortion
$h(p)=p$ is linear on $[0,1]$, and $\lambda=1+\eta$.
As $\beta\to\infty$, the premium converges to the ES premium
$(1+\eta)\mathrm{ES}_\alpha(I(X))$. Its distortion
$h(p)=\min\{p/(1-\alpha),1\}$ is linear on $[0,1-\alpha]$, with
$1/\lambda=(1-\alpha)/(1+\eta)\le1-\alpha$.
Thus both distortions satisfy \eqref{eq:concave-linear-tail} for
every $\eta\ge0$. In both cases, an optimal indemnity is given by
the formula in part~\textup{(i)} of \Cref{prop:special-mean-cvar}.
\end{remark}

\subsection{Power distortions}
\label{sec:power-premium}
Finally, we consider $h(p)=p^\alpha$, where $\alpha>0$. For $S(t)>0$, the
premium per unit of expected indemnity is
$C_h(t)=(1+\eta)S(t)^{\alpha-1}$. Thus $C_h$ decreases with the
loss level when $\alpha>1$, is constant when $\alpha=1$, and
increases with the loss level when $0<\alpha<1$.
For $\alpha>1$, substituting $C_h(t)=(1+\eta)S(t)^{\alpha-1}$
into \eqref{eq:convex-first-cross-v2} gives an optimal stop-loss
contract $I^*(x)=(x-d_\theta)_+$, where
\begin{equation}\label{eq:convex-power-deductible}
 d_\theta=\inf\Bigl\{d\ge0:
 \E\!\left[
 \bigl((1+\eta)S(d)^{\alpha-1}-\theta(d-X)_+\bigr)_+
 \right]\le1\Bigr\}.
\end{equation}
 For fixed $d$, the expectation in
\eqref{eq:convex-power-deductible} decreases as $\alpha$ increases.
At $\alpha=1$, the power distortion gives the expected-value
premium $\Pi(I)=(1+\eta)\E[I(X)]$, also obtained by taking
$\beta=0$ in the mean--ES premium. 

For $0<\alpha<1$, the ratio $h(p)/p=p^{\alpha-1}$ tends to
infinity as $p\downarrow0$. If $S(t)>0$ for every finite $t$,
\Cref{prop:steep-distortion} implies that the optimal retention
is unbounded and hence excludes a stop-loss contract with a
finite deductible. For strictly decreasing $S$, the optimal
indemnity is characterized by \Cref{thm:concave-indemnity-envelope}.
We next illustrate its shape in the exponential case, where the contract
can be written explicitly in terms of two thresholds.

\begin{example}\label{prop:special-power-exponential}
Suppose that $X$ has survival function $S(x)=e^{-x}$ for $x\ge0$
and that $h(p)=p^\alpha$ with $0<\alpha<1$.  Let
\begin{equation}\label{eq:special-power-upper}
 u_\theta=\frac{1}{1-\alpha}
 \left(\log\frac{\theta}{(1+\eta)(1-\alpha)}\right)_+,
\end{equation}
and define, for $0\le d\le u_\theta$,
\begin{equation}\label{eq:special-power-lower}
 F_\theta(d)
 =\E\!\left[
 \bigl((1+\eta)\alpha e^{(1-\alpha)d}
       -\theta(d-X)_+\bigr)_+
 \right]
 +(1+\eta)(1-\alpha)e^{-\alpha d}.
\end{equation}

\begin{enumerate}
\item[(i)] The contract $I^*(x)\equiv0$ is optimal if and only if $
 F_\theta(u_\theta)\ge1.$

\item[(ii)] If $F_\theta(u_\theta)<1$, let $d_\theta$ be the
unique solution of $F_\theta(d_\theta)=1$ in $[0,u_\theta)$.
An optimal indemnity is
\begin{equation}\label{eq:special-power-contract}
 I^*(x)=
 \begin{cases}
  0,
    & 0\le x\le d_\theta,\\[4pt]
  x-d_\theta-\dfrac{(1+\eta)\alpha}{\theta}
  \bigl(e^{(1-\alpha)x}-e^{(1-\alpha)d_\theta}\bigr),
    & d_\theta<x<u_\theta,\\[7pt]
  u_\theta-d_\theta-\dfrac{(1+\eta)\alpha}{\theta}
  \bigl(e^{(1-\alpha)u_\theta}-e^{(1-\alpha)d_\theta}\bigr),
    & x\ge u_\theta.
 \end{cases}
\end{equation}
\end{enumerate}
\end{example}
\begin{proof}
Suppose first that $\theta\le(1+\eta)(1-\alpha)$. Then
$u_\theta=0$ and $F_\theta(0)=1+\eta\ge1$. For $I\equiv0$,
we have $Z_{-X}=\theta(\kappa_{-X}+X)_+$. By the memoryless
property of $X$ and  $\E[Z_{-X}]=1$,
\[
 \E[Z_{-X}\mid X>t]
 =\theta\E[(\kappa_{-X}+t+X)_+]
 \le 1+\theta t
 \le(1+\eta)(1+(1-\alpha)t)
 \le(1+\eta)e^{(1-\alpha)t}=C_h(t).
\]
Hence $\Gamma_0(t)\le0$ for every $t$, and $I\equiv0$ is optimal
by \Cref{thm:layer-rule}.

Now suppose that $\theta>(1+\eta)(1-\alpha)$, so $u_\theta>0$.
Suppose an optimal indemnity  $I$ satisfies
$0<I'(t)<1$ almost everywhere on an interval. By \Cref{thm:layer-rule},
$\Gamma_I(t)=0$  on this interval. Since $X$ has density $e^{-x}$ on $[0,\infty)$, we have 
\[
 \int_t^\infty \theta(a_I+x-I(x))_+e^{-x}\dd x
 =(1+\eta)e^{-\alpha t}.
\]
Differentiating with respect to $t$ yields
$\theta(a_I+t-I(t))_+=g(t)$, where
$g(t)=(1+\eta)\alpha e^{(1-\alpha)t}$. Since $g(t)>0$, it follows
that $I'(t)=1-g'(t)/\theta$ on the interval.

Consider a candidate for which partial coverage ends at $u$ and
$I$ is constant thereafter. By continuity,
$\theta(a_I+u-I(u))=g(u)$. Thus, for $x\ge u$,
$\theta(a_I+x-I(x))_+=g(u)+\theta(x-u)$. At $t=u$, the preceding
integral equality becomes
\[
 (1+\eta)e^{-\alpha u}
 =\int_u^\infty\bigl(g(u)+\theta(x-u)\bigr)e^{-x}\dd x
 =e^{-u}\bigl(g(u)+\theta\bigr).
\]
Substituting $g(u)=(1+\eta)\alpha e^{(1-\alpha)u}$ gives
$(1+\eta)(1-\alpha)e^{(1-\alpha)u}=\theta$, so
$u=u_\theta$ as in \eqref{eq:special-power-upper}.

For $0\le d\le u_\theta$, consider the contract with $I(0)=0$ and
$I'(t)=(1-g'(t)/\theta)\1_{\{d<t<u_\theta\}}$ almost everywhere.
Since $0<g'(t)\le g'(u_\theta)=\alpha\theta<\theta$ on
$(d,u_\theta)$, the contract is admissible. Integrating $I'$ gives
\eqref{eq:special-power-contract} with lower endpoint $d$.
Taking $a=g(d)/\theta-d$ gives
\[
 \widehat Z_d:=\theta(a+R_I(X))_+
 =
 \begin{cases}
  (g(d)-\theta(d-X))_+, & X\le d,\\
  g(X), & d<X\le u_\theta,\\
  g(u_\theta)+\theta(X-u_\theta), & X>u_\theta.
 \end{cases}
\]
By \eqref{eq:mmv-density-no-background}, $\widehat Z_d=Z_{W_I}$
whenever $\E[\widehat Z_d]=1$.

We first compare $\E[\widehat Z_d\1_{\{X>t\}}]$ with
$(1+\eta)e^{-\alpha t}$. For $t\ge u_\theta$, the memoryless
property and $g(u_\theta)+\theta=\theta/(1-\alpha)$ give
\[
 \E[\widehat Z_d\mid X>t]
 =\frac{\theta}{1-\alpha}\bigl(1+(1-\alpha)(t-u_\theta)\bigr)
 \le\frac{\theta}{1-\alpha}e^{(1-\alpha)(t-u_\theta)}
 =(1+\eta)e^{(1-\alpha)t}.
\]
Equality holds at $t=u_\theta$. Since $\widehat Z_d=g(X)$ on
$\{d<X\le u_\theta\}$ and
$\int_t^\infty g(x)e^{-x}\dd x=(1+\eta)e^{-\alpha t}$, we obtain
\[
 \E[\widehat Z_d\1_{\{X>t\}}]=(1+\eta)e^{-\alpha t},
 \qquad d\le t\le u_\theta.
\]
For $0\le x<d$, the bound $g'<\theta$ on $[0,u_\theta]$ gives
$g(d)-g(x)\le\theta(d-x)$. Since $g(x)>0$, this implies
$(g(d)-\theta(d-x))_+\le g(x)$. Hence
$\E[\widehat Z_d\1_{\{X>t\}}]\le(1+\eta)e^{-\alpha t}$
also for $t<d$.

Using equality at $t=d$ and
$g(d)e^{-d}=(1+\eta)\alpha e^{-\alpha d}$, we obtain
\[
 \E[\widehat Z_d]
 =\int_0^d(g(d)-\theta(d-x))_+e^{-x}\dd x
   +(1+\eta)e^{-\alpha d}
 =F_\theta(d).
\]
The function $F_\theta$ is continuous and strictly decreasing on
$[0,u_\theta]$. Indeed, if $d_1<d_2$, then
$g(d_2)-\theta d_2<g(d_1)-\theta d_1$ because $g'<\theta$.
Consequently, $\widehat Z_{d_2}\le\widehat Z_{d_1}$ on
$\{X\le d_1\}$. On $\{d_1<X<d_2\}$, we have
$(g(d_2)-\theta(d_2-X))_+<g(X)$, while the two expressions agree
on $\{X>d_2\}$. Since $\Pp(d_1<X<d_2)>0$, it follows that
$F_\theta(d_2)<F_\theta(d_1)$.

{(i)}
At $d=u_\theta$, the contract is $I\equiv0$ and
$\widehat Z_{u_\theta}
=\theta(X-u_\theta+\alpha/(1-\alpha))_+$.
Since $c\mapsto\theta\E[(c+X)_+]$ is strictly increasing and
$\theta\E[(\kappa_{-X}+X)_+]=1$, the condition
$F_\theta(u_\theta)\ge1$ implies
$\kappa_{-X}\le-u_\theta+\alpha/(1-\alpha)$. Thus
$Z_{-X}\le\widehat Z_{u_\theta}$, and the inequalities above give
$\Gamma_0(t)\le0$ for every $t$. By \Cref{thm:layer-rule},
$I\equiv0$ is optimal.

Conversely, if $F_\theta(u_\theta)<1$, then
$\kappa_{-X}>-u_\theta+\alpha/(1-\alpha)$ and hence
$Z_{-X}>\widehat Z_{u_\theta}$ on $\{X>u_\theta\}$. Therefore,
\[
 \E[Z_{-X}\1_{\{X>u_\theta\}}]
 >\E[\widehat Z_{u_\theta}\1_{\{X>u_\theta\}}]
 =(1+\eta)e^{-\alpha u_\theta}.
\]
Thus $\Gamma_0(u_\theta)>0$. By continuity, $\Gamma_0$ is positive
on an interval, so $I\equiv0$ is not optimal by \Cref{thm:layer-rule}.

{(ii)}
If $F_\theta(u_\theta)<1$, then
$F_\theta(0)=1+\eta\ge1>F_\theta(u_\theta)$. Strict monotonicity
and continuity give a unique $d_\theta\in[0,u_\theta)$ satisfying
$F_\theta(d_\theta)=1$. For the contract $I^*$ in
\eqref{eq:special-power-contract}, we therefore have
$\widehat Z_{d_\theta}=Z_{W_{I^*}}$. On $(d_\theta,u_\theta)$,
we have $0<I^{*\prime}<1$ and $\Gamma_{I^*}=0$. Outside this
interval, $I^{*\prime}=0$ almost everywhere and $\Gamma_{I^*}\le0$.
Optimality follows from \Cref{thm:layer-rule}.
\end{proof}

\begin{remark}
For a given indemnity and loading, the premium under a convex power distortion is no greater than under a concave one.  For the exponential loss, the price per unit of expected indemnity
at loss level $t$ is $C_h(t)=(1+\eta)e^{(1-\alpha)t}$.
When $\alpha>1$, this price decreases with $t$, so coverage becomes
cheaper at higher loss levels. When $\alpha=1$, the price is constant.
In both cases, an optimal contract covers each additional unit of
loss above the deductible in full.
When $0<\alpha<1$, the price per unit of expected indemnity increases
without bound as $t\to\infty$. This helps explain why the optimal
contract limits coverage of large losses. 
\end{remark}

\section{Comparison with classical MV preferences}
\label{sec:mv-mmv-comparison}
In this section, we first compare optimal values and indemnities
under classical MV and MMV preferences. We then use an exponential
loss distribution to quantify the differences in coverage and
premiums under four pricing rules. 
\subsection{Optimal values and indemnities}
\label{sec:mv-mmv-theory}

The classical MV value of any contract $I\in\cI$ is
\[
 \cU_\theta(W_I)
 =-\Pi(I)-\E[R_I(X)]
  -\frac{\theta}{2}\Var(R_I(X)).
\]
Since $W_I-\E[W_I]=\E[R_I(X)]-R_I(X)$, substituting $W_I$ into
\eqref{eq:mv-square-identity} gives
\begin{equation}\label{eq:mv-weight-retention}
 \widetilde Z_{W_I}
 =1+\theta\bigl(R_I(X)-\E[R_I(X)]\bigr).
\end{equation}
By \eqref{eq:mmv-mv-gap}, the classical MV and MMV values of $I$
coincide if and only if $\widetilde Z_{W_I}\ge0$ almost surely.
By \eqref{eq:mv-weight-retention}, this is equivalent to
\begin{equation}\label{eq:mv-mmv-retention-condition}
 \E[R_I(X)]-R_I(X)\le\frac1\theta
 \qquad \Pp\text{-a.s.}
\end{equation}
In particular, if $\theta\E[X]\le1$, then $0\le R_I(X)\le X$
gives $\E[R_I(X)]-R_I(X)\le\E[X]\le1/\theta$ almost surely.
The two criteria then assign the same value to every admissible indemnity and yield the same set of optimal contracts.

\begin{proposition}\label{prop:mv-mmv-optimal-values}
Let $I^{\mathrm{MV}}$ be a classical MV-optimal indemnity. Then
\[
 \max_{I\in\cI}\cU_\theta(W_I)
 =\max_{I\in\cI}\cV_\theta(W_I)
\]
if and only if $I^{\mathrm{MV}}$ satisfies
\eqref{eq:mv-mmv-retention-condition}. Under this condition,
every classical MV-optimal indemnity is also MMV-optimal.
\end{proposition}
\begin{proof}
A classical MV optimizer exists by the compactness argument in
\Cref{lem:contract-compactness}, since the mean and variance are
continuous under $L^2$ convergence. Write $I=I^{\mathrm{MV}}$.
If the two optimal values are equal, then
\[
 \cU_\theta(W_I)\le\cV_\theta(W_I)
 \le\max_{J\in\cI}\cV_\theta(W_J)=\cU_\theta(W_I).
\]
Thus $I$ is MMV-optimal and satisfies
\eqref{eq:mv-mmv-retention-condition}.

Conversely, suppose that \eqref{eq:mv-mmv-retention-condition}
holds for $I$. Then $Z_{W_I}=\widetilde Z_{W_I}$ and
$\cV_\theta(W_I)=\cU_\theta(W_I)$. For any $J\in\cI$, the
indemnity $(1-\varepsilon)I+\varepsilon J$ is admissible for
$0\le\varepsilon\le1$. Since the premium is affine in the
contract, its terminal wealth is $W_I+\varepsilon(W_J-W_I)$.
Classical MV optimality gives
\[
 \left.\frac{\dd}{\dd\varepsilon}
 \cU_\theta\bigl(W_I+\varepsilon(W_J-W_I)\bigr)
 \right|_{\varepsilon=0+}
 =\E[\widetilde Z_{W_I}(W_J-W_I)]\le0.
\]
Applying \eqref{eq:supergradient} with
$Z_{W_I}=\widetilde Z_{W_I}$ yields
$\cV_\theta(W_J)\le\cV_\theta(W_I)$. Thus $I$ is also
MMV-optimal, and the two optimal values are equal.
\end{proof}

\begin{proposition}\label{prop:mv-mmv-indemnity-order}
Let $I^{\mathrm{MV}}$ be any optimal indemnity under classical MV
preferences. Under MMV preferences, an optimal indemnity
$I^{\mathrm{MMV}}$ can be chosen so that
\begin{equation}\label{eq:mv-mmv-indemnity-order}
 I^{\mathrm{MMV}}(x)\le I^{\mathrm{MV}}(x)
 \qquad\text{for every }x\ge0.
\end{equation}
\end{proposition}

\begin{proof}
Fix a classical MV-optimal indemnity $I^{\mathrm{MV}}$ and write
$R^{\mathrm{MV}}(x)=x-I^{\mathrm{MV}}(x)$. It suffices to find an
MMV-optimal retention that is at least $R^{\mathrm{MV}}(x)$ for
every $x\ge0$.

Recall that $\Phi(W_I,Z)=\E[ZW_I]+\frac{1}{2\theta}\E[(Z-1)^2]$.
Classical MV minimizes $\Phi(W_I,Z)$ over all $Z\in L^2$ with
$\E[Z]=1$, whereas MMV also requires $Z\ge0$. For a contract $I$
with retention $R$, we have $W_I=-R(X)-\Pi(I)$. Using $\E[Z]=1$
and adding $a(1-\E[Z])=0$ for any $a\in\mathbb R$, we obtain
\[
\begin{aligned}
 \Phi(W_I,Z)
 &=a-\Pi(I)-\frac{1}{2\theta}
   +\E\!\left[\frac{Z^2}{2\theta}-(a+R(X))Z\right]\\
 &=G(a,R)+\frac{1}{2\theta}
   \E\!\left[(Z-\theta(a+R(X)))^2\right],
\end{aligned}
\]
where $G(a,R)=a-\Pi(I)-\frac{\theta}{2}\E[(a+R(X))^2]
-\frac{1}{2\theta}$ and $I(x)=x-R(x)$. For classical MV, completing the square in $a$ gives
$$
G(a, R)=\mathcal{U}_\theta\left(W_I\right)-\frac{\theta}{2}\left(a+\mathbb{E}[R(X)]-\frac{1}{\theta}\right)^2.
$$
Thus $\mathcal{U}_\theta\left(W_I\right)=\max _{a \in \mathbb{R}} G(a, R)$, with the maximum attained at $a=1 / \theta-\mathbb{E}[R(X)]$. 
For MMV, the minimum of $(z-\theta(a+R(x)))^2$ over $z\ge0$
is $\theta^2(a+R(x))_-^2$, attained at $z=\theta(a+R(x))_+$,
where $y_-=\max\{-y,0\}$. By \eqref{eq:mmv-density-no-background},
taking $a=a_I$ gives $Z_{W_I}=\theta(a_I+R(X))_+$ with
$\E[Z_{W_I}]=1$. Thus the corresponding lower bound is attained,
and
\[
 \cV_\theta(W_I)
 =\max_{a\in\mathbb R}
 \left\{G(a,R)+\frac{\theta}{2}\E[(a+R(X))_-^2]\right\}.
\]

We now maximize over retentions for fixed $a$. Given $R\in\cI$,
set $\bar R(x)=\max\{R(x),x\wedge(-a)_+\}$. Both functions in
this maximum are increasing, $1$-Lipschitz, and zero at the
origin, so $\bar R\in\cI$. Since $\bar R\ge R$, its indemnity
$\bar I(x)=x-\bar R(x)$ satisfies $\Pi(\bar I)\le\Pi(I)$.
Wherever $\bar R(x)>R(x)$, we have
$a+R(x)<a+\bar R(x)\le0$. Thus the replacement decreases
$(a+R(x))^2$ at those points and leaves $(a+R(x))_+^2$
unchanged. It follows that, for each fixed $a$, replacing $R$ by $\bar R$
 increases both  objectives. We may therefore maximize
each objective over retentions satisfying
$R(x)\ge x\wedge(-a)_+$ for every $x\ge0$.

For such a retention, $R(x)=x$ when $x<(-a)_+$, and
$a+R(x)\ge0$ when $x\ge(-a)_+$. Hence
$(a+R(x))_-=(a+x)_-$ for every $x\ge0$.
In particular, the term $\frac{\theta}{2}\E[(a+R(X))_-^2]$
in the MMV objective equals $\frac{\theta}{2}\E[(a+X)_-^2]$
throughout this class of retentions.
Writing $F(a)=\max_{R\in\cI}G(a,R)$, the two objectives after
maximization over $R$ are therefore $F(a)$ for MV and
$F(a)+\frac{\theta}{2}\E[(a+X)_-^2]$ for MMV. The maximum
defining $F(a)$ is attained by the compactness and continuity
established in the proof of \Cref{lem:contract-compactness}.

Let $a_{\mathrm{MV}}=1/\theta-\E[R^{\mathrm{MV}}(X)]$.
Since $I^{\mathrm{MV}}$ is optimal,
$G(a_{\mathrm{MV}},R^{\mathrm{MV}})=F(a_{\mathrm{MV}})
=\max_a F(a)$. An MMV optimizer exists by
\Cref{lem:contract-compactness}, and its maximizing value of $a$
can be chosen to satisfy $a_{\mathrm{MMV}}\le a_{\mathrm{MV}}$.
Indeed, for $a>a_{\mathrm{MV}}$, both $F(a)\le F(a_{\mathrm{MV}})$
and $\E[(a+X)_-^2]\le\E[(a_{\mathrm{MV}}+X)_-^2]$. Thus, if
such an $a$ maximizes the MMV objective, $a_{\mathrm{MV}}$
also maximizes it.
Choose $R$ attaining $F(a_{\mathrm{MMV}})$ such that
$R(x)\ge x\wedge(-a_{\mathrm{MMV}})_+$ for every $x\ge0$.
We show that $R^{\mathrm{MV}}\vee R$ is also MMV-optimal.

Both $R^{\mathrm{MV}}\wedge R$ and $R^{\mathrm{MV}}\vee R$ are
admissible, with corresponding indemnities $I^{\mathrm{MV}}\vee I$
and $I^{\mathrm{MV}}\wedge I$, respectively. Since
$\max\{u,v\}+\min\{u,v\}=u+v$ pointwise, the layer representation
\eqref{eq:distortion-layer-representation} gives
\[
 \Pi(I^{\mathrm{MV}}\vee I)+\Pi(I^{\mathrm{MV}}\wedge I)
 =\Pi(I^{\mathrm{MV}})+\Pi(I).
\]
 The premium terms
therefore cancel when comparing the two pairs. Expanding the
quadratic terms in $G$ gives
\[
\begin{aligned}
 &G(a_{\mathrm{MMV}},R^{\mathrm{MV}}\vee R)
      -G(a_{\mathrm{MMV}},R)\\
 &\quad =
 G(a_{\mathrm{MV}},R^{\mathrm{MV}})
      -G(a_{\mathrm{MV}},R^{\mathrm{MV}}\wedge R)
 +\theta(a_{\mathrm{MV}}-a_{\mathrm{MMV}})
   \E[(R^{\mathrm{MV}}(X)-R(X))_+].
\end{aligned}
\]
Since $R^{\mathrm{MV}}$ maximizes $G(a_{\mathrm{MV}},\cdot)$,
the difference on the right is nonnegative. The last term is
also nonnegative because $a_{\mathrm{MV}}\ge a_{\mathrm{MMV}}$.
It follows that
$G(a_{\mathrm{MMV}},R^{\mathrm{MV}}\vee R)
\ge G(a_{\mathrm{MMV}},R)=F(a_{\mathrm{MMV}})$.
By definition of $F$, equality holds.

Finally, $(R^{\mathrm{MV}}\vee R)(x)\ge R(x)
\ge x\wedge(-a_{\mathrm{MMV}})_+$ for every $x\ge0$.
Thus, at $a_{\mathrm{MMV}}$, the additional MMV term for
$R^{\mathrm{MV}}\vee R$ equals
$\frac{\theta}{2}\E[(a_{\mathrm{MMV}}+X)_-^2]$, just as it does
for $R$. Hence $R^{\mathrm{MV}}\vee R$ attains the optimal MMV
value. Its indemnity is
\[
 I^{\mathrm{MMV}}(x)
 =x-(R^{\mathrm{MV}}\vee R)(x)
 =\min\{I^{\mathrm{MV}}(x),I(x)\}
 \le I^{\mathrm{MV}}(x),\qquad x\ge0.
 \qedhere
\]
\end{proof}
\begin{remark}
\citet{DuStrub2024} show that classical MV and MMV yield the same
optimal trading strategies when asset prices are continuous and
investors can hold their entire wealth in the risk-free asset.
In a jump-diffusion model, \citet{LiLiangPang2025} characterize
when this equivalence holds. In a one-period model with a single
risky asset, \citet[Proposition~4.1]{MaccheroniEtAl2009} show that
the optimal position in the risky asset is at least as large in
absolute value under MMV as under classical MV. An interesting finding in our insurance model is that the optimal
retentions can be compared at every loss level. For any distortion
premium considered here, \Cref{prop:mv-mmv-indemnity-order} shows
that, given any MV-optimal contract, the policyholder can choose an
MMV-optimal contract that retains at least as much of every loss.
In the convex power example in Figure~\ref{fig:mv-mmv-four}, the
MMV deductible is strictly higher, so the MMV contract pays less
for every loss above the MV deductible.
\end{remark}

Finally, we compare the optimal deductibles in two cases where both
classical MV and MMV admit a stop-loss solution.
\begin{proposition}\label{prop:mv-mmv-deductibles}
\begin{enumerate}
\item[(i)] Suppose that $C_h$ is decreasing. Under
classical MV, an optimal indemnity is
$I_{d_{\mathrm{MV}}}(x)=(x-d_{\mathrm{MV}})_+$, where
\begin{equation}\label{eq:mv-deductible}
 d_{\mathrm{MV}}
 =\inf\bigl\{t\ge0:
 C_h(t)-\theta\E[(t-X)_+]\le1\bigr\}.
\end{equation}
The MMV-optimal deductible $d_{\mathrm{MMV}}$ in
\eqref{eq:convex-first-cross-v2} satisfies
$d_{\mathrm{MV}}\le d_{\mathrm{MMV}}$.

\item[(ii)] Suppose that $h$ is concave,
$\lambda=(1+\eta)h'(0+)<\infty$, and
\eqref{eq:concave-linear-tail} holds. Let $d_0\ge0$ satisfy
$1+\theta\E[(d_0-X)_+]=\lambda$. Under MMV, an optimal deductible
$d_{\mathrm{MMV}}\ge d_0$ can be chosen to satisfy
\[
 \E[(\lambda-\theta(d_{\mathrm{MMV}}-X)_+)_+]=1.
\]
Under classical MV, $I_{d_0}$ is optimal if and only if
\begin{equation}\label{eq:mv-concave-stop-loss-test}
 \E\!\left[
   \bigl(\lambda-\theta(d_0-X)_+\bigr)\1_{\{X>t\}}
 \right]\le(1+\eta)h(S(t))
 \qquad\text{for a.e. }t\in[0,d_0).
\end{equation}
\end{enumerate}
\end{proposition}
\begin{proof}
For any $I,J\in\cI$, the layer representation
\eqref{eq:distortion-layer-representation} implies that the premium
is affine in the indemnity. Thus the terminal wealth under
$(1-\varepsilon)I+\varepsilon J$ is
$W_I+\varepsilon(W_J-W_I)$ for $0\le\varepsilon\le1$.
Using $\widetilde Z_{W_I}=1-\theta(W_I-\E[W_I])$, we obtain
\[
\begin{aligned}
 \left.\frac{\dd}{\dd\varepsilon}
 \cU_\theta\bigl(W_I+\varepsilon(W_J-W_I)\bigr)
 \right|_{\varepsilon=0+}
 &=\E[\widetilde Z_{W_I}(W_J-W_I)]\\
 &=\int_0^\infty (J'(t)-I'(t))
 \bigl(\E[\widetilde Z_{W_I}\1_{\{X>t\}}]
       -(1+\eta)h(S(t))\bigr)\dd t.
\end{aligned}
\]
By concavity, $I$ is MV-optimal if and only if this derivative
is nonpositive for every $J\in\cI$. For $I_d(x)=(x-d)_+$, we
have $I_d'(t)=\1_{\{t>d\}}$ almost everywhere. Since $J'$ can
be any measurable function with values in $[0,1]$, $I_d$ is
MV-optimal if and only if
\[
\begin{aligned}
 \E[\widetilde Z_{W_{I_d}}\1_{\{X>t\}}]
 &\le (1+\eta)h(S(t)) &&\text{for a.e. }t\in[0,d),\\
 \E[\widetilde Z_{W_{I_d}}\1_{\{X>t\}}]
 &\ge (1+\eta)h(S(t)) &&\text{for a.e. }t>d.
\end{aligned}
\]
Under $I_d$, the retained loss is $X\wedge d=d-(d-X)_+$.
Hence \eqref{eq:mv-weight-retention} gives
\[
 \widetilde Z_{W_{I_d}}
 =1+\theta\E[(d-X)_+]-\theta(d-X)_+.
\]

{(i)}
Let $d=d_{\mathrm{MV}}$ be given by \eqref{eq:mv-deductible}.
We use the convention $C_h(s)=0$ when $S(s)=0$. Since $C_h$
is decreasing and $s\mapsto1+\theta\E[(s-X)_+]$ increases
continuously to infinity, $d$ is finite. By the definition of $d$,
\[
 C_h(s)>1+\theta\E[(s-X)_+] \quad (s<d),\qquad
 C_h(s)\le1+\theta\E[(s-X)_+] \quad (s>d).
\]
For $t<d$, we have $C_h(t)\ge C_h(s)$ whenever $t<s<d$.
Letting $s\uparrow d$ in the first inequality gives
$C_h(t)\ge1+\theta\E[(d-X)_+]$. Similarly, for $t>d$, we have
$C_h(t)\le C_h(s)$ whenever $d<s<t$. Letting $s\downarrow d$
in the second inequality gives $C_h(t)\le1+\theta\E[(d-X)_+]$.

To verify optimality, consider $t$ with $S(t)>0$. Recall that
$\widetilde Z_{W_{I_d}}=1+\theta\E[(d-X)_+]-\theta(d-X)_+$.
For $t<d$, this gives
\[
 \E[\widetilde Z_{W_{I_d}}\mid X>t]
 \le 1+\theta\E[(d-X)_+]\le C_h(t).
\]
For $t>d$, we have $(d-X)_+=0$ on $\{X>t\}$, so
\[
 \E[\widetilde Z_{W_{I_d}}\mid X>t]
 =1+\theta\E[(d-X)_+]\ge C_h(t).
\]
These are precisely the MV optimality conditions on $\{S>0\}$.
When $S(t)=0$, both $\E[\widetilde Z_{W_{I_d}}\1_{\{X>t\}}]$
and $h(S(t))$ are zero. Thus $I_d$ is MV-optimal.

Finally, for every $t\ge0$,
\[
 C_h(t)-\theta\E[(t-X)_+]
 \le \E[(C_h(t)-\theta(t-X)_+)_+].
\]
Hence every $t$ satisfying the MMV inequality in
\eqref{eq:convex-first-cross-v2} also satisfies the MV inequality
in \eqref{eq:mv-deductible}. Taking infima gives
$d_{\mathrm{MV}}\le d_{\mathrm{MMV}}$.

{(ii)}
Since $\lambda\ge1$ and $d\mapsto1+\theta\E[(d-X)_+]$ increases
continuously from one to infinity, there is a finite $d_0$ such
that $1+\theta\E[(d_0-X)_+]=\lambda$. Thus
$\E[\lambda-\theta(d_0-X)_+]=1$, and
\[
 \E[(\lambda-\theta(d_0-X)_+)_+]
 =1+\E[(\theta(d_0-X)_+-\lambda)_+]\ge1.
\]
By dominated convergence,
$d\mapsto\E[(\lambda-\theta(d-X)_+)_+]$ is continuous and
decreases to zero. Hence the equation
$\E[(\lambda-\theta(d-X)_+)_+]=1$ has a solution
$d_{\mathrm{MMV}}\ge d_0$. By \Cref{prop:concave-no-background},
$I_{d_{\mathrm{MMV}}}$ is MMV-optimal. If
$\Pp(\theta(d_0-X)_+>\lambda)>0$, the expectation at $d_0$
strictly exceeds one, so every solution exceeds $d_0$. Otherwise,
$d_0$ itself solves the MMV equation.

It remains to check when $I_{d_0}$ is MV-optimal. At $d=d_0$,
the formula for $\widetilde Z_{W_{I_d}}$ reduces to
$\widetilde Z_{W_{I_{d_0}}}=\lambda-\theta(d_0-X)_+$.
For $t>d_0$, this equals $\lambda$ on $\{X>t\}$. Since concavity
of $h$ and $h(0)=0$ give $h(p)\le h'(0+)p$, we obtain
\[
 \E[\widetilde Z_{W_{I_{d_0}}}\1_{\{X>t\}}]
 =\lambda S(t)\ge(1+\eta)h(S(t)).
\]
The MV optimality condition therefore holds above $d_0$. Below
$d_0$, it is exactly \eqref{eq:mv-concave-stop-loss-test}.
This proves the equivalence.
\end{proof}

\subsection{Numerical illustration under four pricing rules}
\label{sec:mv-mmv-numerical}

In this subsection, we compare optimal indemnities, premiums, and
objective values under classical MV and MMV preferences for the
four pricing rules considered above.

Let $X$ have an exponential distribution with mean one, so that
$S(x)=e^{-x}$ for $x\ge0$. We set $B=0$ and take initial wealth
to be zero. Since $0\le R_I(X)\le X$, every admissible contract
satisfies $\E[R_I(X)]-R_I(X)\le\E[X]=1$ almost surely.
Thus, for $0<\theta\le1$, \eqref{eq:mv-mmv-retention-condition}
implies that MV and MMV assign the same value to every admissible
contract. We therefore use $\theta=6$ for the baseline comparison
and set $\eta=0.5$ for all four pricing rules. For mean--VaR and
mean--ES pricing, we take $\alpha=0.90$ and $\beta=0.5$, giving
a weight of $2/3$ to the expected indemnity and $1/3$ to its VaR
or ES before loading. The two power distortions are $h(p)=p^{1/2}$
and $h(p)=p^{5/4}$. With these parameters, the premium for full
coverage exceeds $\E[X]=1$ under all four pricing rules. In
particular, for the convex power distortion $h(p)=p^{5/4}$, the
loaded premium is $(1+\eta)\rho_h(X)
=1.5\int_0^\infty e^{-5t/4}\dd t=1.2$.

\begin{figure}[!htbp]
 \centering
 \includegraphics[width=0.86\linewidth]{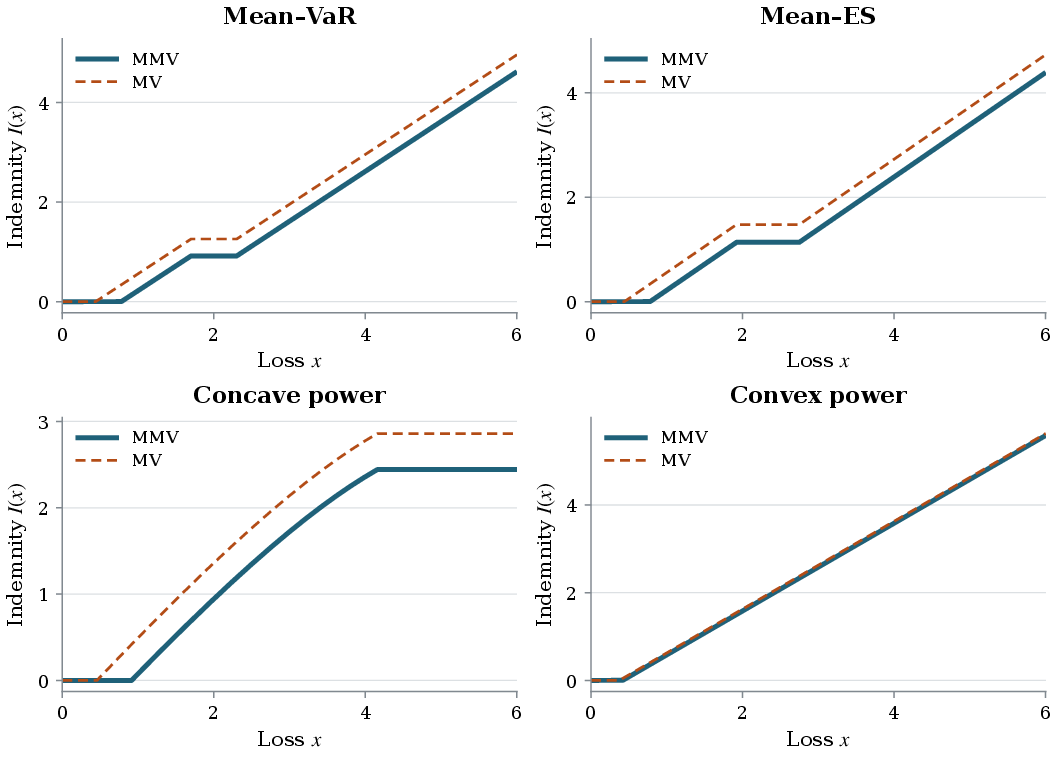}
 \caption{Optimal indemnities for an exponential loss with mean one
 at $\theta=6$ and $\eta=0.5$. Dashed curves show the classical MV
 contracts and solid curves show the MMV contracts.}
 \label{fig:mv-mmv-four}
\end{figure}

Figure~\ref{fig:mv-mmv-four} shows that
$I^{\mathrm{MMV}}(x)\le I^{\mathrm{MV}}(x)$ at every loss level
under all four pricing rules, consistent with
\Cref{prop:mv-mmv-indemnity-order}. Under mean--VaR and mean--ES
pricing, the MMV-optimal contract covers two layers, one on a
bounded interval and the other in the upper tail, as in
\Cref{prop:special-mean-var,prop:special-mean-cvar}. The MV-optimal
contracts have the same form in this example. Under the concave
power distortion, both contracts provide partial coverage on a
bounded interval and pay a constant indemnity above it. For MMV,
this is the form given in \Cref{prop:special-power-exponential}.
Under the convex power distortion, both contracts are stop-loss
contracts, as in part~\textup{(i)} of
\Cref{prop:mv-mmv-deductibles}. Although the two curves nearly
overlap at the scale shown, the MMV deductible is higher. The MMV
indemnity is therefore strictly smaller for every loss above the
MV deductible. Table~\ref{tab:mv-mmv-exp} reports the optimal values and the
corresponding premiums. Under each pricing rule, the MMV-optimal
contract costs less than the MV-optimal contract, and the optimal
MMV value exceeds the optimal MV value.

\begin{table}[!htbp]
 \centering
 \caption{Optimal values and corresponding premiums under classical
 MV and MMV preferences at $\theta=6$ and $\eta=0.5$.}
 \label{tab:mv-mmv-exp}
 \begin{tabular}{lrrrr}
 \toprule
 & \multicolumn{2}{c}{Classical MV} & \multicolumn{2}{c}{MMV} \\
 \cmidrule(lr){2-3}\cmidrule(lr){4-5}
 Pricing rule & Value & Premium & Value & Premium \\
 \midrule
 Mean--VaR               & $-1.8411$ & $1.1912$ & $-1.7900$ & $0.8356$ \\
 Mean--ES                & $-2.3139$ & $1.6206$ & $-2.2628$ & $1.2650$ \\
 Concave power $p^{1/2}$ & $-2.4839$ & $1.6661$ & $-2.4100$ & $1.2205$ \\
 Convex power $p^{5/4}$  & $-1.1001$ & $0.7543$ & $-1.0959$ & $0.7133$ \\
 \bottomrule
 \end{tabular}
\end{table}

\begin{figure}[!htbp]
 \centering
 \includegraphics[width=\linewidth]{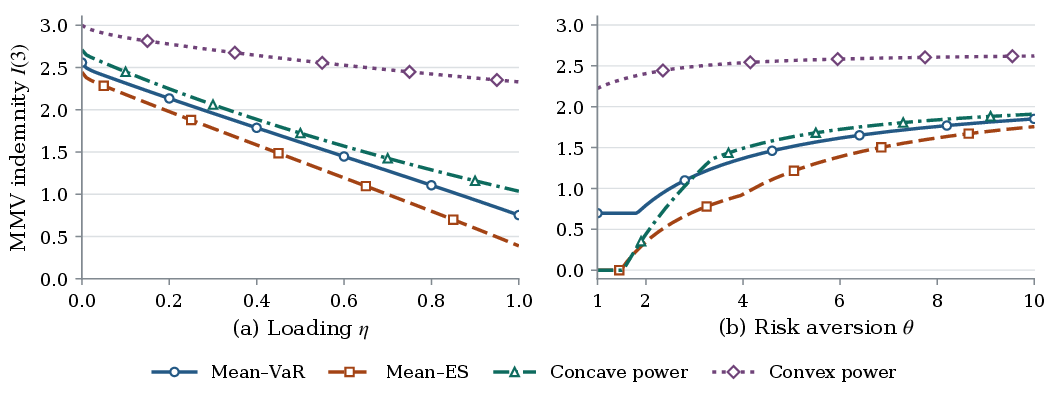}
 \caption{Optimal MMV indemnity at $x=3$. The left panel varies
 the loading $\eta$ at $\theta=6$. The right panel varies risk
 aversion $\theta$ at $\eta=0.5$.}
 \label{fig:mv-mmv-sensitivity}
\end{figure}

Figure~\ref{fig:mv-mmv-sensitivity} shows how the optimal MMV
indemnity at $x=3$ varies with the loading $\eta$ and risk aversion
$\theta$. Over the ranges shown, the indemnity decreases with
$\eta$ and increases with $\theta$ under all four pricing rules. As under
classical MV preferences, a higher loading makes insurance more
expensive, while greater risk aversion makes coverage more valuable
to the policyholder. Convex power pricing gives the largest
indemnity in both panels, consistent with its offering the lowest
premium for a given contract among the four rules considered here.
Mean--ES generally gives a smaller indemnity than mean--VaR,
consistent with the higher cost of coverage when ES replaces VaR
in the premium.

\section{Optimal contract structure with background risk}
\label{sec:background}

Having studied the case $B=0$, we now return to the model in
\eqref{eq:base-wealth} and examine how the nonnegative background
loss $B$ affects the choice of indemnity.
We first show how to recover an optimal indemnity from the solution
of the dual problem for any joint distribution of $(X,B)$. After
illustrating the result with an example, we give an iteration for
approximating both the MMV density and the optimal indemnity.


For a contract $I$, terminal wealth is
$W_I=-B-R_I(X)-\Pi(I)$. By \eqref{eq:shadow-density-general},
\begin{equation}\label{eq:bg-density}
 Z_{W_I}=\theta(a_I+B+R_I(X))_+,
 \qquad \theta\E[(a_I+B+R_I(X))_+]=1,
\end{equation}
where $a_I=\kappa_{W_I}+\Pi(I)$. Applying the argument in the proof
of \Cref{prop:mv-mmv-indemnity-order} to the total retained loss
$B+R_I(X)$ gives
\begin{equation}\label{eq:bg-scalar-value}
 \cV_\theta(W_I)
 =-\Pi(I)-\frac{1}{2\theta}
 +\max_{a\in\R}\left\{
   a-\frac{\theta}{2}\E[(a+B+R_I(X))_+^2]
 \right\}.
\end{equation}

Fix the marginal distributions of $X$ and $B$. For any given $I$,
the premium depends only on the distribution of $X$. Since $R_I$
is increasing, an increase in the joint tail probabilities
$\Pp(X>x,B>b)$ for all $x,b$ makes the total retained loss
$B+R_I(X)$ larger in convex order
\citep[Theorems~1 and~2]{DhaeneGoovaerts1996}. Hence
$\E[(a+B+R_I(X))_+^2]$ increases for every $a$, and
\eqref{eq:bg-scalar-value} shows that the MMV value of $I$ can
only decrease. Taking the supremum over $I\in\cI$ preserves this
ordering. In particular, the optimal value is smallest under
comonotonicity and largest under countermonotonicity, since these
two couplings respectively maximize and minimize the joint tail
probabilities \citep[Theorem~3]{DhaeneGoovaerts1996}.

\begin{remark}
\citet{ChiTan2021} characterize optimal insurance under classical
MV preferences. With fixed marginals, the effect of dependence
enters their criterion through $\E[B\mid X]$. Under MMV preferences,
\eqref{eq:bg-density} gives
$\E[Z_{W_I}\mid X]=\theta\E[(a_I+B+R_I(X))_+\mid X]$,
which generally depends on more than the conditional mean of $B$.
\end{remark}

We now characterize an optimal indemnity for an arbitrary joint
distribution of $(X,B)$.

\begin{theorem}\label{thm:bg-indemnity-recovery}
Let $Z^*$ be the unique
minimizer of the dual problem in \eqref{eq:dual-general} and set
$d_\eta=\inf\{t\ge0:(1+\eta)h(S(t))\le1\}$. Then every optimal
indemnity is zero on $[0,d_\eta]$.

Define
\begin{equation}\label{eq:bg-recovery-envelope}
 g(x)=\esssup\left(B+(X\wedge x)-\frac{Z^*}{\theta}\right),
 \qquad x\ge0.
\end{equation}
The function $g$ is finite, increasing, and $1$-Lipschitz, and an
optimal indemnity is given by
\begin{equation}\label{eq:bg-recovered-contract}
 I^*(x)=\bigl(g(x)-g(d_\eta)\bigr)_+,\qquad x\ge0.
\end{equation}
\end{theorem}

\begin{proof}
Let $J$ be any optimal indemnity. By \Cref{thm:strong-duality},
$Z_{W_J}=Z^*$. Since $t\mapsto (1+\eta)h(S(t))$ is decreasing and
integrable, $d_\eta$ is finite. We have $(1+\eta)h(S(t))\le1$ for
$t>d_\eta$. For $t<d_\eta$, we have $(1+\eta)h(S(t))>1$, while
$\E[Z^*\1_{\{X>t\}}]\le\E[Z^*]=1$. Hence
\Cref{thm:layer-rule} gives $J'=0$ almost everywhere on
$(0,d_\eta)$. Since $J$ is absolutely continuous and $J(0)=0$,
it follows that $J(x)=0$ for every $x\in[0,d_\eta]$.

By \eqref{eq:bg-density}, $Z^*=\theta(a_J+B+X-J(X))_+$, so
\[
 B+X-Z^*/\theta\le J(X)-a_J,
 \qquad\text{with equality on }\{Z^*>0\}.
\]
Since $J$ is increasing and $1$-Lipschitz,
$J(X)-(X-x)_+\le J(x)$ for every $x\ge0$. Subtracting $(X-x)_+$
from both sides of the displayed inequality and taking the
essential supremum therefore gives $g(x)\le J(x)-a_J$.
Thus $g(x)$ is finite. Moreover, for $0\le x\le y$, the bound
$0\le(X\wedge y)-(X\wedge x)\le y-x$ gives
$0\le g(y)-g(x)\le y-x$.

We next evaluate these bounds at $x=X$. By the definition of $g$,
the inequality $B+(X\wedge r)-Z^*/\theta\le g(r)$ holds with
probability one simultaneously for all nonnegative rational $r$.
On this event, letting $r$ tend to the realized value of $X$
and using continuity of $g$ yields
\[
 B+X-Z^*/\theta\le g(X)\le J(X)-a_J.
\]
On $\{Z^*>0\}$, the two bounds are equal, so
$g(X)=B+X-Z^*/\theta=J(X)-a_J$. We also have
$g(d_\eta)\le J(d_\eta)-a_J=-a_J$.

Since $g$ is increasing and $1$-Lipschitz, the indemnity $I^*$
in \eqref{eq:bg-recovered-contract} belongs to $\cI$ and is zero
on $[0,d_\eta]$. Observe that
$I^*(X)+g(d_\eta)=\max\{g(X),g(d_\eta)\}$. On $\{Z^*>0\}$,
we have $g(X)=J(X)-a_J\ge-a_J\ge g(d_\eta)$, and hence
$I^*(X)+g(d_\eta)=B+X-Z^*/\theta$. On $\{Z^*=0\}$, we have
$I^*(X)+g(d_\eta)\ge g(X)\ge B+X$. Together these give
\[
 \theta\bigl(B+X-I^*(X)-g(d_\eta)\bigr)_+=Z^*.
\]
Since $\E[Z^*]=1$, the choice $a_{I^*}=-g(d_\eta)$ satisfies
the normalization in \eqref{eq:bg-density}. Thus
$Z_{W_{I^*}}=Z^*$.

It remains to compare $I^*$ with $J$. Set
$\delta=-a_J-g(d_\eta)\ge0$. On $\{Z^*>0\}$, we have
$I^*(X)=J(X)+\delta$, so
$\E[Z^*(I^*(X)-J(X))]=\delta$. For every $x>d_\eta$,
the bound $g(x)\le J(x)-a_J$ gives
$I^*(x)=g(x)-g(d_\eta)\le J(x)+\delta$. Since
$I^*(d_\eta)=0$ and $I^*$ is $1$-Lipschitz, we also have
$I^*(x)\le(x-d_\eta)_+$. Thus
\[
 I^*(x)\le J(x)+L_\delta(x),\qquad
 L_\delta(x)=\min\{(x-d_\eta)_+,\delta\},\qquad x\ge0.
\]
The contracts $I^*/2$ and $(J+L_\delta)/2$ both belong to $\cI$.
By monotonicity and affinity of $\Pi$ on $\cI$,
$\Pi(I^*)/2\le(\Pi(J)+\Pi(L_\delta))/2$. Hence
\[
 \Pi(I^*)-\Pi(J)\le\Pi(L_\delta)
 =(1+\eta)\int_{d_\eta}^{d_\eta+\delta}h(S(t))\dd t\le\delta.
\]
Evaluating both contracts at $Z^*$ now gives
\[
 \cV_\theta(W_{I^*})-\cV_\theta(W_J)
 =\delta-\Pi(I^*)+\Pi(J)\ge0.
\]
Since $J$ is optimal, so is $I^*$.
\end{proof}

Under expected-value pricing, $h(p)=p$ and
$d_\eta=\inf\{t\ge0:S(t)\le 1/(1+\eta)\}$. The next example shows
how a change in the background loss can alter the optimal indemnity
even when the optimal dual density remains the same.

\begin{figure}[!htbp]
 \centering
 \includegraphics[width=\linewidth]{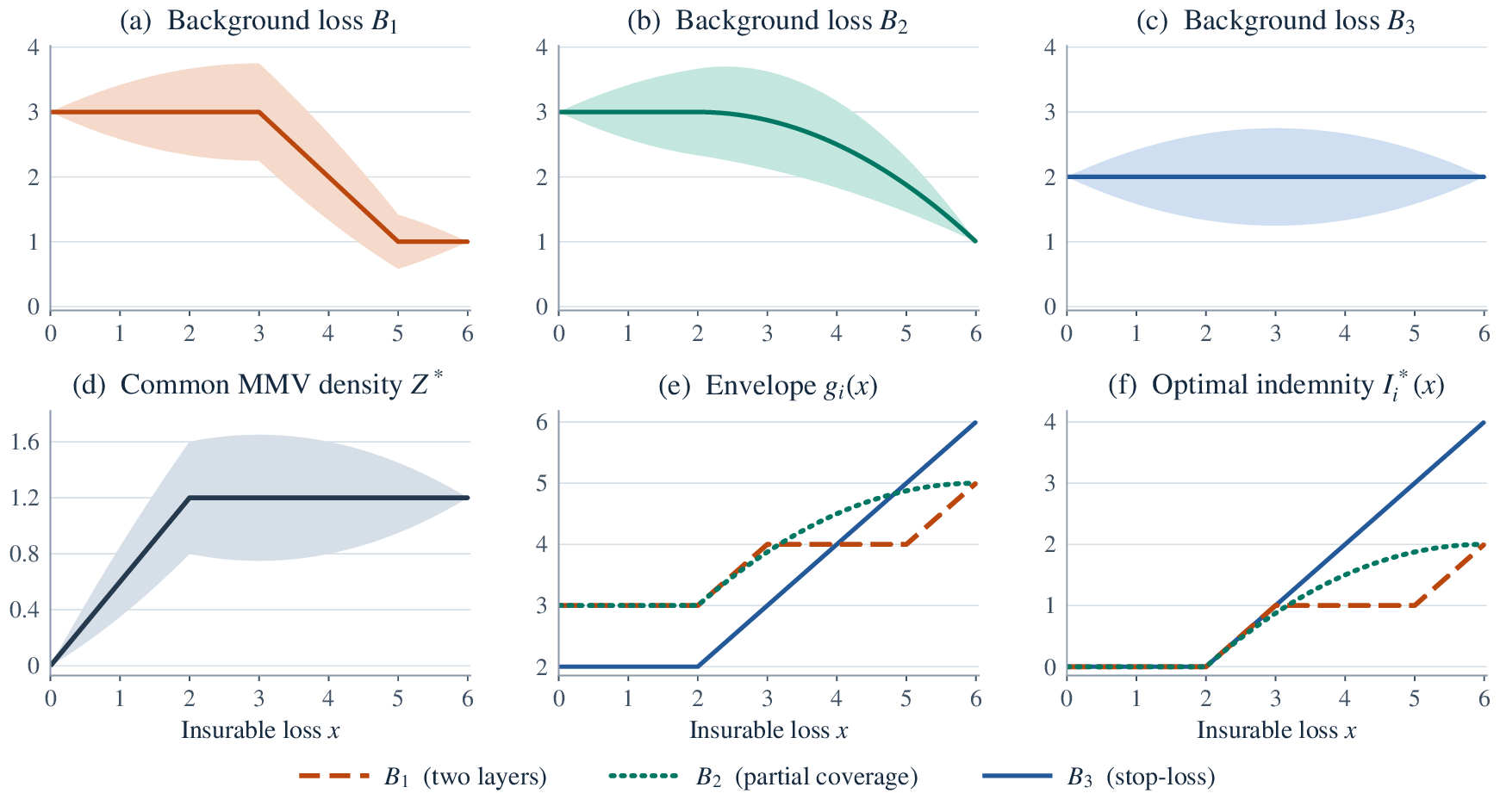}
 \caption{Optimal insurance under three background loss models.
 In panels~(a)--(d), solid lines and shading show the conditional
 means and ranges of $B_1$, $B_2$, $B_3$, and $Z^*$ given $X=x$.
 Panels~(e) and~(f) show $g_i$ and $I_i^*$, respectively.}
 \label{fig:bg-recovery}
\end{figure}

\begin{example}\label{ex:bg-recovery}
Let $X$ and $U$ be independent and uniformly distributed on $[0,6]$
and $[-1,1]$, respectively. Set $\eta=0.2$ and $\theta=0.6$, so
$d_\eta=1$. Consider three background losses
$B_i=b_i(X)+\sigma(X)U$, where $\sigma(x)=x(6-x)/12$ and
\[
 b_1(x)=1+\min\{2,(5-x)_+\},\qquad
 b_2(x)=3-\tfrac18(x-2)_+^2,\qquad b_3(x)=2.
\]
Panels~(a)--(c) of
Figure~\ref{fig:bg-recovery} illustrate their conditional
distributions given $X=x$. The solid lines represent the
conditional means $b_i(x)$, and the shaded regions represent
the intervals $[b_i(x)-\sigma(x),b_i(x)+\sigma(x)]$ over which
the conditional distributions are uniform. 

We first consider $B_3$ under classical MV preferences.
Since $\E[B_3\mid X]=2$, we have
$\operatorname{Cov}(B_3,R_I(X))=0$ for every $I\in\cI$.
Thus $B_3$ does not affect the choice of insurance under
classical MV preferences. By part~\textup{(i)} of
\Cref{prop:mv-mmv-deductibles} with $h(p)=p$, the optimal
deductible satisfies $\theta\E[(d-X)_+]=\eta$.
Since $\E[(d-X)_+]=d^2/12$ for $0\le d\le6$, we obtain $d=2$.
For $J(x)=(x-2)_+$, using $\E[X\wedge2]=5/3$, we obtain
\[
\begin{aligned}
 \widetilde Z_{W_J}
 &=1+\theta\bigl(B_3+X\wedge2-\E[B_3+X\wedge2]\bigr)=0.6\bigl(X\wedge2+\sigma(X)U\bigr).
\end{aligned}
\]
Since $\sigma(X)\le X\wedge2$, we have
$\widetilde Z_{W_J}\ge0$ and hence
$Z_{W_J}=\widetilde Z_{W_J}$.

Write $Z=Z_{W_J}$. Since $\E[Z\mid X]=0.6(X\wedge2)$,
we have
\[
\begin{aligned}
 \E[(Z-1-\eta)\1_{\{X>t\}}]
 &=\E[(0.6(X\wedge2)-1.2)\1_{\{X>t\}}]\\
 &=-0.6\E[(2-X)_+\1_{\{X>t\}}]
 =-\frac{(2-t)_+^2}{20}.
\end{aligned}
\]
Hence, by \Cref{thm:layer-rule}, any admissible indemnity
that is zero on $[0,2]$ and has MMV density $Z$ is optimal.
In particular, $J$ is MMV-optimal under $B_3$.
We now examine whether such indemnities can also be constructed
under $B_1$ and $B_2$.

Since $B_i-Z/\theta=b_i(X)-X\wedge2$, substituting $Z$ into
\eqref{eq:bg-recovery-envelope} gives, for $0\le x\le6$,
\[
\begin{aligned}
 g_i(x)
 &=\esssup\bigl(b_i(X)+(X\wedge x)-(X\wedge2)\bigr)\\
 &=\max_{0\le y\le6}
   \bigl\{b_i(y)+(y-2)_+-(y-x)_+\bigr\}\\
 &=b_i(x)+(x-2)_+.
\end{aligned}
\]
The second equality follows from the continuity of $b_i$ and
the full support of $X$ on $[0,6]$. The maximum is attained
at $y=x$ because $y\mapsto b_i(y)+(y-2)_+$ is increasing
and $1$-Lipschitz. Since $g_i(d_\eta)=b_i(0)$,
\eqref{eq:bg-recovered-contract} gives the candidate indemnities
$I_i^*(x)=b_i(x)-b_i(0)+(x-2)_+$, or equivalently,
\[
 \begin{aligned}
 I_1^*(x)&=(x-2)_+-(x-3)_++(x-5)_+,\\
 I_2^*(x)&=(x-2)_+-\tfrac18(x-2)_+^2,\\
 I_3^*(x)&=(x-2)_+,
 \end{aligned}
 \qquad 0\le x\le6.
\]

Each of these indemnities is admissible and zero on $[0,2]$.
Moreover,
\[
 B_i+X-I_i^*(X)
 =b_i(0)+X\wedge2+\sigma(X)U
 =b_i(0)+Z/\theta.
\]
Since $Z\ge0$ and $\E[Z]=1$, \eqref{eq:bg-density} gives
$a_{I_i^*}=-b_i(0)$ and $Z_{W_{I_i^*}}=Z$.
Thus all three indemnities are optimal, and
\Cref{thm:strong-duality} gives $Z^*=Z$ in all three models.

Panels~(d)--(f) of Figure~\ref{fig:bg-recovery} show the common
optimal dual density $Z^*$, the corresponding functions $g_i$,
and the optimal indemnities $I_i^*$, respectively.
Although the three models share the same $Z^*$, their optimal
contracts differ considerably. Under $B_1$, the optimal contract
covers two separate layers, with the indemnity remaining constant
on $[3,5]$. Under $B_2$, the contract provides partial coverage,
with $(I_2^*)'(x)=(6-x)/4$ for $2<x<6$. Under $B_3$, the optimal
contract is a stop-loss contract with deductible $2$.
\end{example}

In \Cref{ex:bg-recovery}, we obtained $Z^*$ explicitly. For a
general joint distribution of $(X,B)$, the dual problem in
\eqref{eq:dual-general} may be difficult to solve in closed form.
We therefore approximate $Z^*$ iteratively and use the resulting
densities to recover the indemnity in \eqref{eq:bg-recovered-contract}.

Let $D_{\eta,h}$ denote the dual objective in
\eqref{eq:dual-general}. For any $J\in\cI$, evaluating this objective
at $Z_{W_J}$ gives a computable upper bound on the optimality gap.
Indeed, by \eqref{eq:distortion-layer-representation} and
\eqref{eq:GammaI},
\begin{equation}\label{eq:bg-duality-gap}
\begin{aligned}
 0\le v_{\eta,h}-\cV_\theta(W_J)
 &\le D_{\eta,h}(Z_{W_J})-\Phi(W_J,Z_{W_J})\\
 &=\int_0^\infty\bigl((\Gamma_J(t))_+-J'(t)\Gamma_J(t)\bigr)\dd t
 =:\mathcal G(J).
\end{aligned}
\end{equation}
To attain the maximum of $\Phi(W_I,Z_{W_J})$ over $I\in\cI$,
we can choose $I'(t)=\1_{\{\Gamma_J(t)>0\}}$. This leads to
the following Frank--Wolfe iteration \citep{Jaggi2013}.

Start with $J_0=0$. Given $J_n$, let
$Z_n=\theta(a_n+B+X-J_n(X))_+$, where $\E[Z_n]=1$ determines $a_n$.
For $n\ge0$, set $s_n=2/(n+2)$ and define
\begin{equation}\label{eq:bg-density-iteration}
 T_n(x)=\int_0^x
 \1_{\{\Gamma_{J_n}(t)>0\}}\dd t,
 \qquad J_{n+1}=(1-s_n)J_n+s_nT_n.
\end{equation}

The iteration gives $L^2$ convergence of $Z_n$ to
$Z^*$, as shown below. Since the essential supremum in
\eqref{eq:bg-recovery-envelope} need not be continuous under $L^2$
convergence, we approximate $g$ as follows. Set
$\varepsilon_n=2\|X\|_2/\sqrt{n+2}$ and, for $n\ge1$, define
\begin{equation}\label{eq:bg-indemnity-iteration}
 \begin{aligned}
 g_n(x)&=\inf\left\{y\in\R:
 \E[(B+(X\wedge x)-Z_n/\theta-y)_+]\le\varepsilon_n\right\},\\
 I_n(x)&=\bigl(g_n(x)-g_n(d_\eta)\bigr)_+.
 \end{aligned}
\end{equation}
For a finitely supported joint distribution, one may instead use
$g_n(x)=\esssup(B+(X\wedge x)-Z_n/\theta)$.

\begin{proposition}\label{prop:bg-density-iteration}
The densities $Z_n$ converge to $Z^*$ in $L^2$. The indemnities
$I_n$ belong to $\cI$ and converge to $I^*$ uniformly on every
bounded loss interval, with $I_n(X)\to I^*(X)$ in $L^2$.
Moreover, for every $n\ge1$,
\begin{equation}\label{eq:bg-iteration-bound}
 \frac{\|Z_n-Z^*\|_2^2}{2\theta}
 \le v_{\eta,h}-\cV_\theta(W_{J_n})
 \le \frac{2\theta\E[X^2]}{n+2}.
\end{equation}
\end{proposition}

\begin{proof}
Let $e_n=v_{\eta,h}-\cV_\theta(W_{J_n})$. We first bound $e_n$
and use this bound to prove that $Z_n\to Z^*$ in $L^2$.
By construction, $T_n\in\cI$, so convexity
gives $J_n\in\cI$ for every $n$. Write
$\Delta_n=T_n(X)-J_n(X)$. Since $T_n$ maximizes
$\Phi(W_I,Z_n)$ over $I\in\cI$, \eqref{eq:bg-duality-gap} gives
\[
 e_n\le\mathcal G(J_n)=\Phi(W_{T_n},Z_n)-\Phi(W_{J_n},Z_n)
 =\E[Z_n\Delta_n]-\Pi(T_n)+\Pi(J_n).
\]
Let $U_n=a_n+B+X-J_n(X)$, so $Z_n=\theta(U_n)_+$.
The maximum in \eqref{eq:bg-scalar-value} for $J_n$ is attained
at $a_n$. Evaluating the same expression for $J_{n+1}$ at $a_n$
and using the affinity of $\Pi$ gives
\begin{align*}
 e_n-e_{n+1}
 &\ge s_n\bigl(\Pi(J_n)-\Pi(T_n)\bigr)
  +\frac{\theta}{2}\E\bigl[(U_n)_+^2-(U_n-s_n\Delta_n)_+^2\bigr]\\
 &\ge s_n\bigl(\Pi(J_n)-\Pi(T_n)+\E[Z_n\Delta_n]\bigr)
       -\frac{\theta s_n^2}{2}\E[\Delta_n^2]\\
 &=s_n\mathcal G(J_n)-\frac{\theta s_n^2}{2}\E[\Delta_n^2]
 \ge s_ne_n-\frac{\theta s_n^2}{2}\E[X^2].
\end{align*}
The second inequality uses $(u-r)_+^2\le u_+^2-2u_+r+r^2$,
and the last uses $|\Delta_n|\le X$.
Thus $e_{n+1}\le(1-s_n)e_n+\theta s_n^2\E[X^2]/2$.
Since $s_0=1$, we have $e_1\le\theta\E[X^2]/2$. Substituting
$s_n=2/(n+2)$ and applying induction yields
$e_n\le2\theta\E[X^2]/(n+2)$ for every $n\ge1$.

To bound $\|Z_n-Z^*\|_2$, observe that
$Z_n+s(Z^*-Z_n)\in\cD_2$ for $0\le s\le1$. Since $Z_n$
minimizes $\Phi(W_{J_n},\cdot)$, the right derivative of
$\Phi(W_{J_n},Z_n+s(Z^*-Z_n))$ at $s=0$ is nonnegative. Thus
$\E[(W_{J_n}+(Z_n-1)/\theta)(Z^*-Z_n)]\ge0$.
Expanding the square in $\Phi$ gives
\[
 \frac{\|Z_n-Z^*\|_2^2}{2\theta}
 \le \Phi(W_{J_n},Z^*)-\Phi(W_{J_n},Z_n)
 \le v_{\eta,h}-\cV_\theta(W_{J_n})=e_n.
\]
The last inequality follows from \Cref{thm:strong-duality}, since
$\Phi(W_{J_n},Z^*)\le\sup_{J\in\cI}\Phi(W_J,Z^*)=v_{\eta,h}$.
This proves \eqref{eq:bg-iteration-bound} and gives
$\|Z_n-Z^*\|_2\le2\theta\|X\|_2/\sqrt{n+2}\to0$.

We next prove that $I_n\to I^*$. Recall that
$\varepsilon_n=2\|X\|_2/\sqrt{n+2}$. Fix $x\ge0$ and write
$Y_x=B+(X\wedge x)$. Since the positive-part function is
$1$-Lipschitz, for every $y\in\R$ we have
\[
 \left|\E[(Y_x-Z_n/\theta-y)_+]
       -\E[(Y_x-Z^*/\theta-y)_+]\right|
 \le\frac{\E[|Z_n-Z^*|]}{\theta}
 \le\varepsilon_n.
\]
By \eqref{eq:bg-recovery-envelope},
$g(x)=\esssup(Y_x-Z^*/\theta)$. At $y=g(x)$, the expectation
with $Z^*$ is zero, so the expectation with $Z_n$ is at most
$\varepsilon_n$. Hence $g_n(x)\le g(x)$.
Moreover, since $(u)_+\ge u$, every $y$ satisfying
the inequality in \eqref{eq:bg-indemnity-iteration} satisfies
$y\ge\E[Y_x-Z_n/\theta]-\varepsilon_n$. Thus $g_n(x)$ is finite.

For any $y<g(x)$, we have $\E[(Y_x-Z^*/\theta-y)_+]>0$.
For all sufficiently large $n$, this expectation exceeds
$2\varepsilon_n$, so $\E[(Y_x-Z_n/\theta-y)_+]>\varepsilon_n$.
As the expectation decreases in $y$, the definition of $g_n$
gives $g_n(x)\ge y$. Letting $y\uparrow g(x)$ proves
$g_n(x)\to g(x)$.

For $x\le x'$, we have $0\le Y_{x'}-Y_x\le x'-x$.
Thus $g_n(x')\ge g_n(x)$. Conversely, if $y$
satisfies the inequality in \eqref{eq:bg-indemnity-iteration}
at $x$, then $y+x'-x$ satisfies it at $x'$. Taking the infimum
over such $y$ gives $g_n(x')\le g_n(x)+x'-x$.
Thus $I_n$ is increasing and $1$-Lipschitz, with $I_n(0)=0$,
so $I_n\in\cI$. Moreover,
\[
 I_n(x)=\bigl(g_n(x)-g_n(d_\eta)\bigr)_+
 \longrightarrow
 \bigl(g(x)-g(d_\eta)\bigr)_+=I^*(x).
\]
The common Lipschitz bound makes this convergence uniform on
every bounded interval. Since $|I_n(X)-I^*(X)|\le X$ and
$\E[X^2]<\infty$, dominated convergence gives
$\|I_n(X)-I^*(X)\|_2\to0$.

Finally, if $(X,B)$ has finite support, both $Z_n$ and $Z^*$
are functions of $(X,B)$. Their $L^2$ convergence therefore gives
$\|Z_n-Z^*\|_\infty\to0$. With
$g_n(x)=\esssup(Y_x-Z_n/\theta)$, we then have
\[
 \sup_{x\ge0}|g_n(x)-g(x)|
 \le\frac{\|Z_n-Z^*\|_\infty}{\theta}\to0.
\]
The bound $0\le Y_{x'}-Y_x\le x'-x$ again
implies that $g_n$ is increasing and $1$-Lipschitz, so
$I_n\in\cI$. In this case, $I_n$ converges uniformly on all of
$[0,\infty)$, since
$
 \sup_{x\ge0}|I_n(x)-I^*(x)|
 \le 2\sup_{x\ge0}|g_n(x)-g(x)|\to0.
$
In particular, $I_n(X)\to I^*(X)$ in $L^2$.
\end{proof}

\section{Optimal insurance under specific dependence structures}\label{sec:bg-dependence}

Throughout this section, we use the expected-value premium
$\Pi(I)=(1+\eta)\E[I(X)]$. We examine how dependence between the
insurable and background losses affects optimal coverage. We derive
optimal contracts under comonotonicity, independence, and
countermonotonicity and compare them numerically with contracts
under two other dependence structures.

We first show by example that the ordering of MV- and MMV-optimal
indemnities established in Proposition~\ref{prop:mv-mmv-indemnity-order} need not hold in the
presence of background risk, even when $\mathbb{E}[B\mid X]$
is constant.
\begin{example}\label{ex:bg-equal-means}
Set $\theta=1$ and $\eta=1/4$. Consider two models in which
the possible realizations of $(X,B)$ and their probabilities
are given by
\[
\begin{array}{c|ccc}
 \text{Probability} & 1/4 & 1/2 & 1/4\\
 \hline
 \text{Model A} & (1,0) & (0,2) & (1,4)\\
 \text{Model B} & (0,0) & (1,2) & (0,4)
\end{array}
\]
The two models have identical marginal distributions of $X$
and $B$, and both satisfy $\E[B\mid X]=2$. However, the largest
background loss occurs when $X=1$ in Model~A and when $X=0$
in Model~B.

Since $I(0)=0$ and $X$ takes only the values zero and one, the policyholder need only choose the indemnity $z=I(1)\in[0,1]$ for a unit loss. Thus $I(X)=zX$ almost surely.
Thus $\Pi(I)=(1+\eta)\E[I(X)]=5z/8$, and terminal wealth is
$W_z=-B-(1-z)X-5z/8$.

Under classical MV preferences, $\E[B\mid X]=2$ implies
$\Cov(B,X)=0$. Hence, in both models,
\[
 \cU_1(W_z)-\cU_1(W_0)
 =-\frac{z}{8}+\frac{1-(1-z)^2}{8}
 =\frac{z(1-z)}{8}.
\]
Maximizing over $z\in[0,1]$ gives
$I^{\mathrm{MV}}(1)=1/2$ in both models.

Under MMV preferences, let $a_A$ and $a_B$ denote the
normalizing constants in \eqref{eq:bg-density} for Models~A
and~B, respectively. Using the joint distributions above,
the normalization equations become
\begin{align*}
 \tfrac14(a_A+1-z)_+
 +\tfrac12(a_A+2)_+
 +\tfrac14(a_A+5-z)_+&=1,\\
 \tfrac14(a_B)_+
 +\tfrac12(a_B+3-z)_+
 +\tfrac14(a_B+4)_+&=1.
\end{align*}
Solving these equations gives $a_A=(z-5)/3$ and
$a_B=-2+2z/3$ for $0\le z\le1$.
Substituting into \eqref{eq:bg-scalar-value} yields
\[
 \cV_1(W_z)-\cV_1(W_0)=
 \begin{cases}
  z(5-2z)/24, & \text{in Model~A},\\[3pt]
  -z(3+2z)/24, & \text{in Model~B}.
 \end{cases}
\]
The MMV objective is strictly increasing in $z$ in Model~A
and strictly decreasing in Model~B. Hence
$I^{\mathrm{MMV}}(1)=1$ in Model~A and
$I^{\mathrm{MMV}}(1)=0$ in Model~B.

Thus, despite identical marginal distributions and conditional
means, the two models yield the same optimal indemnity under
classical MV preferences but lead to full insurance in Model~A
and no insurance in Model~B under MMV preferences.
In particular, Model~A gives
$I^{\mathrm{MMV}}(1)>I^{\mathrm{MV}}(1)$.
\end{example}
\subsection{Comonotone and independent background losses}

In practice, the insurable loss and the background loss may arise
from the same event. For example, a factory may insure its equipment
against flood damage while bearing the loss of income during a
shutdown. If both losses are increasing functions of the flood depth,
they are comonotone. Recall that $X$ and $B$ are comonotone if they
can be represented as increasing functions of the same random variable.

More generally, suppose that, for a version of the conditional law
of $B$ given $X=x$,
\begin{equation}\label{eq:bg-dependence-condition}
 x\mapsto\E[(B+c)_+\mid X=x]
 \quad\text{is increasing for every }c\in\R
\end{equation}
on a common set of full $X$-probability. Under comonotonicity,
larger values of $X$ correspond to stochastically larger background
losses, whereas under independence the conditional expectation in
\eqref{eq:bg-dependence-condition} is constant in $x$. Thus both
dependence structures satisfy \eqref{eq:bg-dependence-condition}.

The following proposition shows that a stop-loss contract remains
optimal under this condition.

\begin{proposition}\label{prop:bg-stop-loss}
Suppose that \eqref{eq:bg-dependence-condition} holds. For each
$d\ge0$, let $a_d$ be the unique solution of
$\theta\E[(a_d+B+(X\wedge d))_+]=1$.
Then an optimal indemnity is $I^*(x)=(x-d_B)_+$, where
\begin{equation}\label{eq:bg-deductible}
 d_B=\min\Bigl\{d\ge0:
 \theta\E\bigl[(a_d+B+d)_+\1_{\{X>d\}}\bigr]
 \ge (1+\eta)S(d)\Bigr\}<\infty.
\end{equation}
\end{proposition}

\begin{proof}

For the stop-loss indemnity $I_d(x)=(x-d)_+$,
\eqref{eq:bg-density} gives
$Z_d:=Z_{W_{I_d}}=\theta(a_d+B+(X\wedge d))_+$.
Write $A_d(t)=\E[Z_d\mid X>t]$ whenever $S(t)>0$.
For such $t$, \eqref{eq:GammaI} gives
$\Gamma_{I_d}(t)=S(t)(A_d(t)-1-\eta)$.

By assumption, $\E[(B+c)_+\mid X=x]$ is increasing in $x$
for fixed $c$, and it is also increasing in $c$ for fixed $x$.
Taking $c=a_d+(x\wedge d)$ shows that $\E[Z_d\mid X=x]$
is increasing in $x$.
For $s<t$ with $S(t)>0$, the conditional mean of $Z_d$ on
$\{s<X\le t\}$, whenever this event has positive probability,
is bounded above by $\E[Z_d\mid X>t]$. Hence
$A_d(s)\le A_d(t)$, so $A_d$ is increasing.
When $S(d)>0$, the inequality in \eqref{eq:bg-deductible}
is equivalent to $A_d(d)\ge1+\eta$.

If $S(d)=0$ for some finite $d$, then this $d$ belongs to the
set in \eqref{eq:bg-deductible}. Otherwise, let $a$ satisfy
$\theta\E[(a+B+X)_+]=1$. Since $X\wedge d\le X$, we have
$a_d\ge a$. As $B\ge0$, it follows that
$A_d(d)\ge\theta(a+d)_+\to\infty$.
 Thus the set in \eqref{eq:bg-deductible}
is nonempty.

For $s<r$, the bound $0\le(X\wedge r)-(X\wedge s)\le r-s$
and the identities $\E[Z_s]=\E[Z_r]=1$ give
$a_s-(r-s)\le a_r\le a_s$. Consequently,
$|Z_r-Z_s|\le\theta(r-s)$.
In particular, $d\mapsto A_d(t)$ is continuous for every fixed
$t$ with $S(t)>0$, since
$|A_r(t)-A_s(t)|\le\theta|r-s|$.
Moreover, as $r\downarrow d$, dominated convergence gives
$\E[Z_r\1_{\{X>r\}}]\to\E[Z_d\1_{\{X>d\}}]$,
since $Z_r\le Z_d+\theta$ for $d<r\le d+1$.
Together with the right continuity of $S$, this shows that
the minimum in \eqref{eq:bg-deductible} is attained.

Now fix $t<d_B$. For every $s\in(t,d_B)$, the definition of
$d_B$ and the monotonicity of $A_s$ give
$A_s(t)\le A_s(s)<1+\eta$. Letting $s\uparrow d_B$ yields
$A_{d_B}(t)\le1+\eta$.

For $t>d_B$ with $S(t)>0$, the monotonicity of $A_{d_B}$
and \eqref{eq:bg-deductible} give
$ A_{d_B}(t)\ge A_{d_B}(d_B)\ge1+\eta.
$
Thus $\Gamma_{I_{d_B}}(t)\le0$ for $t<d_B$ and
$\Gamma_{I_{d_B}}(t)\ge0$ for $t>d_B$, with
$\Gamma_{I_{d_B}}(t)=0$ whenever $S(t)=0$.
Optimality follows from \Cref{thm:layer-rule}.
\end{proof}

We next examine how a comonotone or independent background loss
affects the optimal deductible. To this end, let $d_0$ be the
smallest solution of
\begin{equation}\label{eq:bg-baseline}
 \E[(1+\eta-\theta(d_0-X)_+)_+]=1.
\end{equation}
By \Cref{prop:concave-no-background} with $h(p)=p$, $d_0$ is
an optimal deductible in the absence of background loss.

\begin{corollary}\label{prop:bg-independent}
Under comonotonicity and independence, optimal deductibles
$d_{\rm co}$ and $d_{\rm ind}$, respectively, can be chosen
such that
\[
 d_{\rm co}\le d_0\le d_{\rm ind}.
\]
Under comonotonicity, $d_{\rm co}$ is given by
\eqref{eq:bg-deductible}. Under independence, let $b_\eta$
be the unique solution of $\theta\E[(b_\eta+B)_+]=1+\eta$.
Then $d_{\rm ind}$ can be taken as the smallest solution of
\begin{equation}\label{eq:bg-independent-deductible}
 \theta\E[(b_\eta+B-(d_{\rm ind}-X)_+)_+]=1.
\end{equation}
\end{corollary}

\begin{proof}
Under comonotonicity, it suffices to show that $d_0$ belongs
to the set in \eqref{eq:bg-deductible}. This holds immediately
if $S(d_0)=0$. Otherwise, let $T=\theta(a_{d_0}+B+d_0)_+$
and $m=\E[T\mid X>d_0]$.

Since $X\wedge d_0=d_0-(d_0-X)_+$ and
$(u-v)_+=(u_+-v)_+$ for $v\ge0$, we have
$Z_{d_0}=(T-\theta(d_0-X)_+)_+$.
By comonotonicity, the values of $B$ on $\{X\le d_0\}$
are smaller than or equal to those on $\{X>d_0\}$ almost surely.
Since $T$ is increasing in $B$, it follows that $T\le m$
almost surely on $\{X\le d_0\}$. On $\{X>d_0\}$,
we have $Z_{d_0}=T$. Hence
\begin{align*}
 1=\E[Z_{d_0}]
 &=\E[(T-\theta(d_0-X)_+)_+\1_{\{X\le d_0\}}]
   +mS(d_0)\\
 &\le\E[(m-\theta(d_0-X)_+)_+\1_{\{X\le d_0\}}]
   +mS(d_0)\\
 &=\E[(m-\theta(d_0-X)_+)_+].
\end{align*}
By \eqref{eq:bg-baseline},
$\E[(1+\eta-\theta(d_0-X)_+)_+]=1$.
Since $S(d_0)>0$, the function
$m\mapsto\E[(m-\theta(d_0-X)_+)_+]$ is strictly increasing
on $[0,\infty)$. We therefore obtain $m\ge1+\eta$, or equivalently,
\[
 \theta\E[(a_{d_0}+B+d_0)_+\1_{\{X>d_0\}}]
 \ge(1+\eta)S(d_0).
\]
Thus $d_{\rm co}\le d_0$ by \eqref{eq:bg-deductible}.

Under independence, let $T=\theta(b_\eta+B)_+$. Then $T$
is independent of $X$ and $\E[T]=1+\eta$.
Since
$\theta(b_\eta+B-(d-X)_+)_+=(T-\theta(d-X)_+)_+$,
the expectation in \eqref{eq:bg-independent-deductible}
decreases continuously from $1+\eta$ to zero as $d$ increases
from zero to infinity. Hence a finite solution exists.

At any such solution $d$, taking $a_d=b_\eta-d$ in
\eqref{eq:bg-density} gives
$Z_d=(T-\theta(d-X)_+)_+$. Since $Z_d\le T$, independence gives
\[
 \E[Z_d\1_{\{X>t\}}]
 \le\E[T\1_{\{X>t\}}]
 =\E[T]S(t)=(1+\eta)S(t),\qquad t\ge0.
\]
For $t\ge d$, we have $Z_d=T$ on $\{X>t\}$, so equality holds.
Thus $I_d$ is optimal by \Cref{thm:layer-rule}.

Finally, conditioning on $X$ and applying Jensen's inequality
gives, for every $d\ge0$,
\begin{align*}
 \E[(T-\theta(d-X)_+)_+]
 &\ge\E[(\E[T\mid X]-\theta(d-X)_+)_+]\\
 &=\E[(1+\eta-\theta(d-X)_+)_+].
\end{align*}
For every $d<d_0$, the last expectation exceeds one by the
definition of $d_0$. Thus no such $d$ satisfies
\eqref{eq:bg-independent-deductible}, proving that
$d_{\rm ind}\ge d_0$.
\end{proof}

\begin{remark}
Relative to the case without background loss, the policyholder
can optimally choose a lower deductible under comonotonicity
and a higher deductible under independence, with equality possible
in either case. Under comonotonicity, large insurable losses
coincide with large background losses, making insurance particularly
valuable in these states. Under independence, a large background
loss may also occur when the insurable loss is small. In such
states, a lower premium resulting from a higher deductible can
help mitigate the impact of the background loss.

The effect of an independent background loss differs under classical
MV preferences. Let $W_I^0$ denote terminal wealth in the absence
of background loss. Independence implies
\[
 \cU_\theta(W_I^0-B)
 =\cU_\theta(W_I^0)-\E[B]-\frac{\theta}{2}\Var(B).
\]
Since the last two terms are independent of $I$, the optimal
contract under classical MV preferences remains unchanged.
Under MMV preferences, however, an independent background loss
can increase the optimal deductible and thus reduce insurance
demand.
\end{remark}

\subsection{Countermonotone background losses}
\label{sec:bg-countermonotone}

Consider a farm that insures its equipment against flood damage
but bears the cost of pumping water for irrigation. If flood damage
$X$ is an increasing function of the river level and pumping costs
$B$ are a decreasing function of the same variable, the two losses
are countermonotone.
Under countermonotonicity, the total loss $X+B$ may rise over
some loss intervals and fall over others, depending on how much
$B$ decreases as $X$ increases. The following proposition gives
an optimal indemnity directly from the joint distribution of
$(X,B)$, without first solving for $Z^*$.

\begin{proposition}\label{prop:bg-counter-order}
Suppose that $X$ and $B$ are countermonotone, and let $d_0$ be
the smallest solution of \eqref{eq:bg-baseline}.
For $-\infty\le a<b\le\infty$ with $\Pp(a<X<b)>0$, let
$m(a,b)$ be the unique solution of
\begin{equation}\label{eq:bg-block}
 \theta\E[(X+B-m(a,b))_+\mid a<X<b]=1+\eta.
\end{equation}
For $x\in\operatorname{supp}(X)$, define
\begin{equation}\label{eq:bg-counter-maxmin}
 u(x)=\sup_{-\infty\le a<x}\inf_{x<b\le\infty}m(a,b).
\end{equation}
Then $u$ can be extended to $[0,\infty)$ so that
\begin{equation}\label{eq:bg-counter-block-contract}
 I^*(x)=(u(x)-c)_+,\qquad x\ge0,
\end{equation}
is optimal for any $c\ge u(d_0)$ satisfying
\begin{equation}\label{eq:bg-counter-normalization}
 \theta\E[(X+B-\max\{c,u(X)\})_+]=1.
\end{equation}
Such a $c$ exists, and $I^*(x)\le(x-d_0)_+$ for every $x\ge0$.
\end{proposition}

\begin{proof}
Write $Y=X+B$. For each interval of positive probability,
$z\mapsto\theta\E[(Y-z)_+\mid a<X<b]$ decreases continuously
from infinity to zero and is strictly decreasing wherever positive.
Thus $m(a,b)$ exists and is unique. For $x\in\operatorname{supp}(X)$,
every interval $(a,b)$ with $a<x<b$ has positive probability.

We first construct an increasing $1$-Lipschitz function $f$ such
that $T=\theta(Y-f(X))_+$ satisfies
\begin{equation}\label{eq:bg-counter-identities}
 \E[T\mid f(X)]=1+\eta,\qquad
 \E[(T-1-\eta)\1_{\{X>t\}}]\le0
 \quad\text{for every }t\in\R.
\end{equation}
We then show that $f=u$ on the support of $X$ and use
\eqref{eq:bg-counter-identities} to verify optimality.

\emph{Step 1. Finite support.}
Suppose that $X$ takes the values $x_1<\cdots<x_n$ with positive
probability. For $1\le j\le k\le n$, let $m_{jk}$ solve
$\theta\E[(Y-m_{jk})_+\mid x_j\le X\le x_k]=1+\eta$.
Start with each $x_i$ in a separate block with value $m_{ii}$.
Whenever the value of a block exceeds that of the next block,
merge the two. If the new block runs from $x_j$ to $x_k$, assign
it the value $m_{jk}$. After at most $n-1$ mergers, the block
values are increasing.

Define the residual $r_i(z)=\Pp(X=x_i)\{\theta\E[(Y-z)_+\mid X=x_i]-1-\eta\}$.
For each block $\{x_j,\ldots,x_k\}$ formed in this procedure,
we claim that
\[
 \sum_{i=j}^k r_i(m_{jk})=0,\qquad
 \sum_{i=j}^{\ell} r_i(m_{jk})\ge0
 \quad\text{for }j\le\ell\le k.
\]
The equality follows from the definition of $m_{jk}$, and the
inequality holds for a singleton. At a merger, the sum over the
new block is nonnegative at the smaller of the two old values
and nonpositive at the larger one. Its zero therefore lies
between them. Since each $r_i$ is decreasing, the residuals increase
in the left block and decrease in the right block. An initial
segment of the left block therefore retains a nonnegative sum.
If an initial segment of the new block extends into the right
block, its complement still has a nonpositive sum. The sum over
the new block is zero, which proves the claim.

Let $f_i$ be the final value assigned to $x_i$. If $f_i<f_{i+1}$,
then $x_i$ ends one block and $x_{i+1}$ begins the next. Thus
$r_i(f_i)\le0$ and $r_{i+1}(f_{i+1})\ge0$, giving $f_i\ge m_{ii}$
and $f_{i+1}\le m_{i+1,i+1}$. By countermonotonicity, the conditional
distribution of $B$ given $X=x_{i+1}$ is stochastically smaller
than that given $X=x_i$. Hence, for $v=m_{ii}-x_i$,
\[
 \theta\E[(B-v)_+\mid X=x_{i+1}]
 \le\theta\E[(B-v)_+\mid X=x_i]=1+\eta.
\]
The equation for $m_{i+1,i+1}$ gives
$m_{i+1,i+1}-x_{i+1}\le m_{ii}-x_i$.
Consequently, $0\le f_{i+1}-f_i\le x_{i+1}-x_i$, also when
$f_i=f_{i+1}$. Linear interpolation between the $x_i$ and constant
extension outside $[x_1,x_n]$ give an increasing $1$-Lipschitz
function $f$ with $f(x_i)=f_i$.

Since $r_i(f_i)=\E[(T-1-\eta)\1_{\{X=x_i\}}]$, the zero sum on
each block gives $\E[T\mid f(X)]=1+\eta$, even if several blocks
have the same value. Each upper tail $\{X>t\}$ consists of whole
blocks and possibly a final segment of one block. The sum over
that segment is nonpositive, proving the second assertion in
\eqref{eq:bg-counter-identities}.

\emph{Step 2. General distributions.}
Let $X_n=2^{-n}\lfloor2^n(X\wedge n)\rfloor$. Then $X_n\uparrow X$
almost surely and $X_n\to X$ in $L^2$. Since $X_n$ is increasing
in $X$, the pair $(X_n,B)$ remains countermonotone.
Apply Step~1 to $(X_n,B)$ to obtain $f_n$, and put
$T_n=\theta(X_n+B-f_n(X_n))_+$.
Since $X_n+B\ge0$, every block value is at least
$-(1+\eta)/\theta$. Also, $f_n(X_n)\ge f_n(0)$ and $X_n\le X$, so
\[
 1+\eta=\E[T_n]\le\theta\E[(Y-f_n(0))_+].
\]
By \eqref{eq:bg-block} applied to the whole real line,
$f_n(0)\le m(-\infty,\infty)$.

Since $f_n(0)$ is uniformly bounded and each $f_n$ is
$1$-Lipschitz, the Arzel\`a--Ascoli theorem and a diagonal argument
give a subsequence converging uniformly on bounded intervals to an
increasing $1$-Lipschitz function $f$. Along this subsequence,
\[
 |f_n(X_n)-f(X)|\le |X_n-X|+|f_n(X)-f(X)|\to0
 \qquad\Pp\text{-a.s.}
\]
Since $|f_n(X_n)|\le\sup_j|f_j(0)|+X$, dominated convergence gives
$f_n(X_n)\to f(X)$ in $L^2$. Hence $T_n\to T$ in $L^2$.

For every bounded continuous function $\varphi$, passing to the
limit in $\E[(T_n-1-\eta)\varphi(f_n(X_n))]=0$ gives
$\E[(T-1-\eta)\varphi(f(X))]=0$. This proves the conditional
expectation identity in \eqref{eq:bg-counter-identities}.
Since $\1_{\{X_n>t\}}\uparrow\1_{\{X>t\}}$ for each $t$, the tail
inequality follows by passing to the limit in
$\E[(T_n-1-\eta)\1_{\{X_n>t\}}]\le0$. Letting $s\uparrow t$
in the inequality for $\{X>s\}$ gives the same bound for
$\{X\ge t\}$.

\emph{Step 3. Identification of $u$.}
Fix $x\in\operatorname{supp}(X)$. If $z<f(x)$, continuity and
monotonicity of $f$ give an $a<x$ such that
$\{f(X)>z\}=\{X>a\}$, allowing $a=-\infty$.
By \eqref{eq:bg-counter-identities},
$\E[(T-1-\eta)\1_{\{X>a\}}]=0$. Since $\theta(Y-z)_+\ge T$
on this event, for every $b>x$ we have
\begin{align*}
 \E[(\theta(Y-z)_+-1-\eta)\1_{\{a<X<b\}}]
 &\ge \E[(T-1-\eta)\1_{\{a<X<b\}}]\\
 &=-\E[(T-1-\eta)\1_{\{X\ge b\}}]\ge0.
\end{align*}
Thus $m(a,b)\ge z$ for every $b>x$, so
$u(x)\ge\inf_{b>x}m(a,b)\ge z$.

Conversely, if $z>f(x)$, choose $b>x$ such that
$\{f(X)<z\}=\{X<b\}$, allowing $b=\infty$.
Now $\theta(Y-z)_+\le T$ on $\{X<b\}$. Since
$\{X\ge b\}=\{f(X)\ge z\}$, \eqref{eq:bg-counter-identities} gives
$\E[(T-1-\eta)\1_{\{X\ge b\}}]=0$. Thus for every $a<x$,
\begin{align*}
 \E[(\theta(Y-z)_+-1-\eta)\1_{\{a<X<b\}}]
 &\le \E[(T-1-\eta)\1_{\{a<X<b\}}]\\
 &=\E[(T-1-\eta)\1_{\{X>a\}}]\le0.
\end{align*}
Hence $m(a,b)\le z$ for every $a<x$, so
$u(x)\le\sup_{a<x}m(a,b)\le z$.
Letting $z$ approach $f(x)$ from both sides gives $u(x)=f(x)$.

Thus $u$ is finite, increasing, and $1$-Lipschitz on the support
of $X$. Extend $u$ linearly across each bounded gap in the support
and constantly beyond its finite endpoints. This preserves
monotonicity and the Lipschitz bound. Since $u(X)=f(X)$ almost
surely, \eqref{eq:bg-counter-identities} holds with $u$ in place
of $f$.

\emph{Step 4. Construction and optimality of $I^*$.}
For $c\in\R$, set $Z_c=\theta(Y-\max\{c,u(X)\})_+$.
Since $Z_c=(T-\theta(c-u(X))_+)_+$, conditional Jensen's inequality
given $u(X)$ and \eqref{eq:bg-counter-identities} yield
\begin{align*}
 \E[Z_{u(d_0)}]
 &\ge\E[(1+\eta-\theta(u(d_0)-u(X))_+)_+]\\
 &\ge\E[(1+\eta-\theta(d_0-X)_+)_+]=1.
\end{align*}
The second inequality uses $(u(d_0)-u(X))_+\le(d_0-X)_+$,
and the equality follows from \eqref{eq:bg-baseline}.
Since $\E[Z_c]$ decreases continuously to zero as $c\to\infty$,
some $c\ge u(d_0)$ satisfies \eqref{eq:bg-counter-normalization}.
For any such $c$, we have $c\ge u(d_0)\ge u(0)$, so $I^*(0)=0$.
Since $I^*$ is increasing and $1$-Lipschitz, it belongs to $\cI$.
Moreover,
\[
 I^*(x)\le(u(x)-u(d_0))_+\le(x-d_0)_+,\qquad x\ge0.
\]

Since $c+I^*(X)=\max\{c,u(X)\}$ and $\E[Z_c]=1$,
\eqref{eq:bg-density} gives $a_{I^*}=-c$ and $Z_{W_{I^*}}=Z_c$.
For every $J\in\cI$, we have $J(X)\ge0$ and $Z_c\le T$.
By the layer representation and \eqref{eq:bg-counter-identities},
\[
 \E[(Z_c-1-\eta)J(X)]
 \le \E[(T-1-\eta)J(X)]
 =\int_0^\infty J'(t)\E[(T-1-\eta)\1_{\{X>t\}}]\dd t\le0.
\]
On $\{I^*(X)>0\}$, we have $Z_c=T$. Since $I^*(X)$ is a function
of $u(X)$, \eqref{eq:bg-counter-identities} gives
$\E[(Z_c-1-\eta)I^*(X)]=\E[(T-1-\eta)I^*(X)]=0$.
The supergradient inequality \eqref{eq:supergradient} now yields
\[
 \cV_\theta(W_J)-\cV_\theta(W_{I^*})
 \le \E[(Z_c-1-\eta)(J(X)-I^*(X))]\le0,
\]
which proves optimality.
\end{proof}

When the total loss first decreases and then increases with $X$,
we can obtain an optimal contract by solving a single equation
for the deductible. Above the deductible, the insurer covers the
increase in the total loss. If the total loss decreases throughout,
the policyholder can optimally retain the entire insurable loss.

\begin{proposition}\label{prop:bg-counter-explicit}
Let $d_0$ be as in \Cref{prop:bg-counter-order}.
\begin{enumerate}
\item[\textup{(i)}] Suppose that $B=b(X)$ for a continuous decreasing
function $b\colon[0,\infty)\to[0,\infty)$. If $y(x)=x+b(x)$ is
decreasing on $[0,r]$ and increasing on $[r,\infty)$ for some
$r\ge0$, then an optimal indemnity is
\begin{equation}\label{eq:bg-counter-turn-contract}
 I^*(x)=
 \begin{cases}
  0, & 0\le x\le d,\\[2pt]
  x-d+b(x)-b(d), & x>d,
 \end{cases}
\end{equation}
where $d\ge r$ is any solution of
\begin{equation}\label{eq:bg-counter-turn-deductible}
 \E\!\left[\bigl(1+\eta+\theta(y(X\wedge d)-y(d))\bigr)_+\right]=1.
\end{equation}
Such a solution exists, and every such solution satisfies $d\ge d_0$.

If $r=0$, the deductible applies to the total loss. In this case,
with $D=y(d)\ge b(0)$, we have
\begin{equation}\label{eq:bg-counter-contract}
 I^*(x)=(x+b(x)-D)_+,\qquad
 \E[(1+\eta-\theta(D-X-B)_+)_+]=1.
\end{equation}

\item[\textup{(ii)}] If $X$ and $X+B$ are countermonotone, then
$I^*\equiv0$ is optimal.
\end{enumerate}
\end{proposition}

\begin{proof}
\textup{(i)} At $d=r$, we have $y(X\wedge r)\ge y(r)$, so the
expectation in \eqref{eq:bg-counter-turn-deductible} is at least
$1+\eta$. Since $b$ is decreasing and nonnegative,
\[
 -(d-X)_+\le y(X\wedge d)-y(d)
 =-(d-X)_++b(X\wedge d)-b(d)\le b(0).
\]
The integrand is therefore bounded by $1+\eta+\theta b(0)$.
It is continuous in $d$ and tends to zero as $d\to\infty$, since
$y(X\wedge d)\to y(X)$ and $y(d)\ge d$. By dominated convergence,
the expectation is continuous and tends to zero. Thus a finite
solution $d\ge r$ exists. The lower bound above gives
$\E[(1+\eta-\theta(d-X)_+)_+]\le1$ at every such solution.
At $d=0$ this expectation equals $1+\eta$. By continuity and the
definition of $d_0$ in \eqref{eq:bg-baseline}, we obtain $d\ge d_0$.

For $d\le x\le x'$, we have $0\le y(x')-y(x)\le x'-x$, so
$I^*\in\cI$. By \eqref{eq:bg-counter-turn-contract},
$I^*(x)=y(x)-y(x\wedge d)$, and hence the total retained loss is
$X+B-I^*(X)=y(X\wedge d)$. Equation~\eqref{eq:bg-counter-turn-deductible}
ensures that $a_{I^*}=(1+\eta)/\theta-y(d)$ satisfies the
normalization in \eqref{eq:bg-density}. It follows that
\[
 Z_{W_{I^*}}=\bigl(1+\eta+\theta(y(X\wedge d)-y(d))\bigr)_+.
\]
Under expected-value pricing,
$\Gamma_{I^*}(t)=\E[(Z_{W_{I^*}}-1-\eta)\1_{\{X>t\}}]$.
For $t\ge d$, we have $Z_{W_{I^*}}=1+\eta$ on $\{X>t\}$, so
$\Gamma_{I^*}(t)=0$.

Fix $0\le t<d$. Since $y$ decreases up to $r$ and increases thereafter,
$y(x)\le\max\{y(t),y(d)\}$ for $t\le x\le d$.
If $y(t)\le y(d)$, it follows that $Z_{W_{I^*}}\le1+\eta$ on
$\{X>t\}$ and hence $\Gamma_{I^*}(t)\le0$.
If $y(t)>y(d)$, then $t<r$ and $y(x)\ge y(t)>y(d)$ for $x\le t$.
Thus $Z_{W_{I^*}}\ge1+\eta$ on $\{X\le t\}$.
Using $\E[Z_{W_{I^*}}]=1$, we obtain
\[
 \Gamma_{I^*}(t)
 =-\eta-\E[(Z_{W_{I^*}}-1-\eta)\1_{\{X\le t\}}]\le0.
\]
Thus $\Gamma_{I^*}(t)\le0$ below $d$, where $I^*$ is zero, and
$\Gamma_{I^*}(t)=0$ above $d$. Optimality follows from
\Cref{thm:layer-rule}.

When $r=0$, $y$ is increasing, so $y(x\wedge d)=y(x)\wedge D$.
Consequently, $I^*(x)=(y(x)-D)_+$ and
$y(X\wedge d)-y(d)=-(D-X-B)_+$, which gives
\eqref{eq:bg-counter-contract}.

\textup{(ii)} Under zero indemnity,
$Z_{-B-X}=\theta(\kappa_{-B-X}+B+X)_+$ is increasing in $X+B$.
Since $X$ and $X+B$ are countermonotone, so are $Z_{-B-X}$ and
$\1_{\{X>t\}}$. Their covariance is therefore nonpositive, giving
\[
 \E[Z_{-B-X}\1_{\{X>t\}}]\le\E[Z_{-B-X}]S(t)
 =S(t)\le(1+\eta)S(t),\qquad t\ge0.
\]
Optimality follows from \Cref{thm:layer-rule}.
\end{proof}

\subsection{Numerical comparison across dependence structures}
\label{sec:bg-numerical}

We compare optimal indemnities across five dependence structures
and use the case without background risk as a benchmark.
We consider an exponential loss with survival function $S(x)=e^{-x}$
and a Pareto Type~II loss with $S(x)=(1+4x/15)^{-9/4}$.
The exponential loss has a mean of $1$, whereas the Pareto loss
has a heavier tail and a mean of $3$. 
Throughout, we use the expected-value premium
$\Pi(I)=(1+\eta)\mathbb{E}[I(X)]$, with baseline parameters
$\eta=0.5$ and $\theta=6$.

Let $U=F_X(X)$ and let $V$ be uniform on $(0,b)$ and independent
of $X$, where $b=3$. We set $B=bU$ under comonotonicity,
$B=b(1-U)$ under countermonotonicity, and $B=V$ under independence.
For the other two dependence structures, we set
\[
 B=\begin{cases}
 \displaystyle \frac{V}{2}+\frac{b}{2}\mathbf{1}_{\{1/4<U<3/4\}},
   & \text{General dependence~1},\\[5pt]
 \displaystyle \frac{V}{2}+\frac{b}{2}\mathbf{1}_{\{U\le 1/4\ \text{or}\ U\ge 3/4\}},
   & \text{General dependence~2}.
 \end{cases}
\]
Under General dependence~1, $B$ lies in the upper half of its range
when $X$ lies between its first and third quartiles and in the lower
half otherwise. General dependence~2 reverses this assignment.
All five specifications give $B\sim\mathrm{U}(0,b)$.

For General dependence~1 and~2, we discretize the joint distribution
of $(X,B)$ and apply the iteration in \Cref{prop:bg-density-iteration}
with $J_0=0$. To recover $I_n$ from $Z_n$, we evaluate the essential
supremum defining $g_n$ as a maximum over the discrete scenarios.
Under countermonotonicity, we discretize $X$ and apply the
block-merging procedure described in the proof of
\Cref{prop:bg-counter-order}. In the remaining three cases,
we solve the corresponding scalar equations for the optimal
deductibles.

\begin{figure}[htbp]
 \centering
 \includegraphics[width=\linewidth]{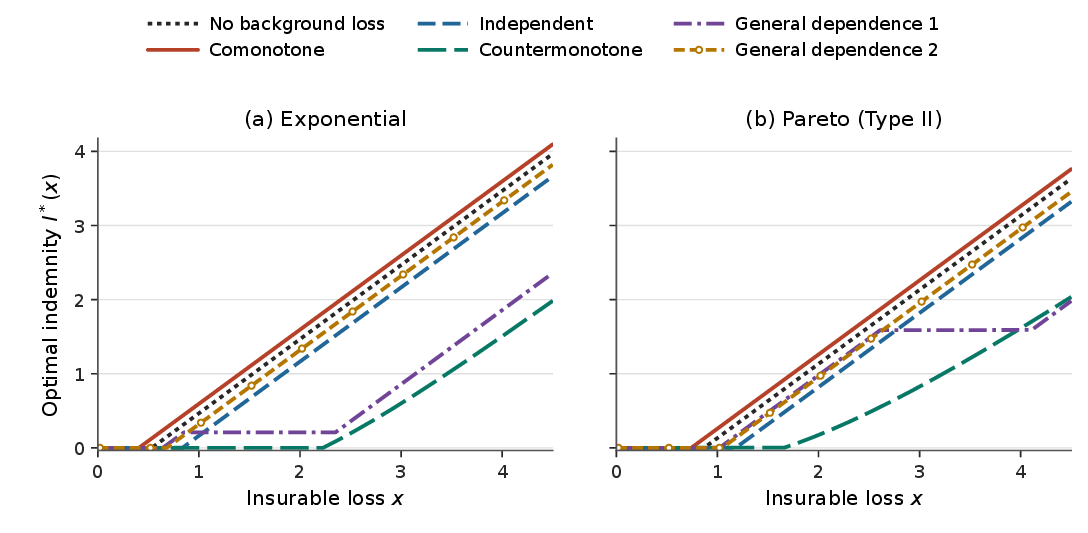}
 \caption{Optimal MMV indemnities for exponential and Pareto Type~II
 losses at $\eta=0.5$ and $\theta=6$.}
 \label{fig:bg-numerical-contracts}
\end{figure}

Figure~\ref{fig:bg-numerical-contracts} shows three distinct forms
of optimal indemnity. For both loss distributions, a stop-loss
contract is optimal under comonotonicity, under independence, and
in the absence of background risk, as established in
\Cref{prop:mv-mmv-deductibles,prop:bg-independent}.
Under General dependence 2, the computed indemnity also has the stop-loss form.  Under countermonotonicity, $B=3S(X)$ and $x+3S(x)$ first
decreases and then increases. By \Cref{prop:bg-counter-explicit},
the optimal indemnity above the deductible $d$ is
\[
 I^*(x)=x-d+3\bigl(S(x)-S(d)\bigr),\qquad x>d.
\]
Thus, the fraction of each additional unit of loss covered by the
insurer increases with $x$ and approaches one. Under General dependence 1, the computed indemnity increases with slope one on a bounded interval and again above a higher threshold. It remains constant between the two layers.

Further, in both panels of Figure~\ref{fig:bg-numerical-contracts}, the comonotone contract gives the largest indemnity
at each loss level shown. Large insurable losses coincide with large background
losses, making coverage particularly valuable in these states.
The countermonotone contract generally pays the least, but the
ranking depends on the claim size. In the Pareto example, the
countermonotone indemnity overtakes the indemnity under General
dependence~1 near $x=3.97$, while the latter is still constant.

Table~\ref{tab:bg-optimal-values} reports the optimal MMV values.
As expected, the absence of background risk yields the highest
optimal value. Among the five models with the same background
loss distribution, comonotonicity yields the lowest optimal value
and countermonotonicity the highest, consistent with the ordering
established after \eqref{eq:bg-scalar-value}. 

\begin{table}[htbp]
 \centering
 \caption{Optimal MMV values under expected-value pricing at
 $\eta=0.5$ and $\theta=6$, with initial wealth set to zero.}
 \label{tab:bg-optimal-values}
 \begin{tabular}{lrr}
 \hline
 Dependence structure & Exponential & Pareto Type~II \\
 \hline
 No background loss & $-1.3664$ & $-4.2925$ \\
 Comonotone & $-3.8221$ & $-6.7496$ \\
 Independent & $-3.7142$ & $-6.6214$ \\
 General dependence~1 & $-3.4665$ & $-6.3215$ \\
 General dependence~2 & $-3.6598$ & $-6.5293$ \\
 Countermonotone & $-2.7241$ & $-5.3308$ \\
 \hline
 \end{tabular}
\end{table}

\begin{figure}[htbp]
 \centering
 \includegraphics[width=.92\linewidth]{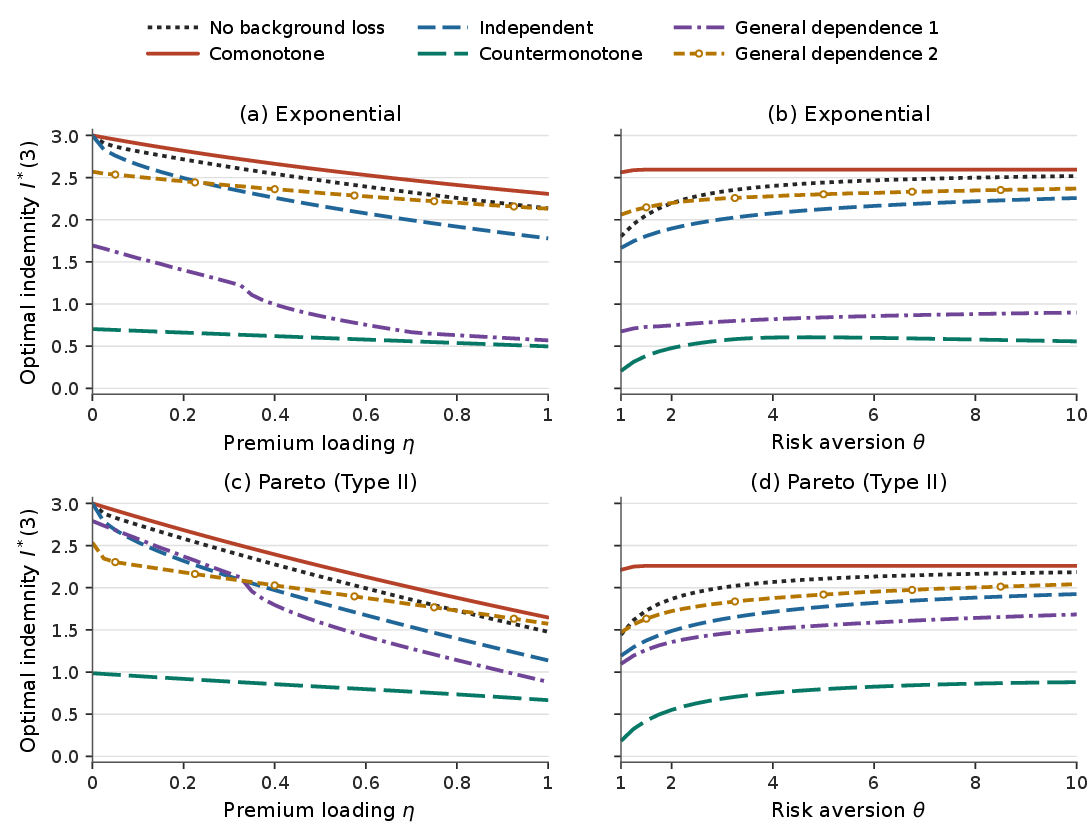}
 \caption{Optimal MMV indemnities at $x=3$. The left panels vary
 $\eta$ at $\theta=6$, and the right panels vary $\theta$ at
 $\eta=0.5$.}
 \label{fig:bg-numerical-sensitivity}
\end{figure}

Figure~\ref{fig:bg-numerical-sensitivity} shows how the optimal
indemnity at $x=3$ varies with the premium loading and risk aversion.
Over the range shown, $I^*(3)$ decreases with $\eta$ in all six
models and generally increases with $\theta$. An exception arises
for exponential losses under countermonotonicity, where $I^*(3)$
first increases and then decreases with $\theta$. One possible
explanation is that greater risk aversion initially encourages
the policyholder to purchase more insurance against large
insurable losses. However, as these losses become increasingly
well insured, the policyholder may face the largest remaining
losses when $X$ is small and $B$ is large. In these states,
additional coverage provides no indemnity but requires a higher
premium, further reducing terminal wealth. At sufficiently high
levels of risk aversion, the policyholder may therefore prefer
to purchase less insurance to retain more wealth in these
unfavorable states.

Another interesting observation is that, for both loss distributions,
the optimal indemnity is least sensitive to the premium loading
under countermonotonicity and to risk aversion under comonotonicity.
Under countermonotonicity, the background loss provides a natural
hedge against the insurable loss, limiting the demand for insurance
even at low premium loadings. Under comonotonicity, large insurable
losses coincide with large background losses, creating a strong
demand for insurance even at relatively low levels of risk aversion.

\section{Conclusion}\label{sec:conclusion}

In this paper, we study optimal insurance design under MMV
preferences in a model that allows for background risk.
By establishing a dual representation of the optimal insurance
problem, we derive necessary and sufficient conditions for the
optimality of incentive-compatible indemnities under general
distortion premiums. We further compare optimal insurance
decisions under classical MV and MMV preferences and investigate
how the choice of premium principle and the dependence between
the insurable and background losses affect optimal coverage. Our main findings are as follows.

\begin{itemize}

\item[(i)] In the absence of background risk, a stop-loss
contract is optimal under any convex distortion. For concave
distortions, we develop a constructive approach based on the
greatest convex minorant and identify conditions under which
a stop-loss contract remains optimal for every degree of
risk aversion.

\item[(ii)] In the absence of background risk, for every MV-optimal indemnity, there exists an MMV- optimal indemnity that pays no more at any loss level. We also characterize when the optimal values coincide, in which case every MV-optimal contract is MMV-optimal. With background risk, the pointwise ordering can reverse.

\item[(iii)]  Under general distortion premiums and arbitrary
dependence between the insurable and background losses, we
derive an explicit formula for recovering an optimal indemnity
from the dual solution and develop a convergent algorithm for
computing both.

\item[(iv)] Under expected-value pricing, relative to the case
without background risk, the MMV-optimal deductible can be
lower under comonotonicity and higher under independence.
Under countermonotonicity, an optimal indemnity can be chosen
to pay no more at any loss level than the optimal stop-loss
contract without background risk.

\item[(v)] For both loss distributions in our numerical study,
the optimal indemnity at a given loss level is least sensitive
to the premium loading under countermonotonicity and to risk
aversion under comonotonicity. Moreover, under countermonotonicity,
greater risk aversion may even lead to less insurance coverage.

\end{itemize}

Our  comparison of optimal indemnities under MV and
MMV preferences focuses on the case without background risk.
As illustrated in \Cref{ex:bg-equal-means}, the presence of
background risk can reverse this ordering. A natural direction
for future research is to investigate how the dependence
between the insurable and background losses affects this
comparison and to identify conditions under which the
ordering is preserved.

\subsection*{Acknowledgments}
Xia Han is   supported by the National Natural Science Foundation of China (Grant Nos. 12301604 and 12671576) and Young Scientific and Technological Talents (Level  Three) in Tianjin.

\end{document}